\documentclass[journal,comsoc]{IEEEtran}
\usepackage[T1]{fontenc}
\usepackage{amsmath,amssymb,amsfonts}
\usepackage{bm}
\usepackage{graphicx}
\usepackage{booktabs,multirow,array}
\usepackage{cite}
\usepackage{xcolor}
\usepackage{pgfplots}
\pgfplotsset{compat=1.17}
\usetikzlibrary{positioning}

\usepackage[hyphens]{url}
\usepackage[hidelinks]{hyperref}

\newcommand{\Ls}{\mathcal{S}}   
\newcommand{\La}{\mathcal{A}}   
\newcommand{\Lg}{\mathcal{G}}   
\newcommand{\Tx}{\mathcal{T}}   
\newcommand{\Pset}{\mathcal{P}} 
\newcommand{\E}{\mathbb{E}}
\newcommand{\SINR}{\mathrm{SINR}}
\newcommand{\INR}{\mathrm{INR}}
\newcommand{\EPFD}{\mathrm{EPFD}}

\begin{document}
\title{Interference Management in Space-Air-Ground Integrated Networks: A Survey and Unified Framework}
\author{Wali~Ullah~Khan,~\IEEEmembership{Member,~IEEE}%
\thanks{Wali Ullah Khan is with the School of Computing, Gachon University, Seongnam-si 13120, Republic of Korea (e-mail: waliullahkhan30@gmail.com).}}
\markboth{IEEE COMST (For review)}{Khan \MakeLowercase{\textit{et al.}}: Interference Management in SAGIN}
\maketitle

\begin{abstract}
Space-air-ground integrated networks (SAGIN) integrate low Earth orbit
(LEO) constellations, geostationary satellites, high-altitude platforms,
unmanned aerial vehicles and terrestrial cellular networks across potentially shared
spectrum. Interference within and across these layers poses a major
challenge to integration. This article surveys interference management literature, primarily from 2019--2026, drawing on 232 references. We classify the literature along two axes:
ten interference relationships, from satellite--terrestrial and
geostationary--non-geostationary (GSO--NGSO) coexistence to
direct-to-device service in International Mobile Telecommunications
(IMT) bands, passive
services, jamming, full-duplex self-interference and sensing-induced
interference; and four management philosophies, namely avoidance,
suppression, resource management and exploitation. A unified
signal-to-interference-plus-noise model maps the relationships to common interference components, and a canonical coexistence problem
provides a reference formulation for resource management. Six illustrative numerical studies expose trade-offs among protection reliability, channel knowledge, geometry uncertainty and residual interference. For example, percentile-based exclusion radii reach 2.4 times the mean-based radii, while a single spatial null loses about 20~dB of suppression per decade of ephemeris error in the evaluated scenarios. A three-layer benchmark demonstrates why residual interference must be considered when coordinating space and air links. The synthesis identifies when complementary mechanisms are preferable to isolated solutions. We review
regulation and standardization as of December 2026, including the
replacement of specified domestic equivalent power flux density (EPFD) limits by
performance-based criteria in the United States and agenda item 1.13 of
the 2027 World Radiocommunication Conference (WRC-27), and close with eleven open
challenges, each tied to evidence and to a metric for future work.
\end{abstract}

\section{Introduction}\label{sec:intro}
\IEEEPARstart{T}{he} sixth generation of wireless networks is expected
to integrate terrestrial, aerial and satellite segments into a single
system, usually called a space-air-ground integrated network
(SAGIN)~\cite{Liu2018} or an integrated terrestrial and non-terrestrial
network (ITNTN)~\cite{Azari2022}, in which the aerial and space segments
form the non-terrestrial network (NTN). Fig.~\ref{fig:arch} illustrates
the architecture. Three developments are enabling this
integration. Low Earth orbit (LEO) mega-constellations now
provide broadband service worldwide~\cite{Kodheli2021}. Satellites have
begun to connect directly to unmodified smartphones, known as
direct-to-device (D2D) service, in spectrum licensed for terrestrial
mobile networks~\cite{FCCSCS2024,ECC373}. In addition,
high-altitude platform stations (HAPS) and unmanned aerial vehicles
(UAVs) are being deployed as aerial base stations (BSs) and as aerial
users~\cite{Kurt2021,Mei2021Mag}.

These developments increase the potential for co-channel and adjacent-channel interference.
Many bands below 6~GHz suitable for handheld devices are assigned to
terrestrial mobile services, the Ku and Ka bands are shared among several
satellite systems, and parts of the upper mid-band (approximately 7--24~GHz, often termed FR3 in research) under consideration for 6G are used by incumbent satellite services. Interference therefore constrains the achievable benefits of integration. It arises between
satellites of different systems and orbits, between satellites and
terrestrial networks, between aerial nodes and the ground, within each
layer, and from new sources such as full-duplex operation and integrated
sensing and communication (ISAC). It is also shaped by rules that have
changed markedly since 2023. For specified bands, the United States has replaced the
equivalent power flux density (EPFD) limits that protected geostationary
(GSO, also called geostationary Earth orbit, GEO) systems from non-geostationary (NGSO) ones with performance-based criteria~\cite{FCC2626}, and the
2027 World Radiocommunication Conference (WRC-27) will consider
allocating spectrum identified for International Mobile
Telecommunications (IMT) to direct satellite
connectivity~\cite{UCC2026AI113}.

\begin{table*}[!t]
\centering
\caption{Comparison with existing surveys. Relationships
R1--R10 are defined in Table~\ref{tab:relations};
S, A, and G denote the space, air, and ground layers,
respectively ($\checkmark$: in-depth coverage,
$\triangle$: partial coverage, $\times$: not covered).}
\label{tab:surveys}
\footnotesize
\setlength{\tabcolsep}{3pt}
\begin{tabular}{@{}l c l c c c c c c c c c@{}}
\toprule
Survey & Year & Journal / Venue & Layers 
& R1 & R2, R3 & R4, R5 & R6 & R7--R10 
& Unified model & Quantified trade-offs & Regulation\\
\midrule

Liu \emph{et al.}~\cite{Liu2018}
& 2018 & IEEE COMST & S,A,G
& $\triangle$ & $\times$ & $\triangle$ & $\times$
& $\times$ & $\times$ & $\times$ & $\times$\\

Kodheli \emph{et al.}~\cite{Kodheli2021}
& 2021 & IEEE COMST & S,G
& $\triangle$ & $\triangle$ & $\times$ & $\times$
& $\times$ & $\times$ & $\times$ & $\triangle$\\

Karabulut Kurt \emph{et al.}~\cite{Kurt2021}
& 2021 & IEEE COMST & A,G
& $\times$ & $\times$ & $\triangle$ & $\times$
& $\times$ & $\times$ & $\times$ & $\triangle$\\

Azari \emph{et al.}~\cite{Azari2022}
& 2022 & IEEE COMST & S,A,G
& $\triangle$ & $\times$ & $\triangle$ & $\times$
& $\times$ & $\times$ & $\triangle$ & $\triangle$\\

Zhang \emph{et al.}~\cite{Zhang2022}
& 2022 & Sensors & S,A,G
& $\triangle$ & $\triangle$ & $\triangle$ & $\times$
& $\times$ & $\times$ & $\times$ & $\triangle$\\

Khammassi \emph{et al.}~\cite{Khammassi2024}
& 2024 & IEEE COMST & S
& $\times$ & $\checkmark$ & $\times$ & $\times$
& $\times$ & $\triangle$ & $\triangle$ & $\times$\\

Heydarishahreza \emph{et al.}~\cite{Heydarishahreza2025}
& 2025 & IEEE COMST & S,G
& $\checkmark$ & $\checkmark$ & $\times$ & $\triangle$
& $\times$ & $\triangle$ & $\times$ & $\triangle$\\

Ben Ati \emph{et al.}~\cite{BenAti2025}
& 2025 & IEEE OJCOMS & S,G
& $\checkmark$ & $\triangle$ & $\times$ & $\triangle$
& $\times$ & $\triangle$ & $\triangle$ & $\triangle$\\

Roberts~\cite{Roberts2026}
& 2026 & arXiv & S,G
& $\times$ & $\checkmark$ & $\times$ & $\triangle$
& $\triangle$ & $\triangle$ & $\times$ & $\checkmark$\\

\midrule
\textbf{This survey}
& -- & -- & \textbf{S,A,G}
& $\checkmark$ & $\checkmark$ & $\checkmark$
& $\checkmark$ & $\checkmark$ & $\checkmark$
& $\checkmark$ & $\checkmark$\\

\bottomrule
\end{tabular}
\end{table*}

\subsection{Existing Surveys and Motivation}\label{sec:intro:related}
Table~\ref{tab:surveys} compares this survey with related surveys. The
SAGIN survey of Liu \emph{et al.}~\cite{Liu2018} and the NTN surveys of
Kodheli \emph{et al.}~\cite{Kodheli2021} and Azari
\emph{et al.}~\cite{Azari2022} cover architectures and treat interference
as one topic among many. Karabulut Kurt \emph{et al.}~\cite{Kurt2021}
and Svistunov \emph{et al.}~\cite{Svistunov2025} focus on HAPS. Zhang
\emph{et al.}~\cite{Zhang2022} survey spectrum sharing across the sky
and space. Khammassi \emph{et al.}~\cite{Khammassi2024} cover precoding,
which addresses intra-system interference in multibeam satellites. The
closest works are recent. Heydarishahreza \emph{et al.}~\cite{Heydarishahreza2025}
survey spectrum sharing and interference management between LEO
satellites and terrestrial networks, Ben Ati \emph{et al.}~\cite{BenAti2025}
review performance analysis and optimization for coexisting satellite and
terrestrial networks, and Roberts~\cite{Roberts2026} reviews interference
regulation and coexistence among broadband LEO constellations.
A recent HAPS-focused preprint~\cite{HeHAPS2026} distinguishes access and feeder links and compares sharing mechanisms by information and control requirements. Its aerial-layer treatment complements the present cross-layer taxonomy, which additionally covers security, sensing and self-interference. These distinctions concern scope rather than a claim of superiority over prior surveys.

The comparison motivates a joint treatment of space, air and ground interference, particularly space--air coupling, a common analytical notation, controlled quantitative illustrations, and recent regulatory developments. For relationship columns, in-depth coverage denotes substantive treatment of the interference mechanism, mitigation methods and limitations for each listed relationship; partial coverage denotes narrower treatment. Section~\ref{sec:emerging} and Table~\ref{tab:emerging} provide this treatment for R7--R10. Ratings are qualitative, not claims of exhaustive or equal-depth coverage. Ratings of earlier surveys are provisional scope assessments and require full-text confirmation.

\subsection{Contributions}\label{sec:intro:contrib}
This survey makes the following contributions.
\begin{enumerate}
  \item \emph{Scope and taxonomy.} We draw on 232 references, published mainly
  between 2019 and 2026, covering every pair of the space, air and ground
  layers. We organize them in a two-dimensional taxonomy of ten
  interference relationships (R1--R10) and four management philosophies
  (avoid, suppress, manage, exploit), complemented by analysis and
  regulation. Table~\ref{tab:relations} defines the relationships.
  \item \emph{Unified model.} We formulate a single signal-to-interference-plus-noise
  ratio (SINR) model in which
  the relationships are mapped to interference components and the philosophies act on
  complementary design variables, together with a canonical coexistence problem that
  provides a reference formulation for resource-management techniques
  (Section~\ref{sec:model}).
  \item \emph{Quantified trade-offs.} We analyze and simulate five
  representative trade-offs: the size of
  exclusion zones under mean and percentile criteria
  (Fig.~\ref{fig:exzone}), the robustness of ephemeris-aided nulling to
  direction errors (Fig.~\ref{fig:null}), the rate cost of statistical
  cross-system channel state information (CSI) (Fig.~\ref{fig:underlay}), the interior optimum of
  interference used for secrecy (Fig.~\ref{fig:greenjam}), and the
  cancellation required for full-duplex satellite terminals
  (Fig.~\ref{fig:fd}). An additional three-layer benchmark examines joint space--air suppression. The simulation scripts are provided with the
  paper.
  \item \emph{Regulation.} We review the international, US, European and
  3GPP frameworks as of December 2026, including the replacement of EPFD
  limits in the United States and WRC-27 agenda item~1.13, and relate the applicable protection requirements
  to the corresponding metrics in the model (Section~\ref{sec:reg}).
  \item \emph{Evidence-linked challenges.} We illustrate how individual modeling
  assumptions affect numerical results, and we list eleven open challenges,
  each tied to evidence in this survey and to a metric that future work
  should report (Section~\ref{sec:open}).
\end{enumerate}

\subsection{Survey Methodology}\label{sec:intro:method}
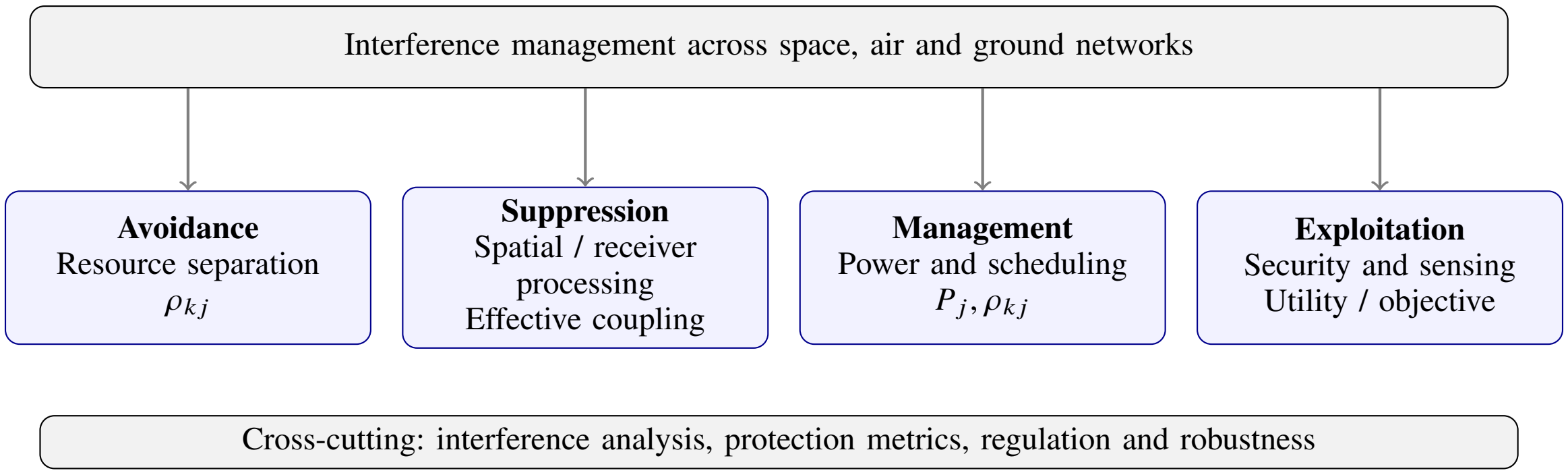
\begin{figure*}[!t]
\centering
\begin{tikzpicture}[every node/.style={font=\small}, family/.style={draw=blue!55!black,fill=blue!5,rounded corners,align=center,text width=3.35cm,minimum height=1.5cm}]
\node[draw,rounded corners,fill=black!5,minimum width=14.5cm,minimum height=.8cm] (top) {Interference management across space, air and ground networks};
\node[family,below=1cm of top,xshift=-5.7cm] (a) {\textbf{Avoidance}\\Resource separation\\$\rho_{kj}$};
\node[family,right=.3cm of a] (b) {\textbf{Suppression}\\Spatial / receiver processing\\Effective coupling};
\node[family,right=.3cm of b] (c) {\textbf{Management}\\Power and scheduling\\$P_j,\rho_{kj}$};
\node[family,right=.3cm of c] (d) {\textbf{Exploitation}\\Security and sensing\\Utility / objective};
\foreach \n in {a,b,c,d}{\draw[->,thick,gray] (top.south -| \n.north) -- (\n.north);}
\node[draw,rounded corners,fill=black!5,below=.65cm of b,xshift=1.9cm,minimum width=14.5cm,align=center] {Cross-cutting: interference analysis, protection metrics, regulation and robustness};
\end{tikzpicture}
\caption{Conceptual organization of the four complementary interference management philosophies.}
\label{fig:philosophies}
\end{figure*}

We searched arXiv, IEEE Xplore, institutional repositories and the
documents of the International Telecommunication Union (ITU), the US
Federal Communications Commission (FCC), the European Conference of
Postal and Telecommunications Administrations (CEPT) and the 3rd
Generation Partnership Project (3GPP) for work on interference,
coexistence and spectrum sharing in satellite, aerial and integrated
networks, limited mainly to 2019--2026, and added earlier works that
later papers build on. We then followed the reference lists of the
closest surveys. The current bibliography contains 232 entries, including surveys, technical studies and regulatory documents. The review is narrative and taxonomy-guided rather than a systematic review with a recorded screening protocol. No screening counts or per-reference classification ledger are available; consequently, category frequencies and claims of exhaustive coverage are avoided. Fig.~\ref{fig:philosophies} illustrates the four complementary philosophies. Studies are discussed by the interfering and protected entities, the mechanism used, its information requirements and its reported performance or protection metric. A study may inform more than one relationship or philosophy.

\begin{table}[!t]
\centering
\caption{List of acronyms.}
\label{tab:acronyms}
\scriptsize
\renewcommand{\arraystretch}{1.05}
\begin{tabular}{@{}p{1.7cm} p{6.3cm}@{}}
\toprule
Acronym & Definition\\
\midrule
ACIR & Adjacent-channel interference ratio\\
ACLR & Adjacent-channel leakage ratio\\
ACS & Adjacent-channel selectivity\\
AI & Agenda item\\
BH & Beam hopping\\
BS & Base station\\
CEPT & European Conference of Postal and Telecom. Administrations\\
CRB & Cram\'er--Rao bound\\
CSI(T) & Channel state information (at the transmitter)\\
D2D & Direct-to-device\\
DC-MSS-IMT & Direct connectivity between MSS space stations and IMT user equipment\\
DRL & Deep reinforcement learning\\
DVB-S2 & Digital Video Broadcasting--Satellite, second generation\\
ECC & Electronic Communications Committee (CEPT)\\
EPFD & Equivalent power flux density\\
ES & Earth station\\
FCC & US Federal Communications Commission\\
FR3 & Informal research designation for the upper mid-band\\
GEO & Geostationary Earth orbit\\
GNN & Graph neural network\\
GNSS & Global navigation satellite system\\
3GPP & 3rd Generation Partnership Project\\
GSM & Global System for Mobile Communications\\
GSO / NGSO & Geostationary / non-geostationary orbit\\
HAPS & High-altitude platform station\\
HIBS & HAPS as IMT base station\\
IMT & International Mobile Telecommunications\\
INR & Interference-to-noise ratio\\
IoT & Internet of Things\\
ISAC & Integrated sensing and communication\\
ISL & Inter-satellite link\\
ITNTN & Integrated terrestrial and non-terrestrial network\\
ITU(-R) & International Telecommunication Union (Radiocommunication Sector)\\
LEO & Low Earth orbit\\
LoS & Line of sight\\
LTE & Long Term Evolution\\
MC & Monte Carlo\\
MIMO & Multiple-input multiple-output\\
MMSE & Minimum mean-square error\\
MSS & Mobile-satellite service\\
NOMA & Non-orthogonal multiple access\\
NTN & Non-terrestrial network\\
OFDM & Orthogonal frequency-division multiplexing\\
PFD & Power flux density\\
PPP / BPP & Poisson / binomial point process\\
QoS & Quality of service\\
RAS & Radio astronomy service\\
RF & Radio frequency\\
RIS / BD-RIS & Reconfigurable intelligent surface / beyond-diagonal RIS\\
RSMA & Rate-splitting multiple access\\
SAGIN & Space-air-ground integrated network\\
SCS & Supplemental coverage from space\\
SIC & Successive interference cancellation\\
SINR / SNR & Signal-to-interference-plus-noise / signal-to-noise ratio\\
SLNR & Signal-to-leakage-plus-noise ratio\\
SLP & Symbol-level precoding\\
SU & Secondary user\\
SWIPT & Simultaneous wireless information and power transfer\\
TDD & Time-division duplexing\\
TIN & Treating interference as noise\\
UAV & Unmanned aerial vehicle\\
UE & User equipment\\
UMTS & Universal Mobile Telecommunications System\\
WMMSE & Weighted minimum mean-square error\\
WRC & World Radiocommunication Conference\\
\bottomrule
\end{tabular}
\end{table}

\subsection{Organization}\label{sec:intro:org}
Section~\ref{sec:model} presents the unified interference model.
Sections~\ref{sec:avoid}, \ref{sec:suppress}, \ref{sec:manage} and
\ref{sec:exploit} review avoidance, suppression, resource management and
exploitation, respectively. Section~\ref{sec:emerging} covers passive
services, jamming, self-interference and ISAC-induced interference.
Section~\ref{sec:reg} reviews regulation and standardization.
Section~\ref{sec:open} draws lessons, examines the sensitivity of
results to assumptions, and lists open challenges.
Section~\ref{sec:concl} concludes the paper. Table~\ref{tab:acronyms}
lists the acronyms used.


\section{A Unified Interference Model for SAGIN}\label{sec:model}
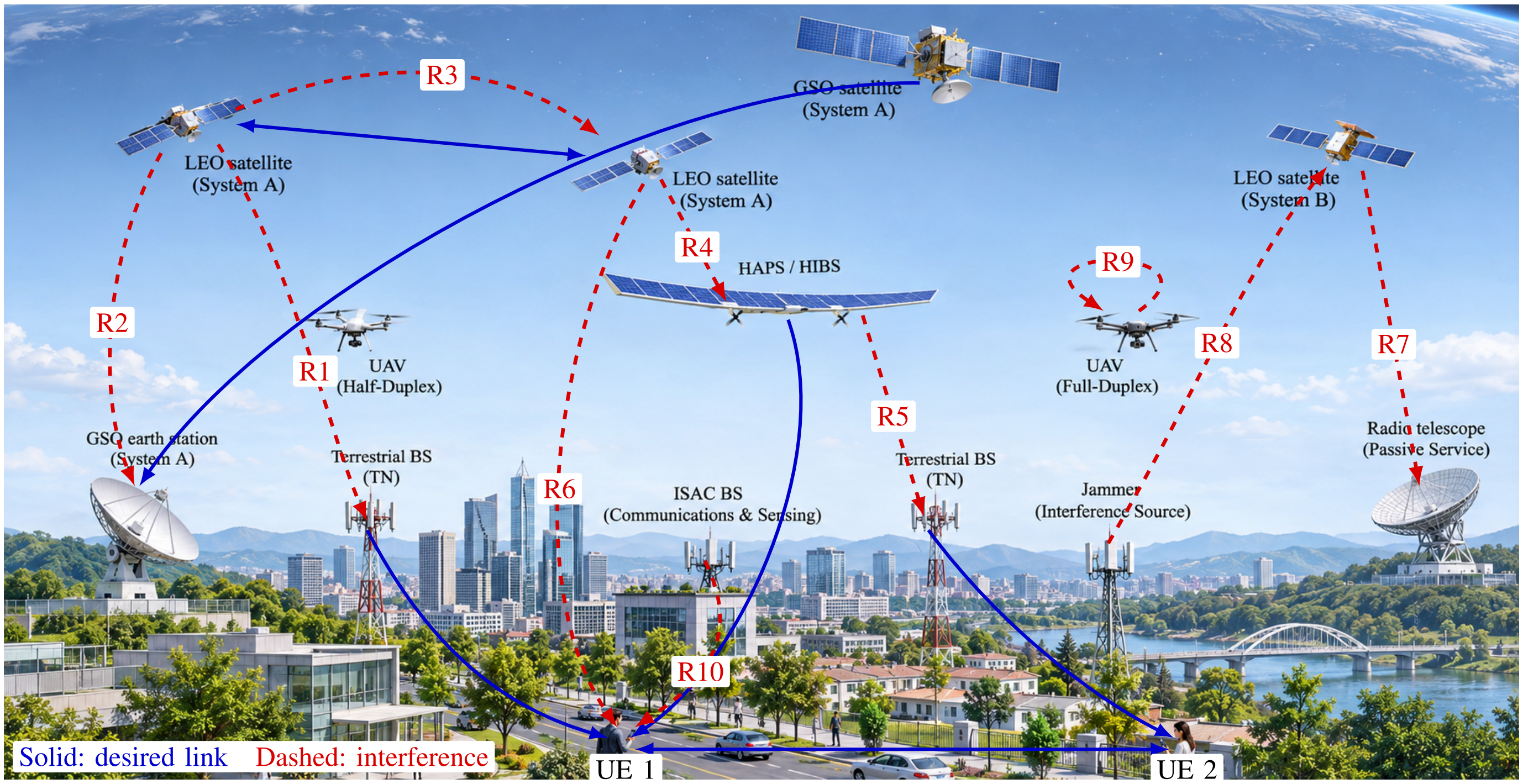
\begin{figure*}[!t]
\centering
\resizebox{\textwidth}{!}{%
\begin{tikzpicture}[x=1cm,y=1cm,>=latex,
 sig/.style={->,blue!80!black,line width=1.1pt},
 intf/.style={->,red!85!black,dashed,line width=1.2pt},
 lab/.style={fill=white,rounded corners=1pt,inner sep=2pt,font=\small},
 every node/.style={font=\small}]
\node[anchor=south west,inner sep=0] at (0,0) {\includegraphics[width=17.28cm,height=8.84cm]{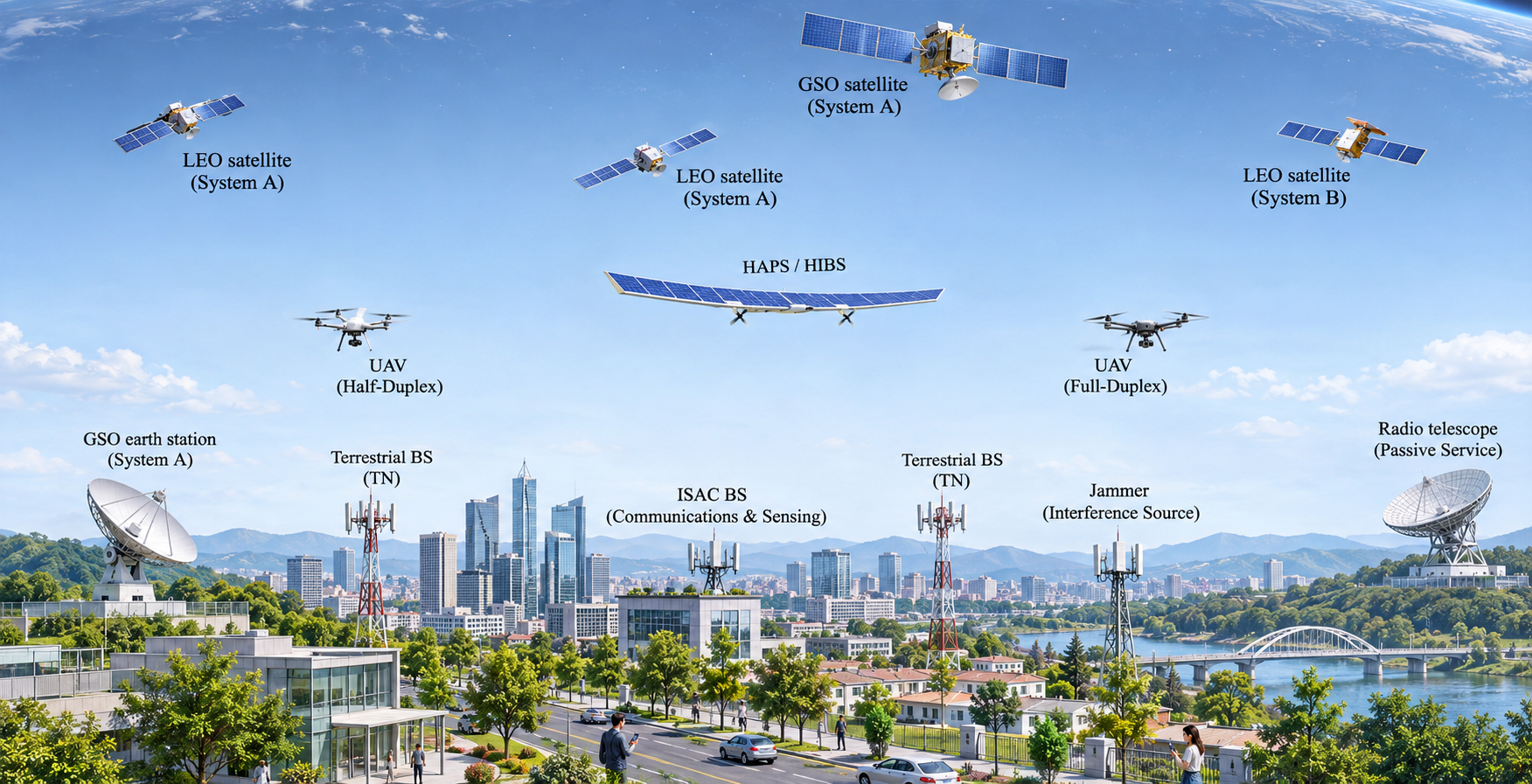}};
\draw[sig,<->] (2.65,7.48) -- (6.65,7.12);
\draw[sig] (10.45,7.95) .. controls (7.4,8.0) and (3.0,5.5) .. (1.55,3.35);
\draw[sig] (8.95,5.25) .. controls (9.5,3.7) and (8.4,1.3) .. (7.15,.48);
\draw[sig] (10.55,2.85) .. controls (11.4,1.7) and (12.5,.9) .. (13.35,.48);
\draw[sig] (4.15,2.85) .. controls (4.9,1.4) and (5.8,.8) .. (6.9,.48);
\draw[sig,<->] (7.2,.35) -- (13.3,.35);
\draw[intf] (2.45,7.25) .. controls (3.3,5.9) and (3.7,4.0) .. (4.15,2.95) node[lab,pos=.57] {R1};
\draw[intf] (1.8,7.15) .. controls (1.1,5.9) and (1.1,4.3) .. (1.5,3.35) node[lab,pos=.48] {R2};
\draw[intf] (2.65,7.65) .. controls (4.4,8.35) and (5.8,8.1) .. (6.8,7.35) node[lab,pos=.5] {R3};
\draw[intf] (7.5,6.85) -- (8.25,5.45) node[lab,pos=.55] {R4};
\draw[intf] (9.8,5.3) -- (10.5,3.0) node[lab,pos=.5] {R5};
\draw[intf] (7.3,6.8) .. controls (6.3,5.1) and (5.9,2.2) .. (7.0,.6) node[lab,pos=.55] {R6};
\draw[intf] (15.5,6.95) -- (16.15,3.35) node[lab,pos=.55] {R7};
\draw[intf] (12.6,2.7) .. controls (13.6,4.4) and (14.2,5.9) .. (15.1,7.0) node[lab,pos=.48] {R8};
\draw[intf] (12.95,5.35) .. controls (14.0,6.1) and (11.4,6.1) .. (12.55,5.35) node[lab,pos=.5] {R9};
\draw[intf] (8.0,2.5) .. controls (8.5,1.5) and (7.8,1.0) .. (7.2,.6) node[lab,pos=.55] {R10};
\node[lab] at (7.1,.12) {UE 1};
\node[lab] at (13.5,.12) {UE 2};
\node[lab,anchor=south west] at (.1,.08) {\textcolor{blue!80!black}{Solid: desired link}\quad\textcolor{red!85!black}{Dashed: interference}};
\end{tikzpicture}}
\caption{Illustrative urban SAGIN architecture (not to scale). AI-generated background with editable vector link annotations. R1--R10 follow Table~\ref{tab:relations}; R6 illustrates interference from a satellite using terrestrial IMT spectrum toward a terrestrial user, whereas the solid ground user-to-user link is distinct. R10 illustrates sensing-induced interference toward a communication receiver.}
\label{fig:arch}
\end{figure*}

This section introduces a single signal model that covers every
interference relationship surveyed in this paper. The model is a representative single-stream communication abstraction; passive receivers are evaluated using interference power rather than a desired communication SINR. The aim is twofold.
First, it gives a common notation for comparing techniques that the
literature analyzes under different assumptions. Second, it shows that
the four management philosophies used to organize
Sections~\ref{sec:avoid}--\ref{sec:exploit} act on different factors of
the same expression. Fig.~\ref{fig:arch} illustrates the
architecture and the interference relationships.

\subsection{Network Architecture and Notation}\label{sec:model:arch}
We consider three layers: a space layer $\Ls$ of GSO and NGSO satellites,
an air layer $\La$ of HAPS and
UAVs, and a ground layer $\Lg$ of terrestrial
BSs, user equipment (UEs), earth stations (ESs) and
gateways. Each node $n$ belongs to one layer $\ell(n)\in\{\Ls,\La,\Lg\}$
and to one operator or system $o(n)$. Let $\Tx(t)$ denote the set of
transmitters active at time $t$, and let $\Pset$ denote the set of
\emph{protected} receivers. A protected receiver is a node whose
interference level is bounded by a regulatory or contractual limit
rather than optimized, for example a GSO ES or a radio
telescope.

The distinction between transparent and regenerative payloads is important for interference coordination. In a transparent architecture, radio processing is largely anchored on the ground, whereas regenerative payloads can host processing functions on board. Feeder and service links therefore need separate interference budgets; inter-satellite connectivity may additionally support coordination in regenerative deployments. These architectural alternatives are described in the Release~16 NTN study~\cite{TR38821}. Neither architecture alone guarantees timely exchange of cross-operator channel information.

We write $\rho_{ij}\in[0,1]$ for the fraction of the
spectral and temporal resources of the link of transmitter $j$ that
overlaps those of receiver $i$. Thus $\rho_{ij}=0$ for orthogonal
allocations, $\rho_{ij}=1$ for full co-channel operation, and
intermediate values capture partial band overlap and adjacent-channel
leakage through the adjacent-channel interference ratio (ACIR).

\subsection{Link Gain}\label{sec:model:link}
The power received at node $i$ from transmitter $j$ is
\begin{equation}\label{eq:rxpower}
  P_{ij} = P_j\, G_j(\bm{\theta}_{ji})\, G_i(\bm{\theta}_{ij})\,
           \left(\frac{c}{4\pi f_c d_{ij}}\right)^{2}
           L^{\mathrm{atm}}_{ij}\, L^{\mathrm{sh}}_{ij}\, |h_{ij}|^2 ,
\end{equation}
where $P_j$ is the transmit power, $G_j(\cdot)$ and $G_i(\cdot)$ are the
transmit and receive antenna gains evaluated at the off-axis angles
$\bm{\theta}$ between boresight and the line joining the two nodes,
$f_c$ is the carrier frequency, $d_{ij}$ is the slant range,
$L^{\mathrm{atm}}_{ij}\le1$ collects gaseous, rain and other atmospheric
attenuation losses, $L^{\mathrm{sh}}_{ij}$ is large-scale shadowing (including
clutter loss), and $h_{ij}$ is the small-scale fading coefficient.
With multi-antenna nodes, $G_j(\bm{\theta}_{ji})|h_{ij}|^2$ is replaced by
$|\mathbf{h}_{ij}^{H}\mathbf{w}_j|^2$, where $\mathbf{w}_j$ is the
unit-norm beam direction of transmitter $j$, with $P_j$ accounting for transmit power. The power-bearing precoder is $\sqrt{P_j}\mathbf{w}_j$. For terrestrial and obstructed aerial links, the free-space factor may be replaced by a calibrated distance-dependent path gain.

\paragraph{Propagation fidelity and correlated impairments.}
The propagation model must distinguish wanted-link availability from interference protection. ITU-R P.618-14 addresses Earth--space link planning, whereas P.619-6 specifically addresses space--Earth interference evaluation~\cite{ITURP618,ITURP619}. Gas and rain attenuation can be parameterized using P.676-13 and P.838-3, respectively~\cite{ITURP676,ITURP838}. For dynamic coexistence studies, P.1853-2 provides methods for synthesizing time-varying tropospheric impairments~\cite{ITURP1853}. Scintillation may produce enhancement as well as fading and should be represented by a separate random gain when relevant, rather than a loss constrained to unity. Independent draws of atmospheric attenuation across desired and interfering paths need not reproduce the joint tail of SINR; shared weather and geometry should be retained when evaluating outage or protection percentiles. The simplified numerical benchmarks in this survey are not substitutes for these propagation procedures.

\paragraph{Antenna-pattern fidelity and terrestrial coupling.}
For interference assessment, the relevant gain is the gain toward the victim, not the serving-link peak gain. In the absence of measured patterns, ITU-R S.465-6 provides an FSS earth-station reference pattern for 2--31 GHz, while F.1336-5 provides reference patterns for applicable fixed and mobile antennas from 400 MHz to about 70 GHz~\cite{ITURS465,ITURF1336}. These models are service-specific and should not be substituted indiscriminately for satellite payload patterns or electronically steered arrays. For surface-to-surface interference, ITU-R P.452-18 provides a prediction procedure that includes mechanisms beyond free-space propagation~\cite{ITURP452}. A reproducible coexistence evaluation should identify the pattern source, pointing convention, sidelobe assumptions, propagation model, bandwidth and time percentage; otherwise, equal nominal INR thresholds need not imply comparable protection.

The layers differ mainly in the statistics of $d_{ij}$ and $h_{ij}$.
\begin{itemize}
  \item \emph{Space links.} For LEO links the slant range at elevation
  $\varepsilon$ and orbit altitude $H_{\mathrm{s}}$ is
  $d=\sqrt{r_{\mathrm{E}}^2\sin^2\varepsilon+H_{\mathrm{s}}^2+2r_{\mathrm{E}}H_{\mathrm{s}}}-r_{\mathrm{E}}\sin\varepsilon$,
  where $r_{\mathrm{E}}$ is the Earth radius. Fading is commonly modeled as
  shadowed-Rician~\cite{Abdi2003}. The power gain $x=|h|^2$ then has
  probability density function
  \begin{equation}\label{eq:sr}
    f_{|h|^2}(v)=\frac{1}{\Upsilon}\left(\frac{m\Upsilon}{m\Upsilon+\Omega}\right)^{m}
    e^{-v/\Upsilon}\,{}_1F_1\!\left(m;1;\frac{\Omega\, v}{\Upsilon(m\Upsilon+\Omega)}\right),
  \end{equation}
  for $v\ge0$. Here $\Upsilon$ is the average power
  of the scattered component, $\Omega$ that of the line-of-sight (LoS)
  component, $m$ the Nakagami parameter, and ${}_1F_1$ the confluent
  hypergeometric function. The 3GPP NTN channel model~\cite{TR38811} is
  the reference for system-level studies.
  \item \emph{Air links.} For air-to-ground links the LoS probability is
  often taken to be a sigmoid in the elevation angle $\varepsilon$ (in
  degrees)~\cite{AlHourani2014},
  \begin{equation}\label{eq:plos}
    \mathbb{P}_{\mathrm{LoS}}(\varepsilon)=\frac{1}{1+\nu_1\exp\!\left(-\nu_2(\varepsilon-\nu_1)\right)} ,
  \end{equation}
  where $\nu_1$ and $\nu_2$ depend on the environment. For fixed horizontal separation, since
  $\mathbb{P}_{\mathrm{LoS}}$ grows with altitude, an aerial node is
  seen in LoS by many co-channel ground cells. This is the root cause of
  the air-to-ground interference reviewed in Section~\ref{sec:suppress}.
  \item \emph{Ground links} follow the 3GPP terrestrial models, typically
  with Rayleigh or Rician fading and distance-dependent path loss.
\end{itemize}

\subsection{Unified SINR}\label{sec:model:sinr}
Consider receiver $k$ served by transmitter $j_k$. Its
SINR is
\begin{equation}\label{eq:sinr}
  \SINR_k=\frac{P_{k,j_k}}
  {N_k + I^{\mathrm{intra}}_k + I^{\mathrm{sys}}_k + I^{\mathrm{layer}}_k
   + I^{\mathrm{SI}}_k + I^{\mathrm{J}}_k + I^{\mathrm{S}}_k},
\end{equation}
where $N_k=k_BT_kB_k$ is the thermal noise power, with $k_B$ the
Boltzmann constant, $T_k$ the system noise temperature and $B_k$ the
bandwidth. For each receiver, let $\mathcal{C}_k$ contain only undesired external communication streams, excluding the desired stream, intentional jamming, sensing-only components and local transmissions. The index $j$ in the following sums denotes a stream and inherits the layer and operator of its transmitter. Distinct ISAC waveform components are assigned once; a shared waveform is counted only once according to its role at the receiver. Under uncorrelated interference components, the interference terms are
\begin{align}
  I^{\mathrm{intra}}_k &= \sum_{j\in\mathcal{C}_k:\,
     o(j)=o(j_k),\,\ell(j)=\ell(j_k)} \rho_{kj}\,P_{kj},\label{eq:intra}\\
  I^{\mathrm{sys}}_k &= \sum_{j\in\mathcal{C}_k:\,
     o(j)\neq o(j_k),\,\ell(j)=\ell(j_k)} \rho_{kj}\,P_{kj},\label{eq:sys}\\
  I^{\mathrm{layer}}_k &= \sum_{j\in\mathcal{C}_k:\,
     \ell(j)\neq\ell(j_k)} \rho_{kj}\,P_{kj}.\label{eq:layer}
\end{align}
The term $I^{\mathrm{intra}}_k$ is interference from the serving transmitter's
system and layer, such as inter-beam and inter-satellite interference in
a constellation or inter-cell interference among UAV BSs.
$I^{\mathrm{sys}}_k$ comes from other operators in the same layer, such
as GSO--NGSO and NGSO--NGSO interference. $I^{\mathrm{layer}}_k$ couples
the layers and can represent satellite--terrestrial, space--air and
air--ground terms. The remaining three terms are
\begin{equation}\label{eq:other}
  I^{\mathrm{SI}}_k=\frac{P_k}{\chi_k},\qquad
  I^{\mathrm{J}}_k=\sum_{q\in\mathcal{J}}\rho_{kq}P_{kq},\qquad
  I^{\mathrm{S}}_k=\sum_{j\in\Tx^{\mathrm{rad}}}\rho_{kj}P_{kj}.
\end{equation}
Here $I^{\mathrm{SI}}_k$ is residual self-interference at a full-duplex
node transmitting with power $P_k$ after cancellation depth $\chi_k$.
$I^{\mathrm{J}}_k$ is intentional interference from a set of jammers
$\mathcal{J}$. $I^{\mathrm{S}}_k$ is interference from sensing
(radar or ISAC) waveforms transmitted by the set
$\Tx^{\mathrm{rad}}$; when $k$ is itself a sensing receiver, the
communication signals take this role instead, and are excluded from $\mathcal{C}_k$ accordingly. The jamming and sensing sets exclude local and desired components and are disjoint. Set $I_k^{\mathrm{SI}}=0$ for a half-duplex receiver. For coherent joint transmission, the desired power is the squared magnitude of the sum of the desired complex amplitudes, rather than a sum of received powers.
The taxonomy describes physical coexistence scenarios, whereas the SINR partition is relative to the serving stream; a scenario can therefore map to different terms depending on association. Passive-service interference is evaluated directly at the protected receiver. Table~\ref{tab:relations} maps the ten interference relationships
R1--R10 of our taxonomy onto~\eqref{eq:sinr}.

\begin{table}[!t]
\centering
\caption{Interference relationships R1--R10 and their terms in~\eqref{eq:sinr}.}
\label{tab:relations}
\footnotesize
\setlength{\tabcolsep}{3pt}
\resizebox{\columnwidth}{!}{%
\begin{tabular}{@{}l l l l@{}}
\toprule
 & Relationship & Term & Typical victim metric\\
\midrule
R1 & Satellite--terrestrial & $I^{\mathrm{layer}}$ & INR (service-specific limit) \\
R2 & GSO/NGSO, NGSO/NGSO & $I^{\mathrm{sys}}$ & EPFD, $\Delta T/T$ \\
R3 & Inter-beam, inter-satellite, feeder & $I^{\mathrm{intra}}$ & SINR, $C/I$ \\
R4 & Space--air, multi-layer & $I^{\mathrm{layer}}$ & $I\le I^{\mathrm{th}}$ \\
R5 & Air--ground (UAV, HAPS) & $I^{\mathrm{layer}}$, $I^{\mathrm{intra}}$ & uplink interference rise \\
R6 & Satellite D2D in IMT bands & $I^{\mathrm{layer}}$ & aggregate $\INR$, power flux density (PFD) \\
R7 & Passive services (RAS) & $I_p$ & EPFD, data loss \\
R8 & Jamming & $I^{\mathrm{J}}$ & $J/S$, secrecy rate \\
R9 & Self-interference & $I^{\mathrm{SI}}$ & residual SI \\
R10 & ISAC-induced & $I^{\mathrm{S}}$ & rate vs.\ Cram\'er--Rao bound (CRB) \\
\bottomrule
\end{tabular}}
\end{table}

\subsection{Protection Metrics}\label{sec:model:metrics}
For a protected receiver $p\in\Pset$ the design target is a cap on
interference, not the SINR. Three forms of cap are common. The first is
the interference-to-noise ratio (INR),
\begin{equation}\label{eq:inr}
  \INR_p=\frac{I_p}{N_p}=\frac{I_p}{k_BT_pB_p}\le\INR^{\mathrm{th}},
\end{equation}
used in terrestrial sharing studies. Values such as $-6$ and $-10$~dB are illustrative protection criteria; the applicable threshold depends on the service and assessment methodology~\cite{NTIA2005}. The
second is the equivalent noise-temperature increase
$\Delta T_p/T_p=I_p/(k_BT_pB_p)$, which equals the linear INR (multiply by 100 for a percentage), as in satellite coordination. The
third is the EPFD defined in Article~22 of the
ITU Radio Regulations~\cite{ITURR22} for NGSO emissions received by a
GSO ES,
\begin{equation}\label{eq:epfd}
  \EPFD=10\log_{10}\!\left[\sum_{j=1}^{V}10^{P_j/10}\,
  \frac{G_j(\theta_{jp})}{4\pi d_{jp}^{2}}\,
  \frac{G_p(\theta_{pj})}{G_{p,\max}}\right],
\end{equation}
in dB(W/m$^2$) within a reference bandwidth. Here $V$ is the number of
visible NGSO satellites, $P_j$ is in dBW, $\theta_{jp}$ is the off-axis
angle of satellite $j$'s antenna towards the ES, and
$\theta_{pj}$ is the off-axis angle of the ES's antenna towards
satellite $j$. EPFD limits are specified as statistical masks, that is,
levels not to be exceeded for more than a given percentage of time.
Section~\ref{sec:reg} reviews the recent revisions by the FCC.

\subsection{Aggregate Interference with Stochastic Geometry}\label{sec:model:sg}
Large constellations and dense aerial deployments make deterministic
summation in~\eqref{eq:intra}--\eqref{eq:layer} intractable for design
insight. A common alternative models satellite positions as a binomial
point process (BPP) on a sphere of radius $r_{\mathrm{E}}+H_{\mathrm{s}}$ and terrestrial or
aerial interferers as Poisson point processes (PPPs)~\cite{Okati2020,Kim2024SG}.
For a PPP $\mathcal{Y}$ of density $\lambda$ with i.i.d.\ fading and transmit
power $P$, the Laplace transform of the aggregate interference at the
origin is
\begin{equation}\label{eq:laplace}
  \mathcal{L}_{I}(\varsigma)=\exp\!\left(-\lambda\int_{\mathbb{R}^2}
  \left(1-\E_{h}\!\left[e^{-\varsigma Pg(\mathbf{y})|h|^2}\right]\right)\mathrm{d}\mathbf{y}\right),
\end{equation}
where $g(\mathbf{y})$ is the path gain, including antenna gains, at location
$\mathbf{y}$, and $\varsigma$ is the transform variable.
With Rayleigh fading on the serving link at distance $d$, the coverage
probability follows as
\begin{equation}\label{eq:cov}
  \mathbb{P}(\SINR>\gamma_{\mathrm{th}})=\E_{d}\!\left[e^{-\frac{\gamma_{\mathrm{th}} N}{Pg(d)}}\,
  \mathcal{L}_{I\mid d}\!\left(\frac{\gamma_{\mathrm{th}}}{Pg(d)}\right)\right],
\end{equation}
where $\gamma_{\mathrm{th}}$ is the SINR threshold. The expression assumes independent exponential desired-link fading and a conditional interference transform given the serving distance; association-induced exclusion must be included in that transform. For shadowed-Rician links the corresponding expressions use the series
form of~\eqref{eq:sr}. Such results are the analytic counterpart of the
``Analyze'' column of our taxonomy. They also set the separation
distances and exclusion zones used by the avoidance techniques.

\subsection{How the Four Philosophies Act on the Model}\label{sec:model:phil}
The SINR model~\eqref{eq:sinr} gives a compact definition of each management
philosophy in terms of the quantity it changes.
\begin{itemize}
  \item \textbf{Avoid}: reduce resource overlap or geometric coupling for harmful
  pairs $(k,j)$, through frequency planning, beam hopping (BH), exclusion and
  protection zones, satellite selection at in-line events, or time-division
  duplexing (TDD) alignment (Section~\ref{sec:avoid}).
  \item \textbf{Suppress}: reduce the coupling $|\mathbf{h}_{kj}^{H}\mathbf{w}_j|^2$
  or the antenna gains $G_j(\bm{\theta}_{jk})$ without necessarily changing $\rho_{kj}$,
  through precoding, ephemeris-aided nulling, reconfigurable intelligent surfaces (RISs) and movable or fluid
  antennas, and successive interference cancellation (SIC)
  (Section~\ref{sec:suppress}).
  \item \textbf{Manage}: choose powers and resources jointly so that
  interference is held below a cap instead of removed. The canonical
  coexistence problem is
  \begin{equation}\label{eq:canon}
  \begin{aligned}
    \max_{\{P_j,\mathbf{w}_j,\rho\}}\ & \sum_{k}\omega_k\log_2\!\left(1+\SINR_k\right)\\
    \text{s.t.}\ & \Pr\!\left\{I_p>I^{\mathrm{th}}_p\right\}\le\zeta_p,\ \forall p\in\Pset,\\
    & 0\le P_j\le P^{\max}_j,\quad \|\mathbf{w}_j\|^2=1,\ \forall j,\\
& \rho_{kj}\in[0,1],
  \end{aligned}
  \end{equation}
  with weights $\omega_k$ and outage tolerance $\zeta_p$. Cognitive
  underlay with an interference-temperature constraint, rate-splitting
  and non-orthogonal multiple access (RSMA, NOMA), game-theoretic and
  learning-based allocation can be related to~\eqref{eq:canon}, with extensions for stream decoding, association, trajectory, surface configuration and scheduling
  (Section~\ref{sec:manage}). The probabilistic constraint captures
  imperfect CSI and ephemeris errors. With
  $\zeta_p=0$ it requires almost-sure protection under the specified distribution; deterministic worst-case protection instead requires the cap for every realization in a stated uncertainty set.
  \item \textbf{Exploit}: move part of an interference term into the
  numerator or the objective. Examples are artificial noise that degrades
  an eavesdropper, constructive interference precoding, and interference
  reused as an illuminator for sensing (Section~\ref{sec:exploit}).
\end{itemize}
Applicable regulation and coordination agreements (Section~\ref{sec:reg}) determine the thresholds
$I^{\mathrm{th}}_p$, $\INR^{\mathrm{th}}$ and the EPFD masks within which
all four philosophies must operate. Analysis provides the distributions
of $I_p$ needed to evaluate the constraint in~\eqref{eq:canon}.


\section{Interference Avoidance}\label{sec:avoid}
Avoidance keeps interfering signals apart instead of cancelling them. In
the model of Section~\ref{sec:model}, ideal time--frequency separation sets the overlap factor to $\rho_{kj}=0$ for selected pairs $(k,j)$. Geographic and spatial avoidance instead reduce coupling and need not eliminate interference. The rules differ in the domain
in which separation is enforced: frequency and time, beam footprint,
geography, or orbital geometry. Avoidance needs little CSI and no signal processing at the victim, which explains
its dominance in regulation and early deployments. Its cost is that
resources are withheld for the worst case: many reviewed designs combine avoidance with power control or beamforming.
Table~\ref{tab:avoid} summarizes the techniques.

\subsection{Spectrum Segmentation and Duplex Alignment}\label{sec:avoid:spec}
The simplest rule is a static band plan: $\rho_{kj}=0$ whenever $k$ and
$j$ belong to different systems. Band segmentation is the default
coexistence mechanism for mobile-satellite service (MSS) and terrestrial
mobile service, and the 3GPP NTN coexistence studies~\cite{TR38863}
derive the adjacent-channel leakage ratios that make the residual
$\rho_{kj}>0$ acceptable at band edges. Dynamic versions partition the
spectrum per region or per time slot. Hierarchical deep reinforcement
learning (DRL) has been used to allocate spectrum regionally among LEO, HAPS,
UAV and terrestrial BSs~\cite{Umer2025,Mohsin2025}, and
multi-domain resource allocation combining power, frequency hopping,
channel selection and reuse planning has been proposed for two NGSO
constellations sharing spectrum with terrestrial BSs~\cite{Ding2024}.

TDD adds a temporal dimension. Terrestrial TDD
networks are synchronized so that no BS receives while a
neighbor transmits. A satellite with a propagation delay of several
milliseconds cannot meet this alignment, so its downlink can fall into
the terrestrial uplink slot and raise the base-station noise floor. Lee
\emph{et al.}~\cite{Lee2025TDD} analyze whether TDD can be used in LEO
satellite systems and identify the guard-time overhead as the main
obstacle. The same mechanism underlies the objections of terrestrial
operators to supplemental coverage from space (SCS) in TDD mid-band
spectrum~\cite{ComSocD2D2026}.

\subsection{Beam Hopping and Footprint Scheduling}\label{sec:avoid:bh}
BH illuminates only a subset of cells in each time slot.
Let $y_{b,t}\in\{0,1\}$ indicate that beam $b$ is active in slot $t$.
For two beams $b,b'$ whose footprints overlap, or for a beam $b$ whose
footprint contains a protected receiver $p$, BH enforces
\begin{equation}\label{eq:bh}
  y_{b,t}+y_{b',t}\le1,\qquad y_{b,t}\,\mathbb{1}\{p\in\mathcal{F}_b\}=0,
\end{equation}
where $\mathcal{F}_b$ is the footprint of beam $b$. Constraint~\eqref{eq:bh}
is a graph-coloring condition on the beam conflict graph. It is usually
combined with a traffic-matching objective. BH was first studied for
intra-system interference~\cite{Tian2019} and then extended to spectrum
sharing with GEO systems~\cite{Tang2021,Sensors2022BH}, to multiple
cooperating satellites with load balancing~\cite{Lin2023BH,Huang2026BH},
and to joint control of handover frequency and inter-satellite
interference~\cite{Sun2024BH}. The cost is a lower revisit rate per
cell: a cell lit for a fraction $\upsilon$ of slots receives at most $\upsilon$ of
the capacity it would get with a static beam.

Recent beam-hopping designs extend avoidance beyond a single satellite: adjacent-satellite scheduling accounts for traffic demand while protecting GSO links \cite{ZhangAdjacent2026}, whereas multidimensional resource scheduling couples beam activation with limited onboard resources \cite{GuoScheduling2026}. For coexisting NGSO constellations, electromagnetic interference maps can inform user association and beam activation \cite{YangMap2026}. Chance-constrained joint beam-hopping and power allocation explicitly addresses incumbent protection \cite{ZhuRobustBH2026}. These approaches differ in the information needed about the victim system; map-based or predictive decisions should therefore be evaluated under stale interference information, and protection should be assessed independently of traffic satisfaction.

\subsection{Exclusion Zones and Separation Distances}\label{sec:avoid:ez}
\begin{figure}[!t]
\centering
\includegraphics[width=\columnwidth]{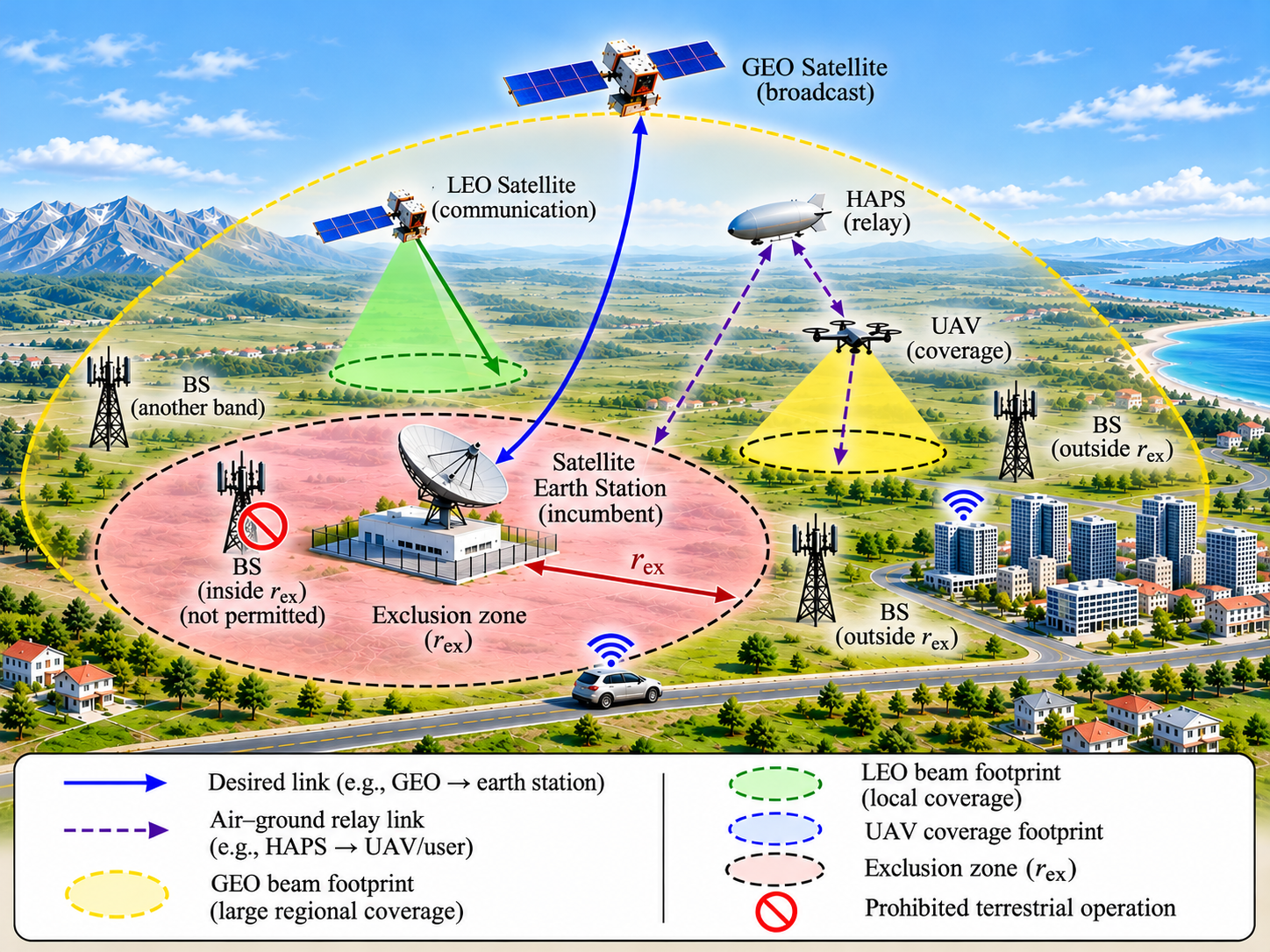}
\caption{Illustrative interference avoidance in SAGIN through geographic exclusion, frequency separation, and spatial reuse. The exclusion rule applies to co-channel terrestrial transmissions; operation outside the zone remains subject to applicable interference limits.}
\label{fig:avoidance_scenario}
\end{figure}

An exclusion zone switches off co-channel transmitters within radius
$r_{\mathrm{ex}}$ of a protected receiver: $\rho_{pj}=0$ if
$d_{pj}<r_{\mathrm{ex}}$. Figure~\ref{fig:avoidance_scenario} illustrates this principle for an incumbent satellite earth station: co-channel terrestrial BS transmissions are excluded within the protection radius, while frequency separation and spatial reuse enable complementary coverage. The footprints are schematic and not to scale.
For satellite downlinks interfering with
terrestrial users, the separation distance is set by the satellite beam
pattern and the user's position relative to the beam
edge~\cite{Zhang2025Sband}. Kim \emph{et al.}~\cite{KimD2024} and Okati
\emph{et al.}~\cite{Okati2024} quantify the corresponding trade-off with
stochastic geometry for LEO and S-band scenarios. For radio astronomy,
orientation-based dynamic protection zones adapt the zone to the
telescope pointing and the satellite position~\cite{RASzone2024}.

Shang \emph{et al.}~\cite{ShangSPHP2026} model satellite availability under three-dimensional conical protection zones using a spherical Poisson hole process. Unlike independent thinning, this approach explicitly represents geometry-dependent exclusion. Its coverage and area-rate metrics complement the local interference threshold used below; comparisons should preserve the same spectrum allocation and protected-user requirements.

\emph{Sizing an exclusion zone.} Consider a protected ground receiver,
such as an ES, surrounded by terrestrial BSs that
form a PPP of density $\lambda$ outside radius
$r_{\mathrm{ex}}$. Each BS transmits power $P$ with antenna
gain $G_t$ toward the victim, the victim's gain toward the horizon is
$G_r$, and the path gain is $\kappa_0r^{-\alpha}$ with $\alpha>2$. By
Campbell's theorem, the mean aggregate interference is
\begin{equation}\label{eq:meanI}
  \E[I]=2\pi\lambda PG_tG_r\kappa_0\int_{r_{\mathrm{ex}}}^{\infty}r^{1-\alpha}\,\mathrm{d}r
       =\frac{2\pi\lambda PG_tG_r\kappa_0}{\alpha-2}\,r_{\mathrm{ex}}^{2-\alpha}.
\end{equation}
Imposing $\E[I]\le\INR^{\mathrm{th}}N$ gives the minimum radius
\begin{equation}\label{eq:Rex}
  r_{\mathrm{ex}}=\left(\frac{2\pi\lambda PG_tG_r\kappa_0}{(\alpha-2)\,\INR^{\mathrm{th}}N}\right)^{\frac{1}{\alpha-2}} .
\end{equation}
Two consequences follow. First, $r_{\mathrm{ex}}$ grows as
$\lambda^{1/(\alpha-2)}$, which is fast in near LoS
environments: as $\alpha\to2$ the zone diverges. Second, \eqref{eq:Rex}
bounds only the mean. Protection criteria are stated as percentiles, and
the heavy tail of $I$ means the mean rule underestimates the radius.

\begin{figure}[!t]
\centering
\begin{tikzpicture}
\begin{loglogaxis}[
  width=\columnwidth, height=0.72\columnwidth,
  xlabel={Base-station density $\lambda$ (BS/km$^2$)},
  ylabel={Exclusion radius $r_{\mathrm{ex}}$ (km)},
  grid=both, grid style={gray!25}, minor grid style={gray!12},
  legend style={font=\scriptsize, at={(0.5,-0.24)}, anchor=north, cells={anchor=west}, legend columns=2, /tikz/every even column/.append style={column sep=2pt}},
  tick label style={font=\footnotesize}, label style={font=\footnotesize},
  xmin=0.1, xmax=10]
\addplot[blue, thick] table[x=lam, y=a3.5_i6] {data/exzone.dat};
\addlegendentry{$\alpha=3.5$, $-6$ dB, mean}
\addplot[blue, thick, dashed] table[x=lam, y=a3.5_i10] {data/exzone.dat};
\addlegendentry{$\alpha=3.5$, $-10$ dB, mean}
\addplot[blue, only marks, mark=o] table[x=lam, y=q_a3.5_i6] {data/exzone_mc.dat};
\addlegendentry{$\alpha=3.5$, $-6$ dB, MC 95\%}
\addplot[blue, only marks, mark=square] table[x=lam, y=q_a3.5_i10] {data/exzone_mc.dat};
\addlegendentry{$\alpha=3.5$, $-10$ dB, MC 95\%}
\addplot[red, thick] table[x=lam, y=a4.0_i6] {data/exzone.dat};
\addlegendentry{$\alpha=4$, $-6$ dB, mean}
\addplot[red, thick, dashed] table[x=lam, y=a4.0_i10] {data/exzone.dat};
\addlegendentry{$\alpha=4$, $-10$ dB, mean}
\end{loglogaxis}
\end{tikzpicture}
\caption{Exclusion radius around a C-band ES versus terrestrial
base-station density. Lines: mean-interference rule~\eqref{eq:Rex}.
Markers: radius meeting the INR threshold in 95\% of MC
realizations (Rayleigh fading). Parameters are given in
Section~\ref{sec:avoid:ez}.}
\label{fig:exzone}
\end{figure}
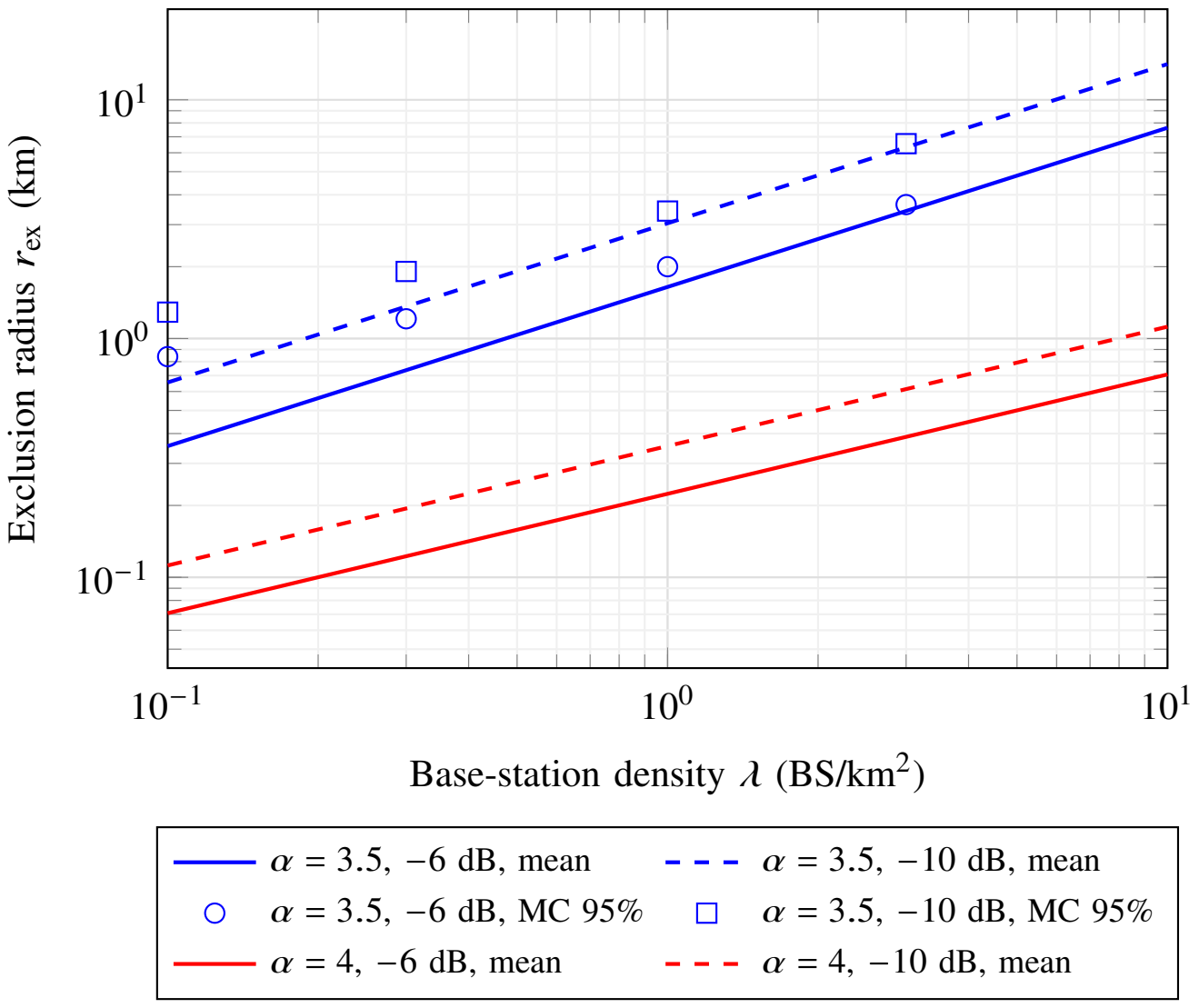

Fig.~\ref{fig:exzone} illustrates both effects for a C-band ES
at 3.7~GHz with noise temperature 150~K and bandwidth 20~MHz. The BSs transmit 46~dBm with $-10$~dB of antenna gain toward the station,
and the station has 0~dBi gain toward the horizon. With $\alpha=3.5$ and
$\INR^{\mathrm{th}}=-6$~dB, the mean rule~\eqref{eq:Rex} gives
1.65~km at 1~BS/km$^2$. A Monte Carlo (MC) evaluation with Rayleigh fading
shows that the 95th-percentile requirement needs 2.0~km, about
20\% more. The gap widens at low density, reaching a factor of 2.4 at
0.1~BS/km$^2$, because a few close interferers then dominate the tail.
For $\alpha=4$ at the same density and threshold the
mean-based radius is exceeded in about 23\% of network realizations. Tightening the threshold from
$-6$ to $-10$~dB nearly doubles the radius. The area withheld from the
terrestrial network grows with $r_{\mathrm{ex}}^2$, which is why static
exclusion zones scale poorly to dense deployments.

\subsection{Orbital and Geometric Avoidance}\label{sec:avoid:geo}
NGSO systems that share bands with GSO networks must protect GSO ESs during \emph{in-line events}, when an NGSO satellite passes close
to the line between a GSO ES and its satellite. Let
$\theta_{pj}(t)$ be the angle, seen from GSO ES $p$, between the
GSO satellite and NGSO satellite $j$, that is, the off-axis angle of the
station's antenna toward satellite $j$ as in~\eqref{eq:rxpower}. GSO arc avoidance enforces
\begin{equation}\label{eq:arc}
  \rho_{pj}(t)=0\quad\text{whenever}\quad \theta_{pj}(t)<\theta^{\mathrm{th}} ,
\end{equation}
so that NGSO beams are switched off or handed over within the exclusion
angle $\theta^{\mathrm{th}}$. Progressive pitch, used by OneWeb, tilts
satellites with latitude so that their beams never point toward the GSO
arc. Its design has been formulated as an optimization of the tilt
profile that keeps coverage seamless~\cite{OneWebPitch2022}. Beam steering
away from the GSO direction during in-line events has been shown to be a
feasible alternative for Ku-band LEO systems~\cite{Hills2022}, and the
cost of arc avoidance in aggregate EPFD terms has been analyzed jointly
with beamforming and user association~\cite{ThesisGSO2025}.

Between NGSO systems the same idea becomes \emph{satellite selection}:
when several satellites are visible, a ground terminal is served by one
whose link does not point toward the other system's users. Kim
\emph{et al.}~\cite{KimTWC2026} study this for dense LEO systems in the
20~GHz band, taking Kuiper protecting Starlink users as the example.
Within a single system, handover can likewise separate gateway feeder
links from user links that share frequencies~\cite{Mendonca2023}, and
coordinated handover has been used to manage intra- and inter-system
interference jointly while protecting GEO ground
stations~\cite{Zhang2023CIIM}.

\subsection{Database and Geolocation-Based Access}\label{sec:avoid:db}
A geolocation database stores the positions and protection criteria of
incumbents, and transmitters query it before accessing spectrum. This is
the mechanism used for terrestrial sharing in TV white space and in the
US Citizens Broadband Radio Service, and it extends naturally to
satellites because ephemerides are known in advance. An orbit-aware
controller can compute, per time slot, which beams would violate a
terrestrial protection requirement and adjust them~\cite{LLM2026}.
Localization of unknown emitters closes the loop: time- and
frequency-difference-of-arrival from LEO receivers can geolocate
terrestrial interference sources~\cite{Clements2023,Murrian2021}, which
can then be entered in the database.

\begin{table*}[!t]
\centering
\caption{Avoidance-based techniques.}
\label{tab:avoid}
\footnotesize
\renewcommand{\arraystretch}{1.15}
\begin{tabular}{@{}p{2.43cm} p{1.21cm} p{3.36cm} p{3.36cm} p{3.17cm} p{1.87cm}@{}}
\toprule
Technique & Relations & Avoidance rule ($\rho_{kj}=0$ when\ldots) & Strength & Cost or limitation & Refs.\\
\midrule
Band segmentation, regional allocation & R1, R4, R6 & $k$ and $j$ in different systems or regions & No coordination at run time & Static waste of spectrum; guard bands & \cite{TR38863,Umer2025,Mohsin2025,Ding2024}\\
TDD alignment & R1, R6 & uplink and downlink slots do not overlap & Removes BS-to-BS and satellite-to-BS coupling & Guard time grows with propagation delay & \cite{Lee2025TDD,ComSocD2D2026}\\
BH & R2, R3 & conflicting beams lit in different slots, \eqref{eq:bh} & Matches capacity to demand & Revisit delay; combinatorial scheduling & \cite{Tian2019,Tang2021,Sensors2022BH,Lin2023BH,Sun2024BH,Huang2026BH}\\
Exclusion and protection zones & R1, R7 & $d_{pj}<r_{\mathrm{ex}}$, \eqref{eq:Rex} & Simple, auditable & Area loss grows with $r_{\mathrm{ex}}^2$; worst-case design & \cite{Zhang2025Sband,KimD2024,Okati2024,RASzone2024}\\
GSO arc avoidance, progressive pitch & R2 & $\theta_{pj}<\theta^{\mathrm{th}}$, \eqref{eq:arc} & Reduces alignment risk; EPFD verification required & Coverage gaps at low latitudes; extra satellites & \cite{OneWebPitch2022,Hills2022,ThesisGSO2025}\\
Satellite selection, handover & R2, R3 & serving satellite points away from victims & Exploits constellation diversity & Requires dense constellation and coordination & \cite{KimTWC2026,Mendonca2023,Zhang2023CIIM}\\
Geolocation database & R1, R7 & incumbent within protection contour & Dynamic, uses known ephemerides & Needs accurate incumbent data & \cite{LLM2026,Clements2023,Murrian2021}\\
\bottomrule
\end{tabular}
\end{table*}

\subsection{Lessons Learned}\label{sec:avoid:lessons}
\begin{itemize}
  \item Geometry-based avoidance can operate without instantaneous victim-link CSI,
  which is why regulators rely on it. Its rules are also the easiest to
  verify: an exclusion zone or an arc-avoidance angle can be audited,
  whereas a precoder cannot.
  \item The cost is set by the worst case. Exclusion radii scale as
  $\lambda^{1/(\alpha-2)}$ and grow sharply in LoS conditions,
  and percentile-based criteria add a further margin over mean-based
  designs, as Fig.~\ref{fig:exzone} shows.
  \item Large constellations change the balance. When many satellites are
  visible, selecting a different serving satellite costs little, so
  geometric avoidance can protect incumbents with small capacity loss.
  Static spectrum and area exclusion do not benefit from this diversity.
  \item Avoidance is increasingly combined with the other families: BH with power control, and handover with beamforming. These
  hybrids are discussed in Sections~\ref{sec:suppress}
  and~\ref{sec:manage}.
\end{itemize}


\section{Interference Suppression}\label{sec:suppress}
Unlike avoidance, suppression permits full or partial resource overlap ($\rho_{kj}>0$) and reduces the effective interference coupling. In~\eqref{eq:sinr} this means lowering
$|\mathbf{h}_{kj}^{H}\mathbf{w}_j|^2$ at the transmitter, lowering the
receive gain toward the interferer, or removing the interference after
reception. Suppression is a major family of reviewed techniques. It recovers the spectrum that avoidance withholds, at the price
of CSI, array hardware and sensitivity to geometry errors. We organize it
by where the processing happens:
satellite-side precoding (Section~\ref{sec:sup:prec}), spatial nulling at
terrestrial and aerial transmitters (Section~\ref{sec:sup:null}),
reconfigurable surfaces and antennas (Section~\ref{sec:sup:ris}),
receiver-side cancellation and alignment (Section~\ref{sec:sup:sic}), and
interference detection (Section~\ref{sec:sup:det}).
Table~\ref{tab:suppress} summarizes the section.

\subsection{Precoding and Beamforming at the Satellite}\label{sec:sup:prec}
\emph{Intra-system interference.} Full frequency reuse across the beams
of a multibeam satellite can make inter-beam interference a dominant
impairment. Let $\mathbf{H}\in\mathbb{C}^{K\times U}$ stack the channels
from $U$ feeds to $K$ simultaneously served users. The regularized
zero-forcing, or minimum mean-square error (MMSE), precoder is
\begin{equation}\label{eq:rzf}
  \mathbf{W}=\beta\,\mathbf{H}^{H}\left(\mathbf{H}\mathbf{H}^{H}
  +\frac{KN}{P_{\mathrm{tot}}}\mathbf{I}_K\right)^{-1},
\end{equation}
with $\beta$ chosen to meet the total power $P_{\mathrm{tot}}$ and $N$ the noise
power, assumed equal at all users. Satellite payloads
impose \emph{per-feed} rather than total power limits, because each feed
has its own amplifier, so the scaling in~\eqref{eq:rzf} is replaced by
per-antenna normalization or by an optimization under
$[\mathbf{W}\mathbf{W}^H]_{mm}\le P_m$. These issues, together with
multicast frames and outdated CSI, are covered in the tutorials
of~\cite{Vazquez2016,Mysore2021} and the survey~\cite{Khammassi2024}.
When beams are fed through several gateways, each gateway knows only part
of $\mathbf{H}$, and the achievable gain depends on how much CSI the
gateways exchange~\cite{Joroughi2016}.

\emph{Cooperative multi-satellite precoding.} Dense LEO constellations
allow several satellites to serve a user jointly, which turns
inter-satellite interference into useful signal. Exchanging
instantaneous CSI over inter-satellite links (ISLs) is impractical at LEO
speeds, so recent designs use statistical CSI and distributed
computation. Examples include distributed precoding for orthogonal
frequency-division multiplexing (OFDM) cooperative
multi-satellite systems that accounts for delay and Doppler
precompensation errors~\cite{Wang2025sCSI}, weighted minimum mean-square error (WMMSE) beamforming
decentralized over ring and star ISL topologies~\cite{ZhangAlNaffouri2025},
consensus-based schemes that run fully in parallel over arbitrary ISL
graphs~\cite{Zhang2025Decent}, and streamwise distributed multiple-input multiple-output (MIMO) for
multi-antenna ground users~\cite{Ramezani2026}. Joint link association
and precoding has also been proposed as an alternative to BH~\cite{Yun2026}. Survey~\cite{Bakhsh2025} covers multi-satellite
MIMO for D2D service in depth.

\emph{Protecting external receivers.} When the victims belong to another
system, the satellite has no data for them, only a cap on the
interference it may cause. A convenient formulation is the
signal-to-leakage-plus-noise ratio (SLNR), extended with weighted leakage
toward a set of protected receivers $\Pset$ with channels
$\mathbf{g}_p$. The SLNR-optimal beamformer for user $k$ is
\begin{equation}\label{eq:slnr}
  \mathbf{w}_k\propto\Big(N_k\mathbf{I}+\sum_{k'\neq k}\mathbf{h}_{k'}\mathbf{h}_{k'}^H
  +\sum_{p\in\Pset}\tau_p\,\mathbf{g}_p\mathbf{g}_p^H\Big)^{-1}\mathbf{h}_k ,
\end{equation}
where the weights $\tau_p\ge0$ penalize leakage; they can be related to dual variables in constrained designs, but fixed weights alone do not guarantee compliance. In practice $\mathbf{g}_p$ is known only through the
positions of the protected receivers. Beamformers of this type limit
aggregate co-channel interference at GSO ground stations from NGSO
satellites~\cite{Jalali2024}. Related work jointly designs the LEO beam size and power allocation in
GEO--LEO coexistence under a tolerable GEO interference level and
Doppler, using fuzzy DRL~\cite{Ngo2025}, and uses statistical, position-aided channel
models to suppress satellite-to-terrestrial
interference~\cite{Cao2025Model}. Steering the main beam away during
in-line events is not enough on its own, because sidelobes still radiate
toward the GSO arc. Explicit sidelobe control is therefore
needed~\cite{Hills2023}. Cooperative multi-satellite beamforming combined
with multiple RISs has been proposed to mitigate LEO--GEO in-line
interference~\cite{Zheng2025RIS}.

Hardware-aware precoding is also necessary: nonlinear power amplification changes the effective transmitted waveform, so a null designed using a linear array model need not preserve its depth. The hybrid satellite--terrestrial design in~\cite{Liu2019PA} jointly accounts for amplifier nonlinearity and imperfect transmitter CSI. This motivates reporting both in-band interference and spectral regrowth when evaluating practical suppression.

Statistical-CSI beamforming can also be implemented with a minimum mean-square error objective and a scalar search for the interference constraint, as demonstrated in~\cite{CaoVTC2025}. A base-station-location approximation reduces the cost of integrating over terrestrial user locations. This trades explicit instantaneous cross-system CSI for distributional assumptions; protection should therefore be reassessed when the assumed spatial distribution changes.

Distributed regenerative satellite swarms introduce a further design option: selective precoding can be combined with receiver-side interference mitigation rather than requiring the transmitter to suppress every interfering stream \cite{BeidasSwarm2026}. This shifts part of the processing burden to the terminal, making receiver complexity and residual interference important comparison criteria. Channel prediction for moving earth stations offers a complementary means of addressing CSI aging \cite{AdamPredict2026}; prediction accuracy alone, however, does not certify interference protection, which requires uncertainty-aware constraints and evaluation under prediction errors.

Direction-of-arrival uncertainty also interacts with outdated CSI and onboard processing limits. Wang \emph{et al.}~\cite{WangHORBA2026} combine block-coordinate optimization with adaptive sampling for joint robustness and user fairness under interference-temperature constraints. Such numerical robustness should be distinguished from a certified worst-case guarantee; comparisons should report the assumed angular error distribution and computational budget.

Receiver-side prediction provides a complementary approach when transmitter coordination is unavailable. Xin et al.\ \cite{XinPredict2025} combine recurrent direction-of-arrival prediction with learning-based hybrid receive beamforming in dense LEO networks. Unlike transmitter-side protection, receiver combining improves the local desired-link quality without directly constraining the emissions incident on an external victim. Prediction errors and receiver hardware constraints must consequently be considered separately from regulatory compliance.

\subsection{Spatial Nulling at Terrestrial and Aerial Transmitters}\label{sec:sup:null}
\begin{figure}[!t]
\centering
\includegraphics[width=\columnwidth]{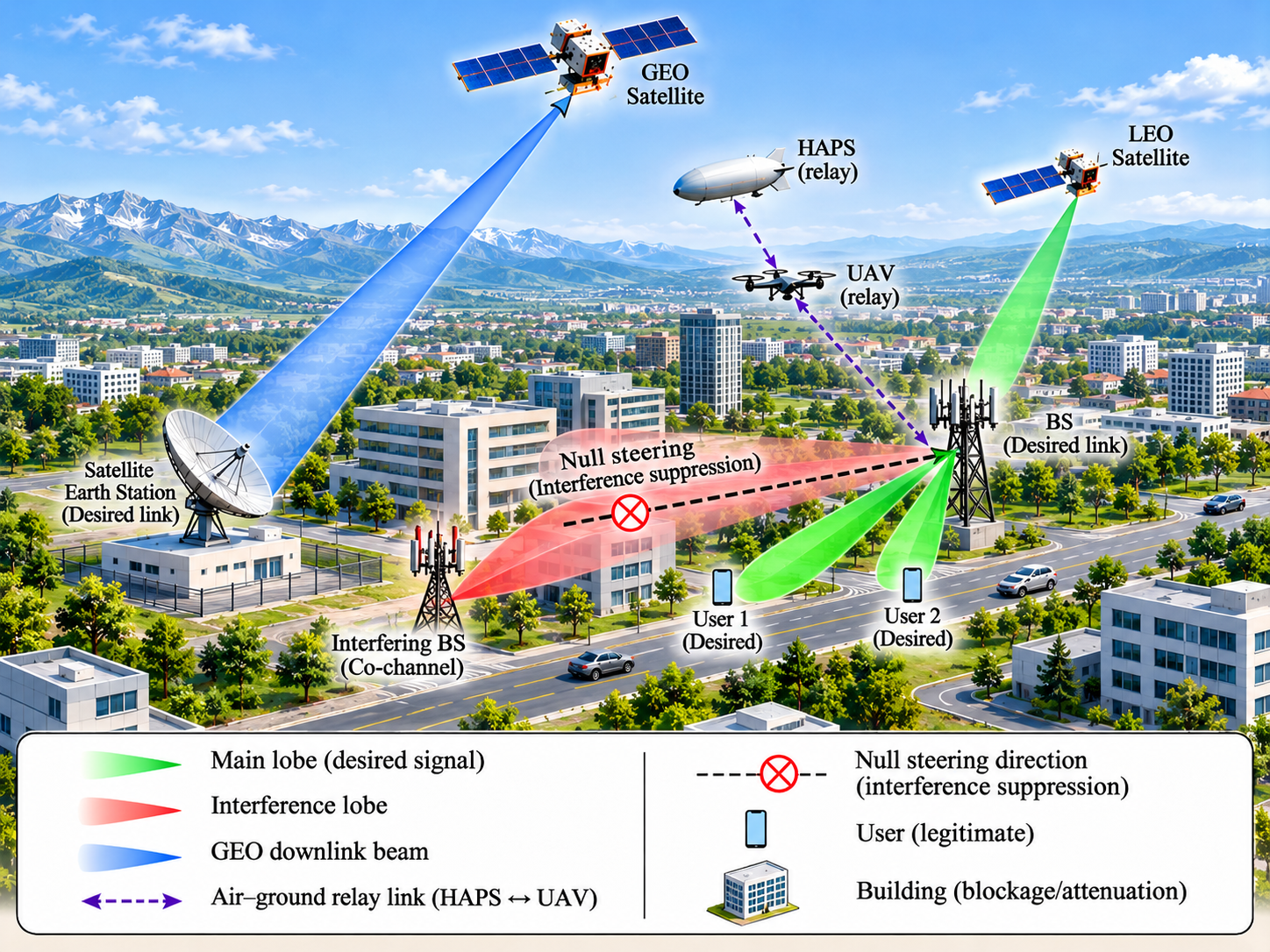}
\caption{Illustrative interference suppression in SAGIN using directional beamforming and spatial nulling. The dashed null direction represents receive-side rejection of co-channel interference at the serving BS; beam shapes and platform positions are schematic and not to scale.}
\label{fig:suppression_scenario}
\end{figure}

The reverse direction, terrestrial BSs interfering with
satellite receivers, has become central with the opening of the upper
mid-band (approximately 7--24~GHz), where terrestrial systems must coexist with
incumbent satellite services. A BS with an antenna array serving a terrestrial user with channel $\mathbf{h}$ can place a
null toward a satellite at direction $\bm{\vartheta}$ by projecting its
beamformer onto the orthogonal complement of the satellite's steering
vector $\mathbf{a}(\bm{\vartheta})$:
\begin{equation}\label{eq:null}
  \mathbf{w}=\frac{\mathbf{P}^{\perp}_{\mathbf{B}}\mathbf{h}}
  {\|\mathbf{P}^{\perp}_{\mathbf{B}}\mathbf{h}\|},\qquad
  \mathbf{P}^{\perp}_{\mathbf{B}}=\mathbf{I}-\mathbf{B}\mathbf{B}^{\dagger} ,
\end{equation}
with $\mathbf{B}=\mathbf{a}(\hat{\bm{\vartheta}})$ and $\dagger$ denoting the Moore--Penrose pseudoinverse. The normalized beam exists only if $\mathbf{P}^{\perp}_{\mathbf{B}}\mathbf{h}\neq\mathbf{0}$. Because satellite
orbits are published, $\hat{\bm{\vartheta}}$ can be computed from
ephemerides without any feedback from the satellite. Kang
\emph{et al.}~\cite{Kang2024} show that such ephemeris-aided nulling
keeps the signal-to-noise ratio (SNR) degradation of satellite uplinks in the upper mid-band
below 0.1~dB while the BS continues to serve terrestrial users. Later work protects satellite \emph{downlink}
receivers, which are not visible to the BS and must first be
detected~\cite{Detect2025,Noncoherent2026}; combines nulling with
quality-of-service-aware power control against Starlink incumbency in
FR3~\cite{Tsampazi2026}; and designs analog--digital hybrid precoders
with a satellite-interference penalty~\cite{Razavi2025}. For the air
layer, nullforming with subarray partitioning suppresses HAPS
interference into terrestrial cells~\cite{Tashiro2025}. On the receive
side, terminal beamforming suppresses sidelobe interference at satellite
user terminals~\cite{Sharma2016}.
Figure~\ref{fig:suppression_scenario} illustrates directional desired links and spatial rejection of a co-channel interferer at a terrestrial array. Receive-side nulling rejects incoming interference, whereas transmit-side nulling as in~\eqref{eq:null} limits outgoing leakage toward a protected receiver.

\emph{Robustness to ephemeris error.} The weak point of~\eqref{eq:null}
is the direction estimate. Two-line element sets carry position errors
of the order of kilometers, and an error of 1~km at a slant range of
550~km is already about $0.1^\circ$. Let the true direction be
$\bm{\vartheta}=\hat{\bm{\vartheta}}+\bm{\delta}$. A first-order expansion
gives
$\mathbf{a}(\bm{\vartheta})^H\mathbf{P}^{\perp}_{\mathbf{B}}\mathbf{h}
\approx\bm{\delta}^T\nabla\mathbf{a}(\hat{\bm{\vartheta}})^H
\mathbf{P}^{\perp}_{\mathbf{B}}\mathbf{h}$, so the residual interference
power grows as $\|\bm{\delta}\|^2$: 20~dB per decade of error. Adding the
derivatives of the steering vector to the null constraints,
\begin{equation}\label{eq:dnull}
  \mathbf{B}=\left[\mathbf{a}(\hat{\bm{\vartheta}}),\
  \partial_{\phi}\mathbf{a}(\hat{\bm{\vartheta}}),\
  \partial_{\varepsilon}\mathbf{a}(\hat{\bm{\vartheta}})\right],
\end{equation}
where $\partial_{\phi}$ and $\partial_{\varepsilon}$ denote derivatives
with respect to azimuth and elevation, cancels the first-order term.
The residual then grows as
$\|\bm{\delta}\|^4$, or 40~dB per decade, at the cost of two additional
spatial degrees of freedom.

\begin{figure}[!t]
\centering
\begin{tikzpicture}
\begin{semilogxaxis}[
  width=\columnwidth, height=0.72\columnwidth,
  xlabel={Ephemeris direction error (deg)},
  ylabel={Suppression toward satellite (dB)},
  grid=both, grid style={gray!25}, minor grid style={gray!12},
  xmin=0.05, xmax=2, ymin=0, ymax=100,
  legend style={font=\scriptsize, at={(0.5,-0.24)}, anchor=north, cells={anchor=west}, legend columns=2, /tikz/every even column/.append style={column sep=6pt}},
  tick label style={font=\footnotesize}, label style={font=\footnotesize}]
\addplot[blue, thick, mark=o, mark size=1.5pt] table[x=err, y=n8_single] {data/nulling_sup.dat};
\addlegendentry{$8\times8$, single null}
\addplot[blue, thick, dashed, mark=square, mark size=1.5pt] table[x=err, y=n8_deriv] {data/nulling_sup.dat};
\addlegendentry{$8\times8$, derivative null}
\addplot[red, thick, mark=o, mark size=1.5pt] table[x=err, y=n16_single] {data/nulling_sup.dat};
\addlegendentry{$16\times16$, single null}
\addplot[red, thick, dashed, mark=square, mark size=1.5pt] table[x=err, y=n16_deriv] {data/nulling_sup.dat};
\addlegendentry{$16\times16$, derivative null}
\end{semilogxaxis}
\end{tikzpicture}
\caption{Interference suppression toward an LEO satellite achieved by
ephemeris-aided nulling at a terrestrial BS, versus the error
in the satellite direction. Single null:~\eqref{eq:null} with
$\mathbf{B}=\mathbf{a}(\hat{\bm{\vartheta}})$; derivative null:~\eqref{eq:dnull}.}
\label{fig:null}
\end{figure}
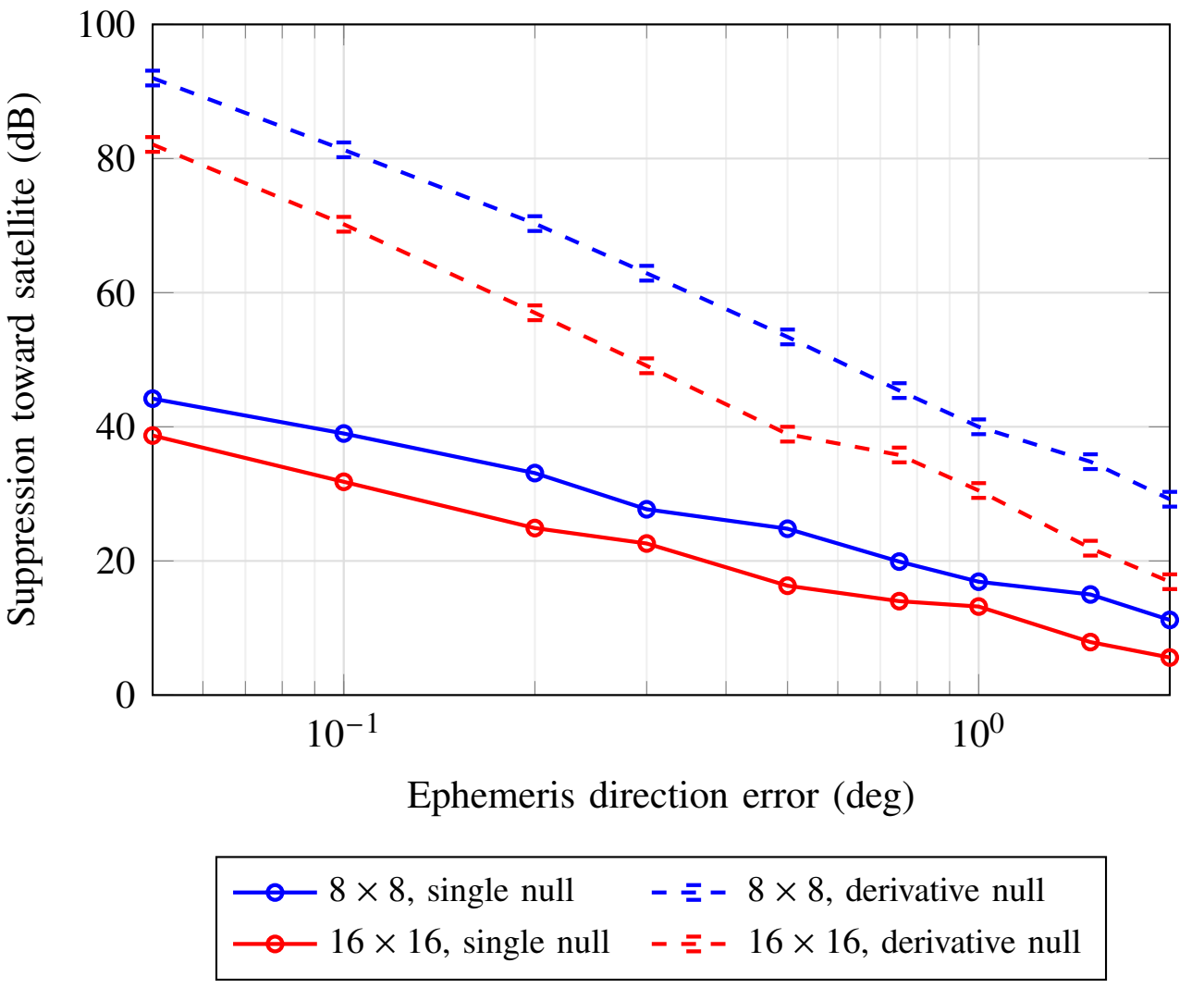

Fig.~\ref{fig:null} quantifies this with a simulation of an
$Q\times Q$ uniform planar array with half-wavelength spacing serving one
user near the horizon, with the satellite 30--$75^\circ$ above the
horizon. The direction error has random orientation, and results are
averaged over 400 geometries. Suppression is measured relative to the
same beam without a null. At an error of $1^\circ$, a single null keeps
about 17~dB of suppression for $Q=8$ and 13~dB for $Q=16$. The
derivative-constrained null keeps 40~dB and 30~dB. Larger arrays form
narrower nulls and are therefore \emph{more} sensitive to ephemeris error.
In all cases the served user lost less than 0.05~dB of array gain,
because user and satellite were well separated in angle.

\subsection{Reconfigurable Surfaces and Antennas}\label{sec:sup:ris}
An RIS adds a controllable path, so
the effective channel becomes
$\mathbf{h}_{kj}^{\mathrm{eff}}=\mathbf{h}_{kj}+\mathbf{G}_{k}^{H}\bm{\Psi}\mathbf{f}_{j}$,
where $\mathbf{f}_j$ and $\mathbf{G}_k$ are the transmitter--RIS and
RIS--receiver channels of a surface with $Z$ elements. A conventional RIS has a diagonal phase matrix
$\bm{\Psi}=\mathrm{diag}(e^{\jmath\psi_1},\dots,e^{\jmath\psi_Z})$, whereas a
beyond-diagonal RIS (BD-RIS) allows a unitary, symmetric $\bm{\Psi}$ that
connects elements to each other. For suppression, $\bm{\Psi}$ is chosen
so that the reflected path cancels the direct interference path at
victims while adding to the signal at served users. RIS-based
suppression has been studied for integrated satellite--HAPS--terrestrial
networks with DRL~\cite{Wu2023RIS}, for sharing
HAPS satellite-uplink and ground-downlink spectrum~\cite{Mamillapalli2026},
with three-dimensional surface geometries for satellite--terrestrial
networks~\cite{Tanash2024}, and with BD-RIS for spectrum access in
multilayer NTNs~\cite{Khan2025BDRIS}. UAV-mounted RISs have been used for
jamming resilience in SAGIN~\cite{Marandi2025} and for interference
alignment between satellite users and terrestrial device-to-device
links~\cite{UAVRISIA2023}.

Movable and fluid antennas instead reshape the channel by moving
radiating elements. For satellites, movable-antenna arrays reduce
average interference leakage over a Walker-Delta constellation's
coverage~\cite{Zhu2025MA}, and at ground stations, joint antenna
positioning and beamforming nulls interference from multiple
satellites~\cite{Wang2025MA}. Six-dimensional movable antennas, which
adjust both position and rotation, mitigate air-to-ground interference for
cellular-connected UAVs~\cite{Ren2025MA}. Fluid antennas have been
combined with RSMA under imperfect CSI caused by orbital
uncertainty~\cite{Zhang2025FARS}, and compact ultra-massive fluid-antenna
arrays reject interference without needing the interferer's
CSI~\cite{Han2025CUMA}. Survey~\cite{Xu2026FA} reviews fluid-antenna NTNs.

Decentralized robust secure beamforming for IRS-assisted satellite--terrestrial networks~\cite{FengSecure2025} illustrates the overlap between suppression and exploitation. The classification depends on the objective and victim: reducing leakage toward a legitimate receiver is suppression, whereas shaping the interference experienced by an eavesdropper serves secrecy. A surface configuration that improves one objective need not improve the other.

Hardware impairments and antenna mode selection also affect the performance of hybrid satellite--aerial--terrestrial links~\cite{GilanHWI2026}. Consequently, ideal array null depths should not be interpreted as deployment guarantees without calibration and impairment assumptions.

Active RISs offer an alternative when the cascaded passive link is weak. Yu \emph{et al.}~\cite{YuActiveRIS2026} jointly optimize active surface coefficients and receive beamforming to improve terrestrial uplink SINR under satellite interference. Unlike a passive surface, an active surface introduces amplifier noise and requires an explicit power budget. A fair comparison should therefore account for receiver noise, surface power consumption, channel acquisition and residual interference, rather than comparing null depth alone.

\subsection{Interference Cancellation and Alignment}\label{sec:sup:sic}
Cancellation removes interference after reception. A receiver can decode
and subtract an interferer $j$ before decoding its own signal if
\begin{equation}\label{eq:sic}
  \log_2\!\left(1+\frac{P_{kj}}{N_k+P_{k,j_k}+I_k^{\mathrm{res}}}\right)\ge R_j ,
\end{equation}
where $R_j$ is the interferer's rate and $I_k^{\mathrm{res}}$ the remaining
interference. Otherwise it treats the interference as noise (TIN). For
cellular-connected UAVs, which create strong LoS interference
at many BSs, the ground network can cooperate. BSs
that decode the UAV's signal can forward it, in quantized form, to
neighbors that need to cancel it~\cite{Mei2020QF}, and downlink
cooperative transmission can pre-cancel interference toward the
UAV~\cite{Mei2020DL}. Choosing adaptively between SIC
and TIN, jointly
with the UAV trajectory, has also been studied~\cite{AdaptiveIC2022}.
In satellite--terrestrial NOMA, imperfect SIC sets an error floor on
performance~\cite{Shuai2021,Akhmetkaziyev2021}, and the power split between
satellite and terrestrial signals can be adapted to the elevation angle in
RIS-enhanced NOMA~\cite{Khalil2024}.
Interference alignment confines interference to a subspace that the
receiver discards. With UAV-mounted RISs, satellite and terrestrial
interference can be fully aligned, and the achievable degrees of freedom
have been characterized~\cite{UAVRISIA2023}.

\subsection{Interference Detection and Classification}\label{sec:sup:det}
Suppression presupposes that interference is known to exist. Learned
detectors address the case in which it is not. Autoencoders trained only
on interference-free GSO signals detect NGSO interference as a
reconstruction anomaly~\cite{Saifaldawla2023,Saifaldawla2024}. Deep
learning has classified terrestrial Long Term Evolution (LTE), Universal
Mobile Telecommunications System (UMTS) and Global System for Mobile
Communications (GSM) interference on second-generation Digital Video
Broadcasting--Satellite (DVB-S2) carriers in an experimental testbed~\cite{Henarejos2019}. Where
the radio environment map is incomplete, beamforming-based mitigation can
still be designed with limited environment information~\cite{LimitedREM2024}.
Detection is also the first step of downlink nulling, since the
terrestrial BS must locate satellite receivers before it can
protect them~\cite{Detect2025,Noncoherent2026}.

\begin{table*}[!t]
\centering
\caption{Suppression-based techniques.}
\label{tab:suppress}
\footnotesize
\renewcommand{\arraystretch}{1.15}
\begin{tabular}{@{}p{2.58cm} p{1.24cm} p{2.10cm} p{3.25cm} p{3.44cm} p{2.77cm}@{}}
\toprule
Technique & Relations & Where & Information needed & Main limitation & Refs.\\
\midrule
Multibeam precoding & R3 & Satellite & Instantaneous CSI of served users & Per-feed power limits; outdated CSI at GEO delays & \cite{Vazquez2016,Joroughi2016,Mysore2021,Khammassi2024}\\
Cooperative multi-satellite precoding & R3 & Several satellites & Statistical CSI; ISL exchange & ISL load; synchronization and Doppler errors & \cite{Wang2025sCSI,ZhangAlNaffouri2025,Zhang2025Decent,Ramezani2026,Yun2026}\\
Leakage-aware beamforming & R1, R2 & Satellite & Positions of protected receivers & Sidelobes; model mismatch & \cite{Jalali2024,Ngo2025,Cao2025Model,Hills2023,Zheng2025RIS}\\
Ephemeris-aided nulling & R1, R6 & Terrestrial BS & Satellite ephemerides & Ephemeris error (Fig.~\ref{fig:null}); undetected receivers & \cite{Kang2024,Detect2025,Noncoherent2026,Tsampazi2026,Razavi2025}\\
Nullforming at aerial nodes & R5 & HAPS & Terrestrial cell layout & Array size on the platform & \cite{Tashiro2025}\\
RIS and BD-RIS & R1, R4, R8 & Environment & Cascaded CSI & Channel estimation overhead; double path loss & \cite{Wu2023RIS,Mamillapalli2026,Tanash2024,Khan2025BDRIS,Marandi2025}\\
Movable and fluid antennas & R2, R5 & Satellite, ground station, UAV & Field-response CSI & Mechanical speed; port selection & \cite{Zhu2025MA,Wang2025MA,Ren2025MA,Zhang2025FARS,Han2025CUMA}\\
SIC, cooperative cancellation & R5, R1 & Receiver, ground network & Interferer codebook and rate & Backhaul load; imperfect SIC & \cite{Mei2020QF,Mei2020DL,AdaptiveIC2022,Shuai2021,Khalil2024}\\
Interference alignment & R4 & UAV-RIS & Global CSI & CSI scaling & \cite{UAVRISIA2023}\\
Learned detection & R1, R2 & Receiver, monitoring & Interference-free training data & False alarms; generalization & \cite{Saifaldawla2023,Saifaldawla2024,Henarejos2019,LimitedREM2024}\\
\bottomrule
\end{tabular}
\end{table*}

\begin{figure}[!t]
\centering
\resizebox{\columnwidth}{!}{%
\begin{tikzpicture}[font=\small,>=latex]
\foreach \x/\lab in {0/{Nominal CSI},3.1/{Uncertain CSI}}{
\draw[gray!60] (\x,0) rectangle +(2.8,2.4);
\node at (\x+1.4,2.65) {\lab};
\fill[blue!70!black] (\x+1.4,.25) circle (.08);
\draw[blue!70!black,thick,->] (\x+1.4,.25) -- (\x+.65,1.9);
\fill[blue!70!black] (\x+.65,1.9) circle (.07);
\draw[red!70!black,dashed] (\x+1.4,.25) -- (\x+2.15,1.9);
\fill[red!70!black] (\x+2.15,1.9) circle (.07);
}
\draw[red!70!black,thick] (2.05,1.8)--(2.25,2.0) (2.05,2.0)--(2.25,1.8);
\fill[red!20,opacity=.65] (5.25,1.9) circle (.32);
\draw[red!70!black] (5.25,1.9) circle (.32);
\node[font=\scriptsize] at (1.4,-.23) {Point null};
\node[font=\scriptsize] at (4.5,-.23) {Protection region};
\node[font=\scriptsize,blue!70!black] at (1.5,-.65) {Desired direction};
\node[font=\scriptsize,red!70!black] at (4.5,-.65) {Victim direction};
\end{tikzpicture}}
\caption{Conceptual distinction between nominal point nulling and robust protection over an angular uncertainty region. The shaded region is illustrative, not a measured radiation pattern.}
\label{fig:robustnullconcept}
\end{figure}
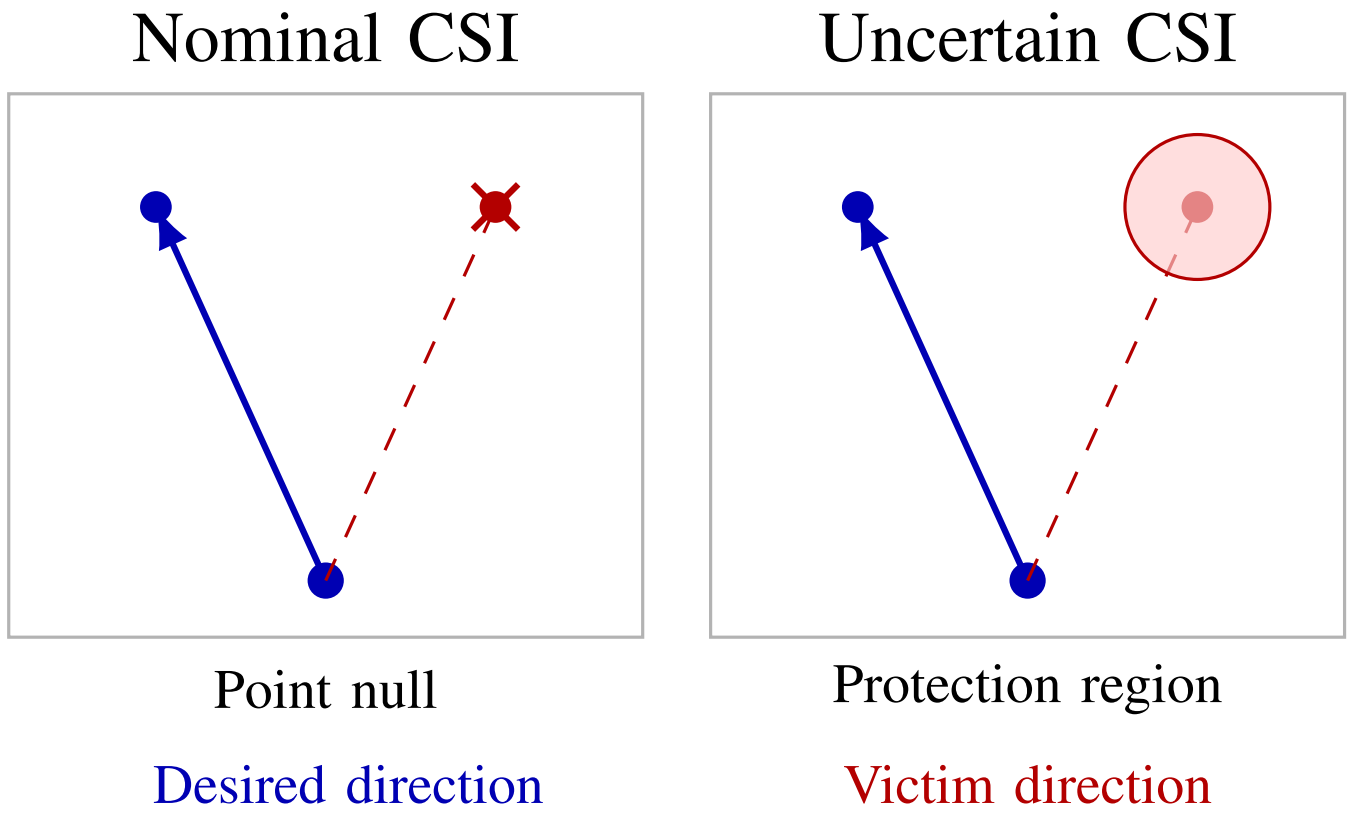

Fig.~\ref{fig:robustnullconcept} contrasts nominal and uncertainty-aware spatial protection; widening the protected region generally consumes spatial degrees of freedom.

\subsection{Lessons Learned}\label{sec:sup:lessons}
\begin{itemize}
  \item Satellites change what CSI is available. Instantaneous CSI across
  operators is unrealistic, but positions and ephemerides are public. The
  most practical suppression schemes, such as ephemeris-aided nulling and
  leakage-aware beamforming, use geometry in place of CSI.
  \item Geometry has errors, and robustness must be designed in.
  Fig.~\ref{fig:null} shows that a single null loses about 20~dB of
  suppression per decade of direction error, and that larger arrays are
  more fragile. Derivative constraints double this slope for two degrees
  of freedom, a trade-off that most papers do not report.
  \item Moving the processing into the propagation environment with RISs or
  the antenna hardware (movable and fluid antennas) adds degrees of
  freedom without extra radio-frequency (RF) chains, but every reported gain relies on
  CSI of cascaded or position-dependent channels, whose acquisition cost
  in LEO mobility is rarely quantified.
  \item Suppression cannot protect receivers that it does not know about.
  Detection is therefore a prerequisite, which links this section to the
  geolocation databases of Section~\ref{sec:avoid:db}.
\end{itemize}


\section{Interference Management and Coexistence Optimization}\label{sec:manage}
\begin{figure}[!t]
\centering
\includegraphics[width=\columnwidth]{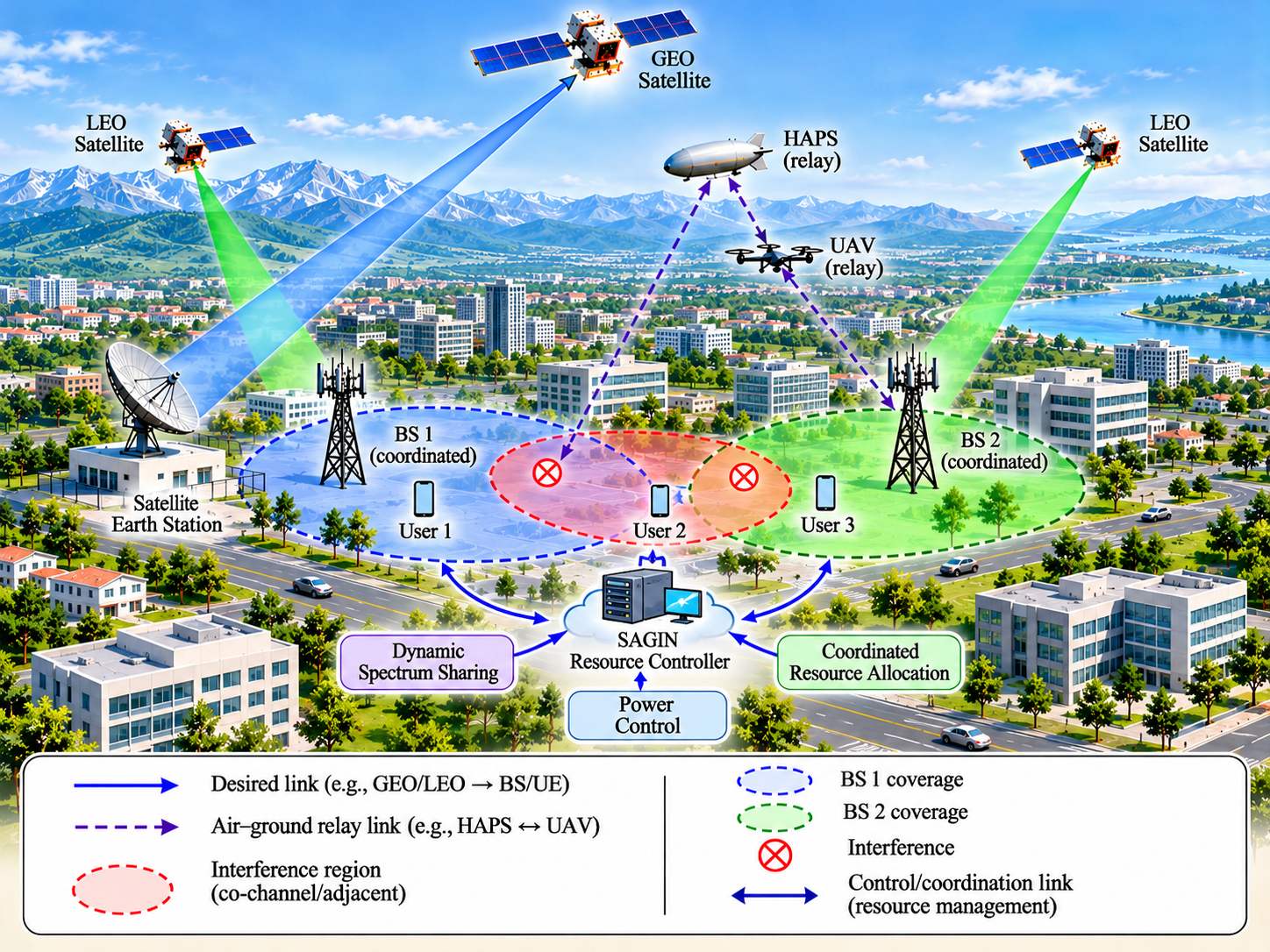}
\caption{Illustrative SAGIN resource management through dynamic spectrum sharing, power control, and coordinated resource allocation across overlapping terrestrial cells and non-terrestrial links. Coverage and interference regions are schematic and not to scale.}
\label{fig:management_scenario}
\end{figure}

Resource management complements avoidance and suppression by jointly selecting powers, resources, access schemes and node positions to satisfy protection constraints while serving intended users. The techniques in this section can be related to the canonical problem~\eqref{eq:canon}. They differ in
which variables are optimized, in what CSI is assumed for the
constraints, and in who solves the problem. This is a major family of reviewed techniques. We cover cognitive spectrum sharing
(Section~\ref{sec:man:cog}), dynamic and coordinated sharing between
systems (Section~\ref{sec:man:dss}), rate-splitting and NOMA (Section~\ref{sec:man:rsma}), aerial networks
(Section~\ref{sec:man:air}), and learning- and game-based solutions
(Section~\ref{sec:man:ai}). Table~\ref{tab:manage} summarizes the
section. Figure~\ref{fig:management_scenario} illustrates how coordinated resource decisions can mitigate interference in overlapping coverage areas without requiring complete spatial separation. The controller represents a logical coordination function, which may be centralized or distributed.

A practical distinction is whether the protection constraint measures received interference or the resulting service degradation. Recent work on LEO coexistence~\cite{MinProtection2026} uses cumulative primary-link performance and predicted handover behavior to enforce short- and long-term protection criteria. This is a preprint, and its reported gains should not be generalized beyond its evaluated setting. For independently operated terrestrial and satellite networks, cooperative sensing offers a different information structure: Park \emph{et al.}~\cite{ParkCSS2026} jointly allocate sensing and power while accounting for overlapping and adjacent bands. These approaches illustrate why a comparison of optimization algorithms without specifying information access and the protection metric can be misleading.

\subsection{Cognitive Underlay and Overlay}\label{sec:man:cog}
In the cognitive model one system is the primary (incumbent) and the
other the secondary. In \emph{underlay} sharing, the secondary user (SU) transmits
at the same time and frequency as the primary, subject to an
interference-temperature constraint at the primary receiver $p$:
\begin{equation}\label{eq:it}
  P_{\mathrm{SU}}\,g_{p,\mathrm{SU}}\le I^{\mathrm{th}}_p ,
\end{equation}
where $g_{p,\mathrm{SU}}$ is the gain from the SU transmitter to $p$. With
instantaneous knowledge of $g_{p,\mathrm{SU}}$ the secondary can use
\begin{equation}\label{eq:pperf}
  P_{\mathrm{SU}}^{\mathrm{inst}}=\min\!\left\{P_{\mathrm{SU}}^{\max},\ \frac{I^{\mathrm{th}}_p}{g_{p,\mathrm{SU}}}\right\}.
\end{equation}
Across systems, however, $g_{p,\mathrm{SU}}$ is usually known only statistically,
and~\eqref{eq:it} must be replaced by the chance constraint
$\Pr\{P_{\mathrm{SU}}g_{p,\mathrm{SU}}>I^{\mathrm{th}}_p\}\le\zeta_p$ of~\eqref{eq:canon}.
For an exponentially distributed power gain with mean $\bar g_{p,\mathrm{SU}}$ and $0<\zeta_p<1$, this gives
\begin{equation}\label{eq:pstat}
  P_{\mathrm{SU}}^{\mathrm{stat}}=\min\!\left\{P_{\mathrm{SU}}^{\max},\
  \frac{I^{\mathrm{th}}_p}{\bar g_{p,\mathrm{SU}}\ln(1/\zeta_p)}\right\}.
\end{equation}
The factor $\ln(1/\zeta_p)$ equals 2.3 for $\zeta_p=0.1$ and 4.6 for $\zeta_p=0.01$; it quantifies the protection margin under this fading model.

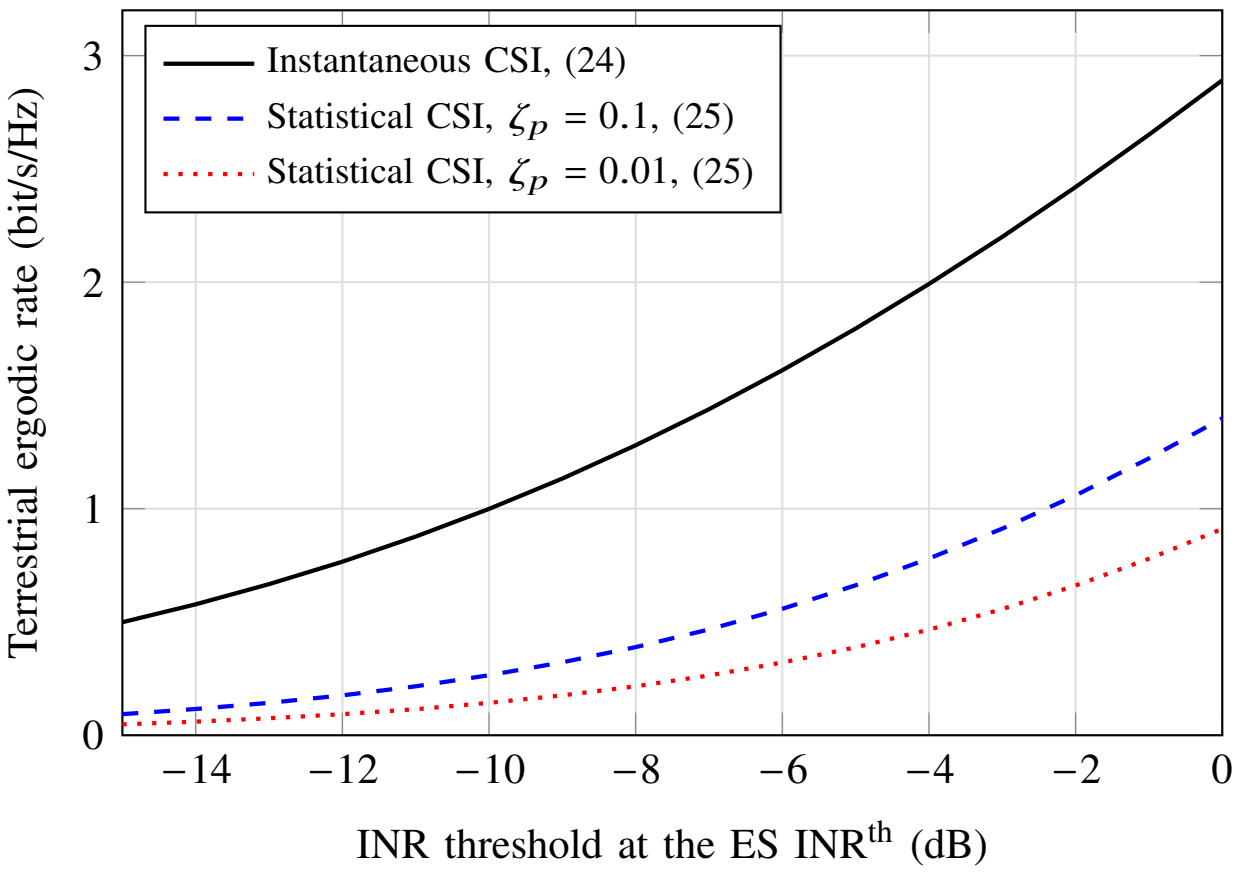
\begin{figure}[!t]
\centering
\begin{tikzpicture}
\begin{axis}[
  width=\columnwidth, height=0.72\columnwidth,
  xlabel={INR threshold at the ES $\INR^{\mathrm{th}}$ (dB)},
  ylabel={Terrestrial ergodic rate (bit/s/Hz)},
  grid=both, grid style={gray!25},
  xmin=-15, xmax=0, ymin=0, ymax=3.2,
  legend style={font=\scriptsize, at={(0.02,0.98)}, anchor=north west, cells={anchor=west}},
  tick label style={font=\footnotesize}, label style={font=\footnotesize}]
\addplot[black, thick] table[x=th, y=perfect] {data/underlay.dat};
\addlegendentry{Instantaneous CSI, \eqref{eq:pperf}}
\addplot[blue, thick, dashed] table[x=th, y=e0.1] {data/underlay.dat};
\addlegendentry{Statistical CSI, $\zeta_p=0.1$, \eqref{eq:pstat}}
\addplot[red, thick, dotted] table[x=th, y=e0.01] {data/underlay.dat};
\addlegendentry{Statistical CSI, $\zeta_p=0.01$, \eqref{eq:pstat}}
\end{axis}
\end{tikzpicture}
\caption{Underlay coexistence: rate of a terrestrial link that shares
spectrum with a satellite ES, versus the INR threshold at the
station, for instantaneous and statistical knowledge of the cross-link.
Mean INR at full power 20~dB, mean terrestrial SNR 30~dB, satellite
interference at the terrestrial user 0~dB above noise, Rayleigh fading.}
\label{fig:underlay}
\end{figure}

Fig.~\ref{fig:underlay} shows what this price means for throughput. A
terrestrial BS shares a band with a satellite ES.
At full power it would produce a mean INR of 20~dB at the ES
and a mean SNR of 30~dB at its own user, and the satellite adds
interference at the terrestrial user equal to the noise power. All
links are Rayleigh faded. At $\INR^{\mathrm{th}}=-6$~dB, the
instantaneous rule~\eqref{eq:pperf} delivers 1.61~bit/s/Hz. The
statistical rule~\eqref{eq:pstat} delivers 0.56~bit/s/Hz with
$\zeta_p=0.1$ and 0.32~bit/s/Hz with $\zeta_p=0.01$, that is, 3 to
5 times less. Transmitting at full power would give 8.2~bit/s/Hz but
violates the threshold in more than 99\% of slots. In this example, knowledge of the cross-system link is worth a
factor of 3 to 5 in rate. This explains the interest in
radio maps and sensing as substitutes for that CSI.

\emph{Satellite--terrestrial.} The satellite may play either role.
Treating the satellite as the SU in terrestrial bands was
studied early for Ka-band resource allocation~\cite{Lagunas2015}, with
interference modeling to select the sharing technique according to the
interference level~\cite{Sharma2012}. With the terrestrial network as
secondary, outage expressions under interference-temperature
constraints were derived for single-beam~\cite{An2016Outage} and
multibeam primary satellites~\cite{CSTNTCCN2017}. Optimal power control
has been designed for real-time services under terrestrial quality-of-service (QoS)
constraints~\cite{Shi2017} and for a cognitive LEO constellation
sharing with terrestrial networks~\cite{Hu2020PC}. Spectrum sensing can
replace the interference constraint when the primary is
idle~\cite{Hu2019Sensing}, and combining cognitive radio with NOMA allows
full spectrum sharing~\cite{Liu2021CRNOMA}.

\emph{Space--air.} The same framework has moved up to the air layer.
Downlink resource allocation in a cognitive LEO--HAPS system has been
studied under imperfect channel estimation~\cite{Wang2023HAPS}, and multi-tier cognitive
satellite--HAPS networks have been combined with NOMA~\cite{Liu2023HAPS}.
Radio maps provide the large-scale CSI that~\eqref{eq:pstat} needs for
cognitive satellite--UAV networks~\cite{Feng2024RadioMap}. A UAV can also
act as the SU and adapt its trajectory and power to protect
ground BSs~\cite{CogUAV2019}.

\emph{Overlay.} In overlay sharing the secondary relays the primary's
signal in exchange for access, which turns interference into cooperation.
An aerial network powered by simultaneous wireless information and power
transfer (SWIPT) has been analyzed as an overlay relay for satellite
users~\cite{Verma2024}.

\subsection{Dynamic and Coordinated Spectrum Sharing}\label{sec:man:dss}
Cooperative beam hopping couples interference coordination with load balancing and scheduling~\cite{WangCoopBH2025}, whereas distributed game-based sharing targets coordination across large hybrid constellations~\cite{LiGame2024}. These represent different coordination architectures: the former must account for traffic demand and scheduling information, while the latter should be assessed against signaling overhead and convergence under changing topology. Joint power and antenna tilt control~\cite{JalaliTilt2023} provides a complementary physical-layer mechanism for NGSO--GSO coexistence. Comparisons should hold the protection metric and offered traffic fixed rather than attribute all gains to the optimization method.

Cognitive sharing assumes one-way protection. Coordinated sharing lets
both systems adapt. Between satellite systems, dynamic spectrum sharing
has been proposed between GEO and LEO satellites~\cite{Wang2020GEOLEO},
with cooperation between the two systems~\cite{Gu2022LEOGEO}, and in
dual-layer LEO/GEO networks with joint resource allocation and
interference coordination~\cite{Li2025Dual}. Between satellite and
terrestrial networks, coordinated dynamic spectrum
sharing~\cite{Martikainen2023} and co-channel sharing~\cite{Kokkinen2023}
have been evaluated. In \emph{reverse} spectrum
allocation, the terrestrial uplink reuses the satellite downlink band and
vice versa~\cite{Lee2021Reverse};
the interference that remains has its own mitigation
schemes~\cite{Lee2024Reverse}. Double-target collaborative sharing with
only large-scale CSI was proposed for hybrid satellite--terrestrial
networks~\cite{Wang2019Double}, and dynamic interference management
protects NTN downlinks from aggregate terrestrial interference in the
upper mid-band~\cite{Bishoyi2026}.

Coordination can also be minimal. Downlink interference management
between LEO networks has been studied without any direct communication
between them~\cite{Yun2023}. Within one LEO system, hybrid beam patterns
control co-channel interference, including toward protected users, while
optimizing latency~\cite{Zhang2024Latency}. Offloading is another
option: moving UAV users from the terrestrial network to an LEO satellite
was found to outperform terrestrial interference
coordination~\cite{Benzaghta2022}. Shang \emph{et al.}~\cite{Shang2025}
classify satellite--terrestrial sharing frameworks and give a
preliminary evaluation.

Caching introduces a complementary traffic-domain degree of freedom. Cooperative multicast beamforming with dynamic caching~\cite{Yuan2025Cache} couples delivery scheduling, backhaul load and transmit power. Its relevance to interference management is indirect: reducing redundant transmissions can change the set of simultaneous interferers, but caching alone does not certify victim protection.

Adaptive beam patterns and coordination of wide and spot beams are complementary mechanisms for direct-to-handset spectrum sharing~\cite{ZhuSharing2025}. Unlike centralized joint optimization, cooperative spectrum sensing can support independently operated systems without exchanging instantaneous CSI~\cite{ParkCSS2026}. Sensing errors, adjacent-band leakage and the cost of coordination should be included when comparing these architectures.

Traffic association and interference control are coupled: offloading changes both the desired serving link and the set of co-channel transmitters. Rahman \emph{et al.}~\cite{Rahman2025Offload} study rural GEO--terrestrial coexistence using received-power-based offloading followed by joint resource-block scheduling and power allocation. Their fractional-programming design illustrates a different control timescale from LEO beam management with handover constraints~\cite{Sun2024BH}. The former redistributes demand across access networks, whereas the latter controls illumination and mobility-related service continuity. A fair comparison should hold traffic demand, bandwidth, victim protection and handover accounting fixed; neither architecture can be ranked solely by its reported spectral efficiency.

A digital-twin-assisted framework~\cite{NguyenKhaDT2026} separates resource planning over a prediction window from refinement using real-time observations. This provides a practical bridge between geometric prediction and dynamic sharing. Prediction errors and stale state should nevertheless be reflected in the protection margin; congestion reduction is not itself a guarantee of interference compliance. The stochastic-geometry analysis in~\cite{KimD2024} further shows that the preferred uplink/downlink reuse configuration depends on the relative densities of terrestrial base stations and users.

Multi-connectivity extends the coordination problem beyond spectrum partitioning by allowing simultaneous associations with multiple satellites or terrestrial stations \cite{LiMulti2026}. Its potential diversity benefits should be assessed jointly with additional resource consumption, synchronization overhead and cross-link interference. In particular, comparisons with single connectivity should use consistent aggregate power and bandwidth budgets.

Joint spatial and temporal control provides another alternative to power-only underlay. Xue \emph{et al.}~\cite{XueWCNC2026} alternate continuous beamforming and discrete time-slot allocation in a shared satellite--terrestrial downlink. The scheduling dimension can reduce simultaneous interference, but its benefits must be assessed against duty-cycle losses, coordination latency and fairness over a common observation interval.

\subsection{Rate-Splitting and Non-Orthogonal Multiple Access}\label{sec:man:rsma}
Traffic-aware precoding for GEO--LEO coexistence~\cite{RyuTraffic2024} motivates evaluating rate splitting under heterogeneous demand rather than only aggregate throughput. Rate-splitting multiple access (RSMA) splits each user's message into a
common part, which all users decode, and a private part. The common
stream $s_{\mathrm{com}}$ is decoded first, treating all private streams as noise, and
is then removed by SIC. With precoders $\mathbf{w}_{\mathrm{com}}$ and $\mathbf{w}_k$,
the rates at user $k$ are
\begin{align}
  R^{\mathrm{com}}_{k}&=\log_2\!\Big(1+\frac{|\mathbf{h}_k^H\mathbf{w}_{\mathrm{com}}|^2}
  {\sum_{k'}|\mathbf{h}_k^H\mathbf{w}_{k'}|^2+N_k+I_k}\Big),\label{eq:rc}\\
  R^{\mathrm{priv}}_{k}&=\log_2\!\Big(1+\frac{|\mathbf{h}_k^H\mathbf{w}_k|^2}
  {\sum_{k'\neq k}|\mathbf{h}_k^H\mathbf{w}_{k'}|^2+N_k+I_k}\Big),\label{eq:rp}
\end{align}
where $I_k$ collects the other-system terms of~\eqref{eq:sinr}. The
common rate must be decodable by every user, so
$\sum_kC_k\le\min_kR^{\mathrm{com}}_{k}$, where $C_k$ is user $k$'s share, and user
$k$ achieves $C_k+R^{\mathrm{priv}}_{k}$. RSMA thus partially decodes the
interference and partially treats it as noise. It includes space-division
multiple access (no common stream) and NOMA (a common stream carrying
one user's full message) as special cases. This flexibility matters when
CSI at the transmitter (CSIT) is imperfect, which is the normal case for satellites.

In multibeam satellites, RSMA improves max-min fairness under imperfect
CSIT~\cite{Yin2020RSMA}, also with multigroup
multicast~\cite{Yin2021RSMA}. It has been applied to multigateway systems
with feeder-link interference~\cite{Si2022RSMA} and to a rate-matching
framework comparing full frequency reuse with four-color
reuse~\cite{Seong2025}. Coordinated and cooperative satellite--terrestrial
networks benefit from RSMA beamforming under phase
uncertainty~\cite{Yin2023STIN}, and RSMA has been used for dynamic multiple
access in integrated networks~\cite{Li2023RSMA}. Across layers, a fully
distributed RSMA scheme manages co-channel interference between LEO
satellites and UAVs with statistical CSI~\cite{Zhang2025FDRSMA}. MetaRS
switches adaptively between interference-management strategies in
coexisting SAGIN~\cite{Zhang2025MetaRS}. Angular-aware clustering
combined with RSMA addresses interference in HAPS networks, where strong
LoS limits channel diversity~\cite{HAPSRSMA2026}. The common
stream can also manage the interference between communication and
radar in bistatic LEO ISAC~\cite{Park2025ISAC}.

NOMA is the special case in which interference is fully decoded by one
user. In integrated networks it has been analyzed for cooperative
satellite--terrestrial relaying~\cite{Yan2018CNOMA}, for uplink mutual
interference with dynamic user grouping~\cite{Yan2021NOMA}, with multiple
co-channel interferers~\cite{Nguyen2022}, and for coverage in coordinated
multi-satellite LEO networks~\cite{Li2026NOMA}. Cooperative uplink NOMA
lets ground BSs decode and cancel cellular-connected UAV
signals~\cite{Mei2019NOMA}.

\subsection{Aerial Networks: Placement, Trajectory and Power}\label{sec:man:air}
Aerial nodes add their position as an optimization variable. For a UAV
at position $\mathbf{q}(t)$, the gains in~\eqref{eq:rxpower} depend on
$\mathbf{q}(t)$ through distance and through the LoS probability
of~\eqref{eq:plos}, so trajectory, power and association are optimized
together. For cellular-connected UAVs, uplink association, power control
and inter-cell interference coordination trade macro-diversity against
the interference that a high-altitude UAV causes at many BSs~\cite{Mei2019TWC}; an overview of air--ground interference
mitigation is given in~\cite{Mei2021Mag}. For UAVs acting as BSs, joint trajectory and power control coordinates interference
among several UAVs~\cite{Shen2020,Wu2019Tradeoffs}, a spectral-graph
approach manages interference dynamically~\cite{Rahmati2022}, joint
channel assignment and power allocation handle adjacent-channel
interference~\cite{Zhou2020MultiUAV}, and rotating the UAV's antenna
orientation mitigates inter-cell interference~\cite{FluidAerial2025}.
Learning-based control of trajectory and power maximizes data service
when a ground BS and an LEO satellite share a band~\cite{DDPG2024},
and spectrum and power sharing has been designed for UAV-assisted
integrated networks with multi-connectivity~\cite{UAVMC2026}. For HAPS,
interference management strategies have been evaluated for HAPS
BSs that share spectrum with urban terrestrial
networks~\cite{Alidadi2024}.

\subsection{Learning and Game-Theoretic Solutions}\label{sec:man:ai}
Problem~\eqref{eq:canon} is non-convex and must be re-solved as
satellites move, which motivates learning. In DRL, the state $s_t$ contains positions, traffic and interference
measurements, the action $a_t$ the powers and resource assignments, and
the reward penalizes constraint violations:
\begin{equation}\label{eq:reward}
  r_t=\sum_k\omega_kR_k(t)-\sum_{p\in\Pset}\varpi_p\big[I_p(t)-I^{\mathrm{th}}_p\big]^+ ,
\end{equation}
with penalty weights $\varpi_p$. Multi-agent DRL has been applied to five
link types in SAGIN~\cite{Zhang2023MARL} and to interference-aware
channel allocation in NTNs~\cite{Cho2023}. Graph neural networks (GNNs) provide
scalable cooperative space-MIMO for direct-to-cell
service~\cite{Xu2024GSM}, and hierarchical DRL has been used for
spectrum sharing across LEO, HAPS, UAV and terrestrial
tiers~\cite{Umer2025,Mohsin2025}. A penalty such as~\eqref{eq:reward}
does not guarantee protection during training or after the environment
changes, an issue that most papers leave open.

Game theory models systems that do not share an objective. In a
Stackelberg game the primary charges a price $\mu$ per unit of
interference, and the secondary chooses its power to maximize
$\log_2\!\left(1+P_{\mathrm{SU}}h_{\mathrm{SU}}/(N_{\mathrm{SU}}+I_{\mathrm{SU}})\right)-\mu P_{\mathrm{SU}}g_{p,\mathrm{SU}}$. Its best response
is the water-filling level
\begin{equation}\label{eq:stack}
  P_{\mathrm{SU}}^{\star}(\mu)=\left[\frac{1}{\mu g_{p,\mathrm{SU}}\ln2}-\frac{N_{\mathrm{SU}}+I_{\mathrm{SU}}}{h_{\mathrm{SU}}}\right]^+ ,
\end{equation}
where $h_{\mathrm{SU}}$ is the SU's own link gain and $N_{\mathrm{SU}}$ and
$I_{\mathrm{SU}}$ are its noise and interference powers. The primary sets $\mu$ to meet its interference target. Auctions
allocate multiple channels in hybrid satellite--terrestrial Internet of Things (IoT)
networks~\cite{Zhang2021Auction}, and the spatial dimension can be shared
through spatial spectrum sharing~\cite{Zhang2019Spatial}.
Cell-free massive NTNs, in which user-centric clusters of satellites
serve each user, reduce inter-satellite interference by
construction~\cite{Kim2025CellFree}, and multi-satellite beamspace MIMO
provides a distributed implementation~\cite{Wang2025Beamspace}.

\begin{table*}[!t]
\centering
\caption{Resource management and coexistence optimization.}
\label{tab:manage}
\footnotesize
\renewcommand{\arraystretch}{1.15}
\begin{tabular}{@{}p{2.44cm} p{1.22cm} p{2.82cm} p{3.00cm} p{3.19cm} p{2.72cm}@{}}
\toprule
Technique & Relations & Variables & CSI assumed & Main limitation & Refs.\\
\midrule
Cognitive underlay & R1, R4 & Secondary power & Instantaneous or statistical cross-link & 3--5$\times$ rate loss with statistical CSI (Fig.~\ref{fig:underlay}) & \cite{Lagunas2015,An2016Outage,Shi2017,Hu2020PC,Wang2023HAPS,Liu2023HAPS,Feng2024RadioMap}\\
Overlay & R4 & Relaying and power split & Primary codebook & Needs cooperation from the secondary & \cite{Verma2024}\\
Coordinated sharing & R1, R2 & Spectrum, beams & Shared between systems & Inter-operator signaling & \cite{Wang2020GEOLEO,Gu2022LEOGEO,Martikainen2023,Kokkinen2023,Bishoyi2026}\\
Reverse allocation & R1, R6 & Band pairing & Large-scale & Residual UE-to-UE interference & \cite{Lee2021Reverse,Lee2024Reverse}\\
RSMA & R3, R4, R10 & Common and private precoders & Imperfect CSIT & SIC complexity; layered decoding & \cite{Yin2020RSMA,Yin2021RSMA,Si2022RSMA,Yin2023STIN,Zhang2025FDRSMA,Zhang2025MetaRS,Park2025ISAC}\\
NOMA & R1, R3, R5 & Power split, decoding order & Ordered channel gains & Imperfect SIC & \cite{Yan2018CNOMA,Yan2021NOMA,Nguyen2022,Li2026NOMA,Mei2019NOMA}\\
Trajectory, placement, power & R5, R4 & UAV positions, powers, association & Position-based or LoS models & Energy and flight constraints & \cite{Mei2019TWC,Shen2020,Wu2019Tradeoffs,Rahmati2022,Zhou2020MultiUAV,DDPG2024}\\
DRL and GNN & R1, R4, R5 & All of the above & Measurements & No protection guarantee during learning & \cite{Zhang2023MARL,Cho2023,Xu2024GSM,Umer2025,Mohsin2025}\\
Games and auctions & R1 & Prices, bids, powers & Local & Equilibrium may be inefficient & \cite{Zhang2021Auction}\\
\bottomrule
\end{tabular}
\end{table*}

\subsection{Lessons Learned}\label{sec:man:lessons}
\begin{itemize}
  \item The binding constraint in coexistence problems is often the CSI
  of the cross-system link rather than the optimizer. Fig.~\ref{fig:underlay}
  shows a 3--5-fold rate loss when that link is known only statistically.
  Radio maps, sensing and geometry are therefore the most valuable
  enablers of resource management.
  \item RSMA is the natural access scheme when interference is partly
  known: it interpolates between TIN and
  decoding it, and it has been applied to multibeam, satellite--terrestrial,
  space--air and ISAC settings.
  \item Aerial nodes make position an optimization variable, which no
  other layer offers. This lets UAVs and HAPS reduce interference by
  moving, but couples interference management with energy and flight
  constraints.
  \item Learning-based solutions scale to many layers but usually
  enforce protection only through reward penalties. Guarantees during
  exploration and under distribution shift are needed before such methods
  can protect regulated incumbents.
\end{itemize}


\section{Interference Exploitation}\label{sec:exploit}
The three preceding families treat interference as a cost to be
avoided, suppressed or bounded. A fourth view asks whether interference
can be useful. In~\eqref{eq:sinr}, exploitation moves part of an
interference term out of the denominator: into the numerator, as in
constructive interference; into an adversary's denominator, as in
friendly jamming and covert communication; or into a different objective
altogether, such as sensing or energy harvesting. The reviewed exploitation examples emphasize satellite--terrestrial security. SAGIN offers opportunities for exploitation through structured signals and predictable orbital geometry, although instantaneous interference remains uncertain. Table~\ref{tab:exploit} summarizes the section.

\subsection{Interference as Friendly Jamming}\label{sec:exp:sec}
\begin{figure}[!t]
\centering
\includegraphics[width=\columnwidth]{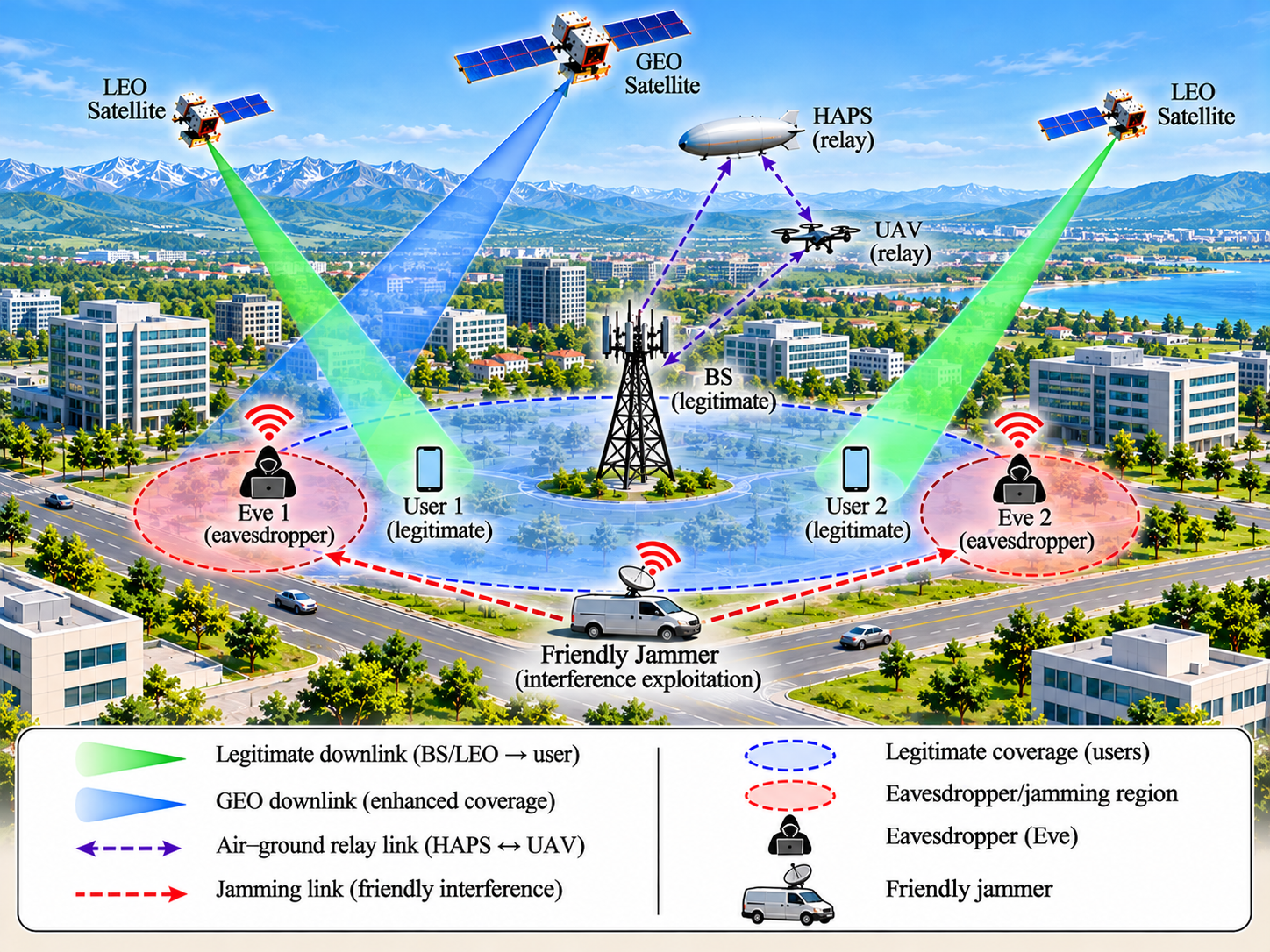}
\caption{Illustrative interference exploitation in SAGIN through friendly jamming. Coordinated terrestrial interference can impair eavesdroppers while limiting degradation of legitimate links. The dedicated jammer and coverage regions are schematic, not to scale; secrecy improvement is conditional on the relative channel gains and interference levels.}
\label{fig:exploitation_scenario}
\end{figure}

In an integrated satellite--terrestrial network, a wide satellite beam
reaches both the intended user and any eavesdropper inside the
footprint, so the satellite alone has little spatial advantage for
physical-layer security. Co-channel terrestrial transmitters change this.
If an eavesdropper $e$ is closer to a terrestrial BS than the
legitimate satellite user $u$, the BS's own downlink acts as a
potential friendly jammer without additional transmit power, although coordination and legitimate-link degradation may incur costs. Fig.~\ref{fig:exploitation_scenario} illustrates a related coordinated-jamming scenario with dedicated terrestrial jamming, where the intended benefit depends on the relative interference levels at legitimate users and eavesdroppers. The secrecy rate of the satellite
link is
\begin{equation}\label{eq:sec}
  R_{\mathrm{sec}}=\left[\log_2\!\Big(1+\frac{\gamma_u}{1+\INR_u}\Big)
  -\log_2\!\Big(1+\frac{\gamma_e}{1+\INR_e}\Big)\right]^+ ,
\end{equation}
where $\gamma_u,\gamma_e$ are the satellite SNRs and $\INR_u,\INR_e$ the
terrestrial INRs at the user and the
eavesdropper. Secrecy improves when the interference-induced rate loss at the eavesdropper exceeds that at the legitimate user, provided the resulting rate difference is positive.

An \emph{et al.}~\cite{An2016Secure} showed that
base-station interference in a cognitive satellite--terrestrial network
can be beneficial to satellite secrecy. Li \emph{et al.} then designed
cooperative beamforming that uses the terrestrial interference for
secrecy~\cite{Li2018WCL} and made secure transmission robust to channel
uncertainty through chance constraints~\cite{Li2018TVT}. Yin \emph{et al.} extended the idea to
``green'' interference, in which co-channel and inter-beam interference
already present in the network provide symbiotic
security~\cite{Yin2022Green}.

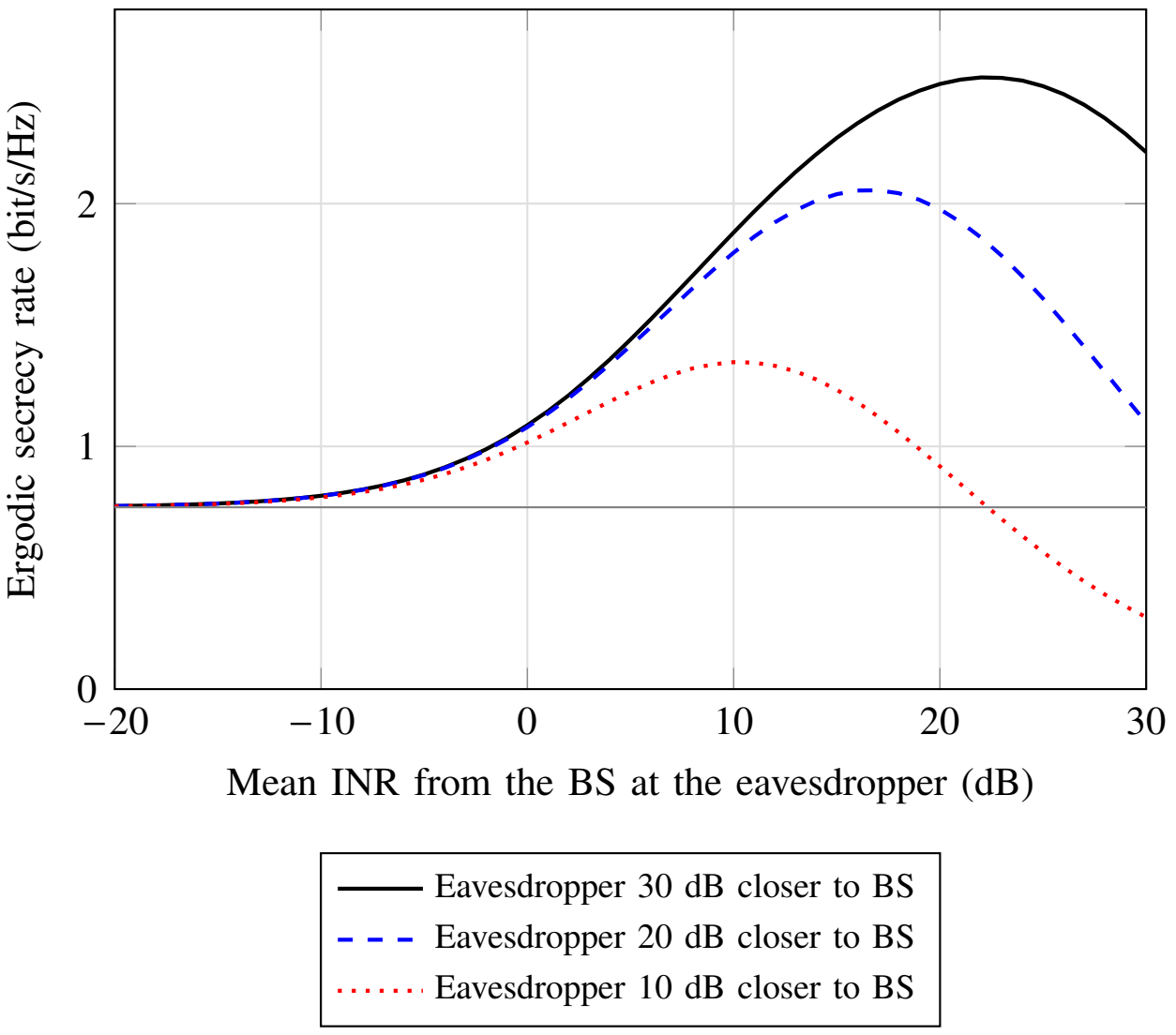
\begin{figure}[!t]
\centering
\begin{tikzpicture}
\begin{axis}[
  width=\columnwidth, height=0.72\columnwidth,
  xlabel={Mean INR from the BS at the eavesdropper (dB)},
  ylabel={Ergodic secrecy rate (bit/s/Hz)},
  grid=both, grid style={gray!25},
  xmin=-20, xmax=30, ymin=0, ymax=2.8,
  legend style={font=\scriptsize, at={(0.5,-0.24)}, anchor=north, cells={anchor=west}},
  tick label style={font=\footnotesize}, label style={font=\footnotesize}]
\addplot[black, thick] table[x=inr, y=r30] {data/greenjam.dat};
\addlegendentry{Eavesdropper 30 dB closer to BS}
\addplot[blue, thick, dashed] table[x=inr, y=r20] {data/greenjam.dat};
\addlegendentry{Eavesdropper 20 dB closer to BS}
\addplot[red, thick, dotted] table[x=inr, y=r10] {data/greenjam.dat};
\addlegendentry{Eavesdropper 10 dB closer to BS}
\addplot[gray, thin] coordinates {(-20,0.749) (30,0.749)};
\end{axis}
\end{tikzpicture}
\caption{Secrecy rate of a satellite link when co-channel terrestrial
base-station interference acts as a friendly jammer, versus the
interference level at the eavesdropper. ``Closer'' refers to the path gain
from the BS. Gray line: no terrestrial interference. Satellite
SNR 10~dB at both user and eavesdropper, Rayleigh fading.}
\label{fig:greenjam}
\end{figure}

Fig.~\ref{fig:greenjam} quantifies the effect with~\eqref{eq:sec}. User
and eavesdropper see the same satellite beam with mean SNR 10~dB, and all
links are Rayleigh faded. The eavesdropper's path gain to the BS exceeds the user's by 10, 20 or 30~dB. Without terrestrial
interference the ergodic secrecy rate is 0.75~bit/s/Hz. With interference
it peaks at 1.35, 2.06 and 2.52~bit/s/Hz, factors of 1.8, 2.7 and 3.4,
at an INR at the eavesdropper of 10, 17 and 22~dB. Beyond the peak the
interference reaches the user too and the secrecy rate falls. There is
therefore an \emph{optimal} interference level, which depends on the
relative geometry. Exploitation is itself a resource-management problem
whose solution is neither zero interference nor maximum interference.

\subsection{Covert Communication}\label{sec:exp:covert}
Covert communication hides the existence of a transmission from a warden
$w$, which must decide between the hypotheses $\mathcal{H}_0$ (no
transmission) and $\mathcal{H}_1$ (transmission) from its received
power. For an optimal detector, the sum of false-alarm and missed-detection
probabilities satisfies
\begin{equation}\label{eq:covert}
  \xi=1-\mathcal{V}(\mathbb{P}_0,\mathbb{P}_1)\ge
  1-\sqrt{\tfrac12 D(\mathbb{P}_0\|\mathbb{P}_1)} ,
\end{equation}
where $\mathcal{V}$ is the total variation distance and $D$ the
Kullback--Leibler divergence between the warden's observations under the
two hypotheses. Covertness requires $\xi\ge1-\iota$ for a small tolerance $\iota$. Uncertainty in
the background power at the warden makes the two hypotheses harder to
tell apart, and interference from other layers is exactly such
uncertainty. Covert transmission has been designed for cognitive
satellite--aerial--ground networks with NOMA under imperfect
conditions, exploiting this effect~\cite{CovertTCE2025}. In SAGIN the uncertainty is
large: the aggregate interference from many LEO beams and terrestrial
cells fluctuates with geometry, which a warden cannot easily predict
unless it tracks the ephemerides as well.

\subsection{Constructive Interference Precoding}\label{sec:exp:ci}
Symbol-level precoding (SLP) designs the transmit vector $\mathbf{x}$ for
each symbol vector $\mathbf{s}$, using both the CSI and the data. Instead
of nulling multiuser interference, it steers it so that it pushes each
received symbol deeper into its correct decision region. For $M$-PSK and
user $k$ with symbol $s_k$, the noiseless received signal
$\tilde y_k=\mathbf{h}_k^H\mathbf{x}\,e^{-\jmath\angle s_k}$ lies in the
constructive region if
\begin{equation}\label{eq:ci}
  \big|\mathrm{Im}(\tilde y_k)\big|\le
  \Big(\mathrm{Re}(\tilde y_k)-\sqrt{\Gamma_k N_k}\Big)\tan\frac{\pi}{M},
\end{equation}
where $\Gamma_k$ is the target SNR and $M>2$. For fixed targets, power minimization with convex power constraints is convex; a common nonnegative amplitude margin can likewise be maximized under convex power constraints. BPSK instead requires a real-part threshold. SLP is reviewed
in~\cite{Alodeh2018,Li2020SLP}. For multibeam satellites it has been
designed under per-antenna power constraints~\cite{Spano2016}, the
constraint that matters for satellite payloads, and has been demonstrated
in a laboratory testbed~\cite{Krivochiza2018}. Survey~\cite{Khammassi2024}
compares it with block-level precoding. All of this work treats
intra-system interference (R3). Extending constructive interference to
interference \emph{between} layers, where the interfering system's data
are unknown, is an open problem; RSMA's common stream
(Section~\ref{sec:man:rsma}) is a partial step in that direction because
it decodes, rather than nulls, part of the interference.

\subsection{Interference as a Sensing and Localization Resource}\label{sec:exp:sense}
Every interfering transmitter is also a non-cooperative illuminator. If
the signal of transmitter $j$ reflects off a target with radar cross
section $A_{\mathrm{t}}$ at distances $d_{j}$ from $j$ and $d_{\mathrm{rx}}$
from a passive receiver, the bistatic radar equation gives the echo
SNR
\begin{equation}\label{eq:bistatic}
  \mathrm{SNR}_{\mathrm{rx}}=\frac{P_jG_jG_{\mathrm{rx}}(c/f_c)^2A_{\mathrm{t}}}
  {(4\pi)^3d_{j}^2d_{\mathrm{rx}}^2\,k_BT_{\mathrm{rx}}B_{\mathrm{rx}}}.
\end{equation}
Satellite signals, with their known orbits and wide coverage, are
natural illuminators. In cooperative ISAC over LEO terahertz
ISLs, inter-link interference has been reused as an
opportunistic sensing asset rather than suppressed~\cite{THzISAC2025}.
The reverse use, sensing to enable coexistence, appears in the
integrated coexistence framework of Jee and Andrews, where multistatic
ISAC in the terrestrial network supports spectrum sharing with a
multibeam LEO system~\cite{Jee2025}. Interference can also reveal its own source: LEO receivers can
geolocate terrestrial emitters from their signals
(Sections~\ref{sec:avoid:db} and~\ref{sec:em:jam}).

\subsection{Interference as an Energy Source}\label{sec:exp:energy}
RF energy harvesting turns received power, including
interference, into energy. A harvesting receiver collects
$E=\eta\,\Delta t\big(P_{k,j_k}+\sum_j\rho_{kj}P_{kj}\big)$ over a slot of length
$\Delta t$ with efficiency $\eta$, so interference adds to the harvested energy
even when it lowers the SINR. In SAGIN this has been studied for aerial
relays powered by SWIPT that assist satellite users in an overlay
arrangement~\cite{Verma2024}. The received powers from satellites are
too weak for useful harvesting, so the relevant sources are terrestrial
and aerial transmitters.

\begin{table*}[!t]
\centering
\caption{Techniques that exploit interference.}
\label{tab:exploit}
\footnotesize
\renewcommand{\arraystretch}{1.15}
\begin{tabular}{@{}p{2.40cm} p{1.20cm} p{3.32cm} p{3.23cm} p{3.23cm} p{2.03cm}@{}}
\toprule
Technique & Relations & Where interference goes & Gain & Limitation & Refs.\\
\midrule
Friendly jamming & R1, R3 & Eavesdropper's denominator & Secrecy rate up to 3.4$\times$ (Fig.~\ref{fig:greenjam}) & Needs eavesdropper geometry; optimum depends on it & \cite{An2016Secure,Li2018WCL,Li2018TVT,Yin2022Green}\\
Covert communication & R4 & Warden's uncertainty & Hides transmissions & Analysis assumes a known warden model & \cite{CovertTCE2025}\\
Constructive interference, SLP & R3 & Numerator, per symbol & SNR gain at equal power & Symbol-rate optimization; intra-system only & \cite{Alodeh2018,Li2020SLP,Spano2016,Krivochiza2018,Khammassi2024}\\
Opportunistic sensing & R2, R10 & Sensing objective & Sensing without own illumination & Unknown waveform; synchronization & \cite{THzISAC2025,Jee2025}\\
Interference localization & R1, R8 & Position estimate & Finds unknown emitters & Needs several receivers or passes & \cite{Clements2023,Murrian2021}\\
Energy harvesting & R4 & Harvested energy & Powers aerial relays & Satellite signals too weak & \cite{Verma2024}\\
\bottomrule
\end{tabular}
\end{table*}

\subsection{Lessons Learned}\label{sec:exp:lessons}
\begin{itemize}
  \item Exploitation is the least studied philosophy in SAGIN, and almost
  all of it concerns satellite--terrestrial security. Space--air
  interference has received limited attention in the reviewed literature, and air--ground and
  D2D interference not at all.
  \item Exploiting interference is not the same as maximizing it.
  Fig.~\ref{fig:greenjam} shows an interior optimum: too little
  interference does not degrade the eavesdropper, and too much degrades
  the user. The problem is therefore a variant of~\eqref{eq:canon} with
  the security metric in the objective.
  \item The predictability of satellite interference, from ephemerides, is
  an asset for exploitation that terrestrial networks do not have. It
  allows constructive interference, sensing and localization to be
  planned, but it also lets an adversary predict the interference,
  which weakens covertness.
  \item Exploitation must still respect regulation. Interference that
  helps one receiver is still interference to every other receiver,
  including protected incumbents, so the caps of Section~\ref{sec:model:metrics}
  remain constraints.
\end{itemize}


\section{Emerging Interference Sources}\label{sec:emerging}
Sections~\ref{sec:avoid}--\ref{sec:exploit} covered the interference
relationships R1--R6. This section examines four additional relationships that cut across the four philosophies rather than forming a separate technique family: passive services (R7), intentional jamming
(R8), full-duplex self-interference (R9), and interference caused by
ISAC (R10). Each enters~\eqref{eq:sinr}
through the relevant component or protection metric. Each also changes the problem in a qualitative way:
the victim cannot cooperate (R7), the interferer is adversarial (R8),
the interferer is the receiver itself (R9), or the interference carries
information that someone wants (R10). Table~\ref{tab:emerging}
summarizes the section.

\subsection{Passive Services and Radio Astronomy}\label{sec:em:ras}
Radio astronomy and Earth-exploration passive sensing only receive, so
they cannot be protected by any technique that relies on feedback or
cooperation from the victim. Radio telescopes are also many orders of
magnitude more sensitive than communication receivers. ITU-R
Recommendation RA.769 specifies the interference thresholds for radio
astronomy, and RA.1513 the percentage of data loss that may be
tolerated~\cite{ITURRA769,ITURRA1513}. Large constellations raise two
distinct concerns. The first is in-band and adjacent-band emission into
radio-astronomy bands, for which aggregate interference from an LEO
constellation has been analyzed at a US observatory~\cite{Yilmaz2025}.
The second is \emph{unintended} electromagnetic radiation from the
satellites' electronics, outside any allocated band. Such radiation was
detected from Starlink satellites with LOFAR at
110--188~MHz~\cite{DiVruno2023}, and a later campaign characterized
intended, unwanted and unintended emission from several
constellations~\cite{SNIFFLES2026}. Unintended radiation is not covered
by the spectrum rules that govern intended emissions, which makes it a
regulatory gap rather than a coordination problem.

Mitigation follows the avoidance family. Orientation-based dynamic
protection zones adapt the exclusion region to the telescope's pointing
and to the satellites' positions for 5G New Radio NTN~\cite{RASzone2024}; in the
notation of~\eqref{eq:arc}, $\theta_{pj}$ becomes the angle between the
satellite and the telescope's main beam rather than the GSO arc.
Operational coordination, such as switching off beams over
observatories or avoiding the telescope's boresight, is reviewed in the
Quiet Skies primer for satellite engineers~\cite{Hellbourg2025}.
Rappaport \emph{et al.} include passive-service protection in their
assessment of spectrum for D2D and 6G~\cite{Rappaport2025}.

\subsection{Jamming and Intentional Interference}\label{sec:em:jam}
A jammer $q\in\mathcal{J}$ chooses its power and band to minimize the
victim's SINR, so the term $I^{\mathrm{J}}_k$ in~\eqref{eq:other} is
adversarial rather than random. Against a jammer that knows the
defender's strategy, the defender maximizes its worst-case rate:
\begin{equation}\label{eq:jam}
  \max_{\mathbf{W}}\ \min_{\{P_q\}:\,\sum_q P_q\le P_{\mathcal{J}}}\
  \sum_k\log_2\!\big(1+\SINR_k(\mathbf{W},\{P_q\})\big).
\end{equation}
LEO satellites are attractive targets because their uplinks are
received from a very large area, so a single terrestrial jammer can
reach many satellites. Game-theoretic beamforming lets satellites
connected by ISLs null an uplink jammer in a
distributed way~\cite{Jia2026}. UAV-mounted RISs improve SAGIN
resilience to jamming by adding a controllable path that avoids the
jammer~\cite{Marandi2025}. Beamforming-based mitigation has also been
designed for the case in which little is known about the radio
environment~\cite{LimitedREM2024}. A smart interferer that adapts to the
network has been modeled for UAV-assisted networks~\cite{Rahmati2022}.
Localization is the complement of mitigation: LEO receivers can locate
terrestrial jammers of global navigation satellite systems (GNSS) by
time and frequency differences of arrival~\cite{Clements2023} or, with
one satellite, by Doppler~\cite{Murrian2021}.

\subsection{Full-Duplex Self-Interference}\label{sec:em:fd}
A full-duplex node transmits and receives on the same frequency at the
same time. The residual self-interference after cancellation of depth
$\chi$ is $I^{\mathrm{SI}}=P_{\mathrm{tx}}/\chi$, from~\eqref{eq:other}.
Full duplex could double spectral efficiency and remove the guard bands
of frequency-division duplexing, but satellites make the requirement
severe. The received signal from a satellite is close to the noise floor,
whereas the terminal's own transmission is strong, so the cancellation
must cover nearly the whole gap between them.

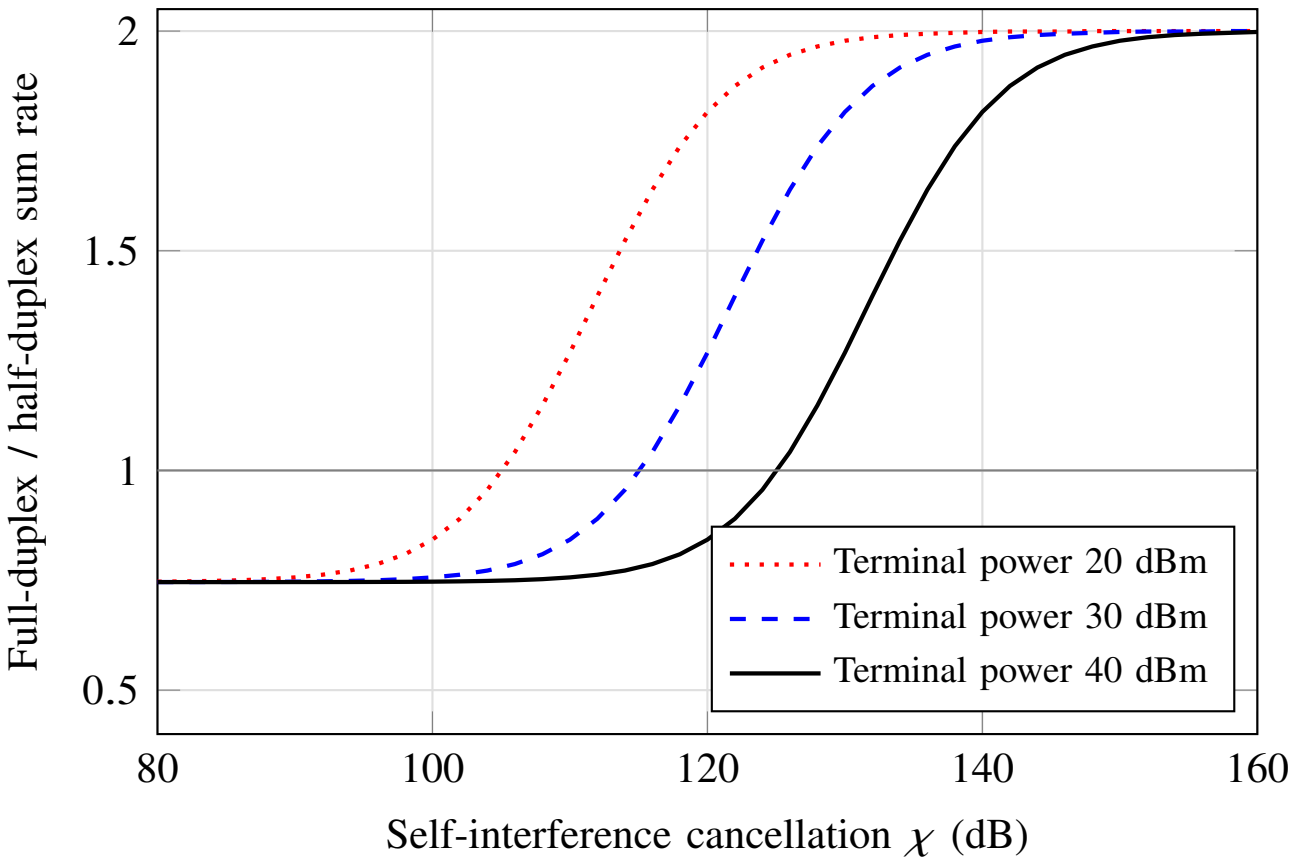
\begin{figure}[!t]
\centering
\begin{tikzpicture}
\begin{axis}[
  width=\columnwidth, height=0.72\columnwidth,
  xlabel={Self-interference cancellation $\chi$ (dB)},
  ylabel={Full-duplex / half-duplex sum rate},
  grid=both, grid style={gray!25},
  xmin=80, xmax=160, ymin=0.4, ymax=2.05,
  legend style={font=\scriptsize, at={(0.98,0.03)}, anchor=south east, cells={anchor=west}},
  tick label style={font=\footnotesize}, label style={font=\footnotesize}]
\addplot[red, thick, dotted] table[x=chi, y=p20] {data/fdsi.dat};
\addlegendentry{Terminal power 20 dBm}
\addplot[blue, thick, dashed] table[x=chi, y=p30] {data/fdsi.dat};
\addlegendentry{Terminal power 30 dBm}
\addplot[black, thick] table[x=chi, y=p40] {data/fdsi.dat};
\addlegendentry{Terminal power 40 dBm}
\addplot[gray, thin] coordinates {(80,1) (160,1)};
\end{axis}
\end{tikzpicture}
\caption{Sum rate of a full-duplex LEO user terminal relative to half
duplex, versus self-interference cancellation. Noise power $-96.8$~dBm
(100~MHz, 150~K), downlink SNR 10~dB, uplink SNR 5~dB. Gray line: equal
rates.}
\label{fig:fd}
\end{figure}

Fig.~\ref{fig:fd} shows this for an LEO user terminal with a 100~MHz
channel and 150~K noise temperature, for which the noise power is
$-96.8$~dBm. The downlink and uplink SNRs are 10 and 5~dB. Full duplex
beats half duplex only when $\chi$ exceeds 106, 116 and 126~dB for
transmit powers of 20, 30 and 40~dBm. Reaching 1.9 times the half-duplex
rate needs about 18~dB more. As a rule, the required cancellation is
the transmit power minus the noise power, minus about 10~dB. For
comparison, terrestrial full-duplex radios have reported about 110~dB of
cancellation~\cite{Bharadia2013}, which would suffice only at low terminal
power.

This explains the cautious conclusions of the satellite full-duplex
literature. A use-case screening for the European Space Agency (ESA)
identified where single-channel full duplex is plausible in satellite
systems~\cite{MonzonBaeza2023}, and a feasibility study across orbits and
links found LEO feeder links to be the most promising~\cite{FDSat2025}.
At the user terminal, beam pairs with low self-interference can be found
by measurement and tracked as the satellite moves~\cite{KimFD2024}.
Movable antennas reduce both self-interference and co-channel
interference under imperfect CSI~\cite{Lin2025FD}. Full-duplex HAPS
relays have been proposed to serve terrestrial cell-edge
users~\cite{Yadav2026}. A related issue is whether TDD can replace frequency division in LEO systems at all, given the
guard time imposed by the propagation delay~\cite{Lee2025TDD}.

\subsection{ISAC-Induced Interference}\label{sec:em:isac}
In ISAC, the same waveform and hardware
serve both functions. Interference then arises in four ways: sensing
signals interfere with communication users; communication signals
interfere with sensing receivers; echoes from one node's sensing reach
other nodes' receivers; and sensing and communication compete for the
same power and beams. With a sensing beam $\mathbf{w}_{\mathrm{r}}$,
communication user $k$ sees the additional term
$I^{\mathrm{S}}_k=|\mathbf{h}_k^H\mathbf{w}_{\mathrm{r}}|^2$, while
sensing accuracy, measured for example by the CRB on
a target parameter, depends on the total transmitted covariance
$\mathbf{R}_x=\mathbf{w}_{\mathrm{r}}\mathbf{w}_{\mathrm{r}}^H+\sum_k\mathbf{w}_k\mathbf{w}_k^H$.
The design problem trades rate against CRB. Separate sensing beams permit spatial nulling toward communication receivers but consume power and spatial degrees of freedom. Shared waveforms can reuse communication energy for sensing, provided the sensing receiver knows the transmitted symbols or can estimate them reliably. In cross-system operation, coordination requires waveform or covariance information and timing alignment; otherwise, interference budgets and time-frequency separation offer more conservative protection at the cost of resource reuse.

For LEO systems, RSMA has been compared with space-division multiple
access in terms of the trade-off between max-min fair rate and
CRB~\cite{Yin2024ISAC}, and in a bistatic setting the
common stream manages both communication--radar and inter-user
interference~\cite{Park2025ISAC}. Between systems, multistatic ISAC in
the terrestrial network has been integrated with spectrum sharing with a
multibeam LEO network~\cite{Jee2025}. On terahertz ISLs,
inter-link interference has been reused for sensing~\cite{THzISAC2025}.
Sensing for spectrum access, the older meaning of ``sensing'' in
cognitive radio, also continues to appear, as in sensing-based dynamic
spectrum sharing for cognitive satellite users~\cite{Hu2019Sensing}.

\begin{table*}[!t]
\centering
\caption{Emerging interference sources.}
\label{tab:emerging}
\footnotesize
\renewcommand{\arraystretch}{1.15}
\begin{tabular}{@{}p{2.04cm} p{1.30cm} p{3.15cm} p{3.34cm} p{3.15cm} p{2.41cm}@{}}
\toprule
Source & Term in~\eqref{eq:sinr} & What is new & Main techniques & Open issue & Refs.\\
\midrule
Passive services (R7) & $I^{\mathrm{layer}}$ & Victim cannot cooperate; extreme sensitivity & Dynamic protection zones, beam switch-off & Unintended emission outside allocated bands & \cite{Yilmaz2025,DiVruno2023,SNIFFLES2026,RASzone2024,Hellbourg2025}\\
Jamming (R8) & $I^{\mathrm{J}}$ & Adversarial interferer & Distributed nulling, RIS, localization & Worst-case guarantees at constellation scale & \cite{Jia2026,Marandi2025,LimitedREM2024,Clements2023,Murrian2021}\\
Self-interference (R9) & $I^{\mathrm{SI}}$ & Interferer is the receiver & Antenna isolation, beam pairing, movable antennas & 106--126~dB cancellation needed (Fig.~\ref{fig:fd}) & \cite{MonzonBaeza2023,FDSat2025,KimFD2024,Lin2025FD,Yadav2026}\\
ISAC (R10) & $I^{\mathrm{S}}$ & Interference carries wanted information & RSMA, joint rate--CRB design & Inter-system sensing interference & \cite{Yin2024ISAC,Park2025ISAC,Jee2025,THzISAC2025}\\
\bottomrule
\end{tabular}
\end{table*}

For multistatic terrestrial ISAC coexisting with LEO communications, cooperative terrestrial beamforming, satellite power allocation and target association can exploit predictable satellite CSI \cite{JeeISAC2026}. Such coordination depends on access to cross-network state and control interfaces; where these are unavailable, sensing performance and communication protection should be evaluated under independent operation as well as under ideal cooperation.

\subsection{Lessons Learned}\label{sec:em:lessons}
\begin{itemize}
  \item Each emerging source breaks an assumption of the main families:
  passive victims cannot cooperate, jammers are not random, the
  self-interferer cannot be moved away, and ISAC interference is partly
  wanted. Techniques from Sections~\ref{sec:avoid}--\ref{sec:exploit}
  therefore transfer only partially.
  \item Passive-service protection is limited by unintended emission,
  which existing coordination tools do not cover. Measurement campaigns
  are ahead of mitigation research here.
  \item For satellite full duplex the requirement is easy to state: the
  cancellation must cover nearly the full gap between transmit power and
  noise. Fig.~\ref{fig:fd} explains why feeder links, with their large
  antennas and controlled environment, are the first candidate.
  \item ISAC interference has been studied within one system. Sensing
  waveforms from one layer interfering with communication in another,
  for example an LEO sensing beam over a terrestrial network, remain
  unexplored in our corpus.
\end{itemize}


\section{Regulation and Standardization}\label{sec:reg}
Regulation sets the thresholds $I^{\mathrm{th}}_p$, $\INR^{\mathrm{th}}$ and
the EPFD masks within which all technical solutions must operate, and it
decides who must protect whom. Two shifts since 2023 change the
assumptions of much of the technical literature. First, some domestic sharing frameworks supplement or replace specified power limits with performance-based criteria and operator coordination. Second, satellites are being admitted into
spectrum identified for terrestrial mobile service, which can change the relative protection obligations of satellite and terrestrial operators. This section reviews the
international framework of the ITU, national rules (taking the US FCC as
the most active example), regional work in Europe by CEPT, and industry
standards by 3GPP. Table~\ref{tab:reg} maps each instrument to the
interference relationships and the metric it uses. The status reported
here is as of December 2026.

\subsection{ITU Radio Regulations and Recommendations}\label{sec:reg:itu}
\emph{GSO--NGSO.} Article~22 of the Radio Regulations limits the EPFD
that NGSO systems in the fixed-satellite service may produce at GSO
ESs~\cite{ITURR22}, using the metric~\eqref{eq:epfd}. The
limits include time-percentage criteria and require the applicable reference bandwidth and antenna patterns. The conformity methodology in Recommendation S.1503-4 accounts for aggregate emissions, beam activity, orbital geometry and receive-antenna discrimination~\cite{ITUS1503v4}. The ITU support documentation distinguishes this approved revision from its existing validation software, which implements S.1503-2~\cite{ITUEPFDSupport}. Arc avoidance is therefore a mitigation mechanism rather than a standalone compliance certificate. Mitigation techniques for NGSO feeder links
and for GSO/NGSO sharing in the Q/V bands, such as satellite diversity
and polarization isolation, are catalogued in Recommendations S.1419
and S.1655~\cite{ITURS1655}.

\emph{HAPS.} Sharing studies for HAPS with fixed, mobile and
inter-satellite services in 24--39.5~GHz supported the WRC-19
decisions~\cite{ITURF2475}. WRC-23 adopted provisions for HAPS used as
IMT BSs (HIBS), including protection of IMT networks in
neighboring countries~\cite{ITURes218}. The co-channel methodology for
HAPS and terrestrial IMT BSs dates from
Recommendation M.1641~\cite{ITURM1641}.

\emph{Direct connectivity in IMT bands (WRC-27).} WRC-27 agenda item
1.13, established by Resolution 253 (WRC-23), studies possible new
allocations to the MSS for direct connectivity
between space stations and unmodified IMT UEs (DC-MSS-IMT),
in the range 694/698~MHz to 2.7~GHz~\cite{ITUWRC27Studies,UCC2026AI113}. The
studies are led by ITU-R Working Party 4C with Working Party
5D~\cite{UCC2026AI113}. Mobile operators argue that any such allocation
should be secondary to IMT and protected by PFD limits and
regulatory conditions~\cite{GSMA2026}. In terms of our model, the
interference of concern is $I^{\mathrm{layer}}$ from satellites into
terrestrial BSs and UEs (R6), and the candidate protection
metric is a PFD mask rather than an INR at a specific receiver. Agenda
item 1.7, on IMT in 7.125--8.4~GHz and 14.8--15.35~GHz among other bands,
brings the upper mid-band coexistence studies of
Section~\ref{sec:sup:null} into the WRC-27 cycle~\cite{ITUWP5D2026}.

Agenda items 1.16 and 1.18 also address protection of radio astronomy from aggregate NGSO interference and protection of passive services above 76~GHz, respectively~\cite{ITUWRC27Studies}. These are studies for possible regulatory action, not adopted WRC-27 rules.

\emph{Passive services.} Recommendations RA.769 and RA.1513 give the
radio-astronomy thresholds and the tolerable data loss used in
compatibility studies~\cite{ITURRA769,ITURRA1513}. As noted in
Section~\ref{sec:em:ras}, these instruments address emissions in and
near allocated bands, and should not be assumed to provide a complete assessment methodology for unintended radiation from satellite electronics.

A recent cross-border D2D study~\cite{Alzubi2026Border} evaluates aggregate interference from hypothetical neighboring satellite systems into terrestrial users distributed near national borders. Its comparison of satellite selection, isolation zones and directional patterns illustrates why a single victim location or single interferer is insufficient for regulatory assessment. The results are scenario-specific and the study is cited in its preprint form.

\subsection{National Rules: the FCC Example}\label{sec:reg:fcc}
\emph{NGSO--NGSO sharing.} The FCC's sharing rules for NGSO
fixed-satellite systems use a $\Delta T/T$ threshold of 6\%, the
noise-temperature metric of Section~\ref{sec:model:metrics}. Report and
Order FCC~23-29 (April 2023) limited this sharing mechanism to systems
approved in the same processing round and added a sunset after which
earlier- and later-round systems share equally~\cite{FCC2329}. The Second
Report and Order FCC~24-117 (November 2024) specified the degraded-throughput
methodology that a later-round system must use, in the absence of a
coordination agreement, to show that it protects earlier-round
systems~\cite{FCC24117}. Protection is therefore defined in terms of
throughput loss, not interference power.
\begin{table*}[!t]
\centering
\caption{Regulatory and standardization instruments for SAGIN interference (status December 2026).}
\label{tab:reg}
\footnotesize
\renewcommand{\arraystretch}{1.15}
\begin{tabular}{@{}p{3.2cm} p{1.9cm} p{1.2cm} p{3.4cm} p{4.0cm} p{1.6cm}@{}}
\toprule
Instrument & Body, year & Relations & Protection metric & Implication for technique design & Refs.\\
\midrule
Radio Regulations Art.~22 & ITU & R2 & EPFD masks, \eqref{eq:epfd} & Arc avoidance; worst-case NGSO design & \cite{ITURR22,ITURS1528}\\
S.1419, S.1655 & ITU-R, 1999--2003 & R2, R3 & Feeder-link coordination & Satellite diversity, polarization & \cite{ITURS1655}\\
Res.~218, 221; M.1641 & ITU, WRC-23; 2006 & R5 & IMT protection across borders & HIBS power and beam limits & \cite{ITURes218,ITURM1641,ITURF2475}\\
WRC-27 agenda item 1.13 (Res.~253) & ITU, 2027 & R6 & PFD limits (under study) & D2D power and footprint control in IMT bands & \cite{UCC2026AI113,GSMA2026}\\
RA.769, RA.1513 & ITU-R & R7 & Thresholds; data-loss percentage & Protection zones; beam switch-off & \cite{ITURRA769,ITURRA1513}\\
FCC 23-29, 24-117 & FCC, 2023--2024 & R2 & $\Delta T/T$ 6\%; degraded throughput & Processing-round priority; coordination & \cite{FCC2329,FCC24117}\\
FCC 26-26 & FCC, 2026 & R2 & 3\% throughput degradation; $3^\circ$ arc avoidance & Performance-based constraints in~\eqref{eq:canon} & \cite{FCC2626,FCCFact2026,DLAPiper2026}\\
SCS framework and 2026 proposals & FCC, 2024--2026 & R6 & Out-of-band and PFD limits & TDD alignment; handset power control & \cite{FCCSCS2024,FCC2651,Satnews2026}\\
ECC Report 373 & CEPT, 2026 & R6 & National authorization conditions & Coordination with terrestrial operators & \cite{ECC373,CEPTBrief2025}\\
TR 38.863, TR 38.811 & 3GPP & R1, R6 & ACLR, ACS; channel model & Band segmentation; system-level evaluation & \cite{TR38863,TR38811}\\
\bottomrule
\end{tabular}
\end{table*}

\emph{GSO--NGSO sharing.} Report and Order FCC~26-26 (adopted 30 April
2026, SB Docket 25-157) replaced the EPFD framework in the United States
with performance-based GSO protection criteria in the 10.7--12.7,
17.3--18.6 and 19.7--20.2~GHz bands~\cite{FCC2626,DLAPiper2026}. Operators
are expected to coordinate in good faith. Where they do not reach
agreement, technical backstops apply: a long-term criterion of 3\%
time-weighted average throughput degradation for GSO links, measured
against a set of GSO reference links, and a minimum avoidance angle of
$3^\circ$ from the GSO arc~\cite{FCCFact2026}. The order does not change
international EPFD obligations, which still apply across borders, and it
does not impose aggregate limits on interference from multiple NGSO
systems~\cite{DLAPiper2026}. Three consequences for research follow. For the applicable domestic backstop, the arc avoidance of~\eqref{eq:arc} uses $\theta^{\mathrm{th}}=3^\circ$; this is not a universal design threshold. The protection constraint in~\eqref{eq:canon}
becomes a throughput-degradation constraint, which depends on the
victim's adaptive coding and modulation rather than on interference
power alone. And the absence of an aggregate limit leaves the
multi-system aggregation problem of Section~\ref{sec:model:sg} to
coordination.

\begin{table*}[!t]
\centering
\caption{Deployment-oriented comparison of complementary interference controls (qualitative synthesis, not measured rankings).}
\label{tab:deployment}
\footnotesize
\renewcommand{\arraystretch}{1.2}
\begin{tabular}{@{}p{2.6cm}p{3.4cm}p{3.3cm}p{3.3cm}p{3.5cm}@{}}
\toprule
Control & Required information & Decision timescale & Main failure mode & Validation metric \\
\midrule
Geometric avoidance & Ephemeris, victim location, antenna masks & Visibility or beam schedule & Sidelobes and aggregate leakage & Protection exceedance and lost access time \\
Robust spatial suppression & Angular uncertainty or channel statistics & Channel or geometry update & Null mismatch and array calibration & Residual INR percentile and desired gain \\
Joint resource management & Load, link quality, interference budget & Scheduling or association epoch & Stale coordination and infeasible allocations & Rate distribution, violation probability, overhead \\
Interference exploitation & Desired and interfering signal structure & Waveform or beam update & Unintended harm to other receivers & Secrecy or sensing utility with victim constraints \\
\bottomrule
\end{tabular}
\end{table*}

\emph{Direct-to-device.} The SCS
framework of 2024 allowed satellites to operate in spectrum licensed for
terrestrial mobile networks~\cite{FCCSCS2024}. In October 2026 the FCC
proposed to modernize these rules, considering up to 482~MHz of
flexible-use spectrum~\cite{Satnews2026}. Terrestrial operators have asked
that mid-band spectrum be excluded~\cite{Satnews2026}. Their technical
concerns, satellite downlinks arriving outside the terrestrial TDD
frame and handset uplinks raising base-station noise
floors~\cite{ComSocD2D2026}, correspond to the duplexing problems of
Section~\ref{sec:avoid:spec}. A separate notice proposes D2D
connectivity in bands used by unlicensed devices~\cite{FCC2651}.

\subsection{Regional Work: CEPT}\label{sec:reg:cept}
In Europe, ECC Report 373 (February 2026) of the CEPT Electronic
Communications Committee (ECC) sets out regulatory and
technical elements for national authorization of satellite
D2D service to existing smartphones and points to WRC-27
agenda item 1.13 for the international framework~\cite{ECC373}. CEPT's
draft brief on that agenda item assigns the technical studies on
protection of terrestrial IMT to ECC Project Team PT1~\cite{CEPTBrief2025}.

\subsection{Standardization: 3GPP}\label{sec:reg:3gpp}
3GPP specifies NTN in its radio standards from Release 17. Technical
Report 38.863 covers the RF and coexistence aspects of NTN, defining
uplink and downlink interference scenarios between terrestrial and
NTNs and deriving the adjacent-channel leakage ratio (ACLR) and adjacent-channel
selectivity (ACS) requirements that make band segmentation work~\cite{TR38863}. The channel model of
TR~38.811~\cite{TR38811} underlies most system-level studies in this
survey. Two approaches to D2D now coexist: service to unmodified
4G/5G devices in terrestrial spectrum, and NTN-native operation
specified by 3GPP~\cite{Ericsson2025}. They differ in how interference is
managed: the former relies on spectrum agreements with terrestrial
operators, the latter on NTN features such as timing advance and Doppler
pre-compensation at the UE.

The satellite component of IMT-2020 is specified in ITU-R M.2177-0, which describes NR-NTN and IoT-NTN radio interfaces and their deployment assumptions~\cite{ITURM2177}. This recommendation should be distinguished from authorization to reuse a terrestrial operator's spectrum. For example, Release 17 satellite access node RF requirements specify FDD operation in bands n255 and n256~\cite{ETSI381085}, whereas Release 18 UE RF requirements additionally describe FR2-NTN bands n510--n512~\cite{ETSI381015R18}. These specifications motivate band-specific interference budgets rather than a universal INR threshold: transmitter emissions, receiver selectivity, duplex direction and the applicable incumbent protection criterion must be evaluated separately. Timing and Doppler compensation improve synchronization but do not by themselves guarantee coexistence.

\begin{figure*}[!t]
\centering
\begin{tikzpicture}[font=\footnotesize, >=latex,
workstep/.style={draw=black!65, rounded corners=2pt, fill=blue!5, text width=3.25cm, minimum height=1.2cm, align=center},
res/.style={draw=black!65, rounded corners=2pt, fill=gray!8, text width=3.25cm, minimum height=1.3cm, align=center}]
\node[workstep] (a) at (0,0) {Identify aggressor, victim and wanted link};
\node[workstep] (b) at (4.15,0) {Specify protection metric and evaluation interval};
\node[workstep] (c) at (8.3,0) {Determine available information and control};
\node[workstep] (d) at (12.45,0) {Select compatible mechanisms and validate};
\draw[->,thick] (a)--(b); \draw[->,thick] (b)--(c); \draw[->,thick] (c)--(d);
\node[res,below=0.65cm of a] (aa) {Geometry and overlap: avoidance};
\node[res,below=0.65cm of b] (bb) {Spatial degrees of freedom: suppression};
\node[res,below=0.65cm of c] (cc) {Scheduling and power: resource management};
\node[res,below=0.65cm of d] (dd) {Decodable or beneficial interference: exploitation};
\draw[thick,gray] (a.south)--(aa.north); \draw[thick,gray] (b.south)--(bb.north); \draw[thick,gray] (c.south)--(cc.north); \draw[thick,gray] (d.south)--(dd.north);
\node[draw,dashed,rounded corners=2pt,align=center,text width=15.6cm,below=0.55cm of bb.south east,anchor=north] (e) {Evaluate candidate combinations under identical traffic, geometry, uncertainty and protection assumptions; report tail risk, service performance and implementation overhead.};
\end{tikzpicture}
\caption{A design workflow for cross-layer interference management. The four mechanism families are candidate options, not exclusive outcomes of individual workflow stages.}
\label{fig:decisionworkflow}
\end{figure*}
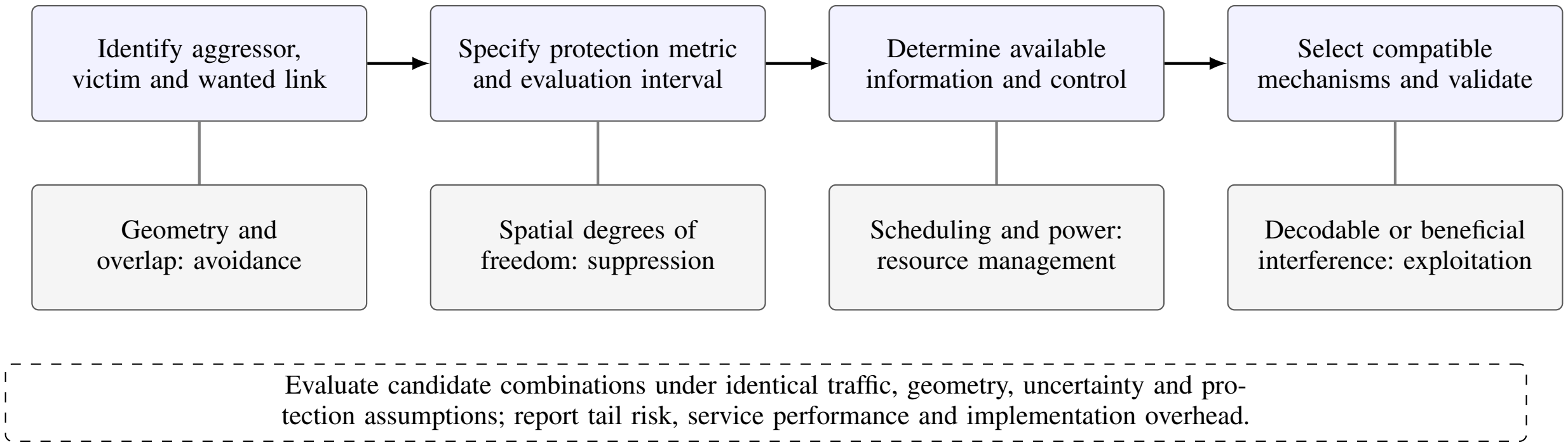

\subsection{Lessons Learned}\label{sec:reg:lessons}
\begin{itemize}
  \item Certain domestic sharing rules use \emph{performance} metrics (throughput degradation) alongside or instead of specified \emph{power} metrics (EPFD, INR). Most technical
  papers still impose interference-power constraints. Formulating
  constraints in terms of the victim's throughput, as FCC~24-117 and
  FCC~26-26 now require, is a direct research need.
  \item In the cited domestic frameworks, good-faith coordination
  with technical backstops can replace specified fixed limits, which favors the
  coordinated sharing of Section~\ref{sec:man:dss} and makes the
  information that operators exchange a design variable.
  \item The cited US order does not establish a multi-system aggregate limit; applicable international EPFD obligations remain distinct. Analysis tools such as those of Section~\ref{sec:model:sg}
  are needed to quantify the gap.
  \item D2D in IMT bands can place the satellite in a subordinate protection role, depending on the applicable authorization. The cognitive techniques of
  Section~\ref{sec:man:cog}, with the satellite as secondary, become
  directly relevant again.
\end{itemize}


\begin{table*}[!t]
\centering
\caption{How one modeling assumption changes reported results.}
\label{tab:sens}
\footnotesize
\renewcommand{\arraystretch}{1.15}
\begin{tabular}{@{}p{3.3cm} p{3.2cm} p{6.2cm} p{3.6cm}@{}}
\toprule
Assumption & Alternatives & Effect on the result & Evidence\\
\midrule
Protection statistic & Mean vs.\ 95th percentile & Exclusion radius 20\% larger at 1~BS/km$^2$, 2.4$\times$ at 0.1~BS/km$^2$; mean rule violated in 23\% of realizations ($\alpha=4$) & Fig.~\ref{fig:exzone}\\
Path-loss exponent & $\alpha=3.5$ vs.\ $4$ & Exclusion radius differs by a factor of 7--11 & Fig.~\ref{fig:exzone}\\
Angular accuracy & $0.05^\circ$ vs.\ $1^\circ$ error & Single-null suppression drops from 39--44~dB at $0.05^\circ$ to 13--17~dB & Fig.~\ref{fig:null}\\
Array size under error & $8\times8$ vs.\ $16\times16$ & Larger array loses 4--10~dB more suppression & Fig.~\ref{fig:null}\\
Cross-link CSI & Instantaneous vs.\ statistical & Secondary rate 3--5$\times$ lower with statistical CSI & Fig.~\ref{fig:underlay}\\
Eavesdropper geometry & 10 vs.\ 30~dB closer to interferer & Secrecy gain from interference 1.8$\times$ vs.\ 3.4$\times$; optimal INR shifts by 12~dB & Fig.~\ref{fig:greenjam}\\
Terminal transmit power & 20 vs.\ 40~dBm & Cancellation needed for full duplex rises from 106 to 126~dB & Fig.~\ref{fig:fd}\\
\bottomrule
\end{tabular}
\end{table*}

\section{Lessons Learned, Open Challenges and Future Directions}\label{sec:open}
This section connects the technical lessons of Sections~\ref{sec:avoid}--\ref{sec:exploit} and the emerging relationships to the protection obligations in Section~\ref{sec:reg}. It then shows how sensitive
reported results are to modeling assumptions. Finally, it lists open
challenges. Each challenge is tied to evidence from this survey and to a
metric that future work should report.

\subsection{Cross-Cutting Lessons}\label{sec:open:lessons}
\begin{enumerate}
  \item \emph{Geometry is the shared currency of SAGIN interference
  management.} Ephemerides, positions and antenna patterns may be available or
  predictable, while instantaneous CSI across systems is not. Many practically relevant techniques use geometry: arc avoidance and
  satellite selection (Section~\ref{sec:avoid:geo}), ephemeris-aided
  nulling (Section~\ref{sec:sup:null}), radio maps
  (Section~\ref{sec:man:cog}) and planned exploitation
  (Section~\ref{sec:exploit}).
  \item \emph{The four philosophies are complements, not alternatives.}
  Avoidance sets the outer boundary (which pairs may share), suppression
  reduces the coupling of pairs that do share, management allocates the
  remaining interference budget, and exploitation recovers value from
  what is left. Several recent designs combine two or more, for
  example BH with power control, or handover with beamforming.
  \item \emph{Worst-case design is expensive and percentile design is
  rarely done.} Fig.~\ref{fig:exzone} shows that mean-based exclusion
  radii understate percentile requirements by 20\% to a factor of 2.4,
  while worst-case rules can reduce spectrum utilization. Reporting both protection percentiles and utilization would improve comparisons.
  \item \emph{Space--air coupling remains comparatively underexplored.} Space--air
  interference (R4) has limited stochastic-geometry coverage in
  our corpus, and air--ground work is concentrated in the cellular-connected
  UAV literature of 2019--2022.
  \item \emph{Regulation now leads research in two places}: performance-based
  protection (FCC~26-26) and D2D in IMT bands (WRC-27 agenda item~1.13).
  In both, the technical literature has not yet adopted the new metrics.
\end{enumerate}

Fig.~\ref{fig:decisionworkflow} summarizes a practical workflow for translating the taxonomy into a coexistence design. The protection metric must be selected before optimizing the mechanism, and combinations should be evaluated under common assumptions rather than by comparing gains reported for incompatible scenarios.

Table~\ref{tab:deployment} translates the four philosophies into implementation requirements. The timescales are relative to the relevant control loop, not universal numerical intervals. Protection must be checked at the victim receiver even when a mechanism improves the serving network's utility.

\subsection{Sensitivity of Reported Results to Assumptions}\label{sec:open:sens}
Results from different papers are hard to compare because they rest on
different assumptions. The controlled comparisons in this survey illustrate how sensitive results can be to selected assumptions.
Table~\ref{tab:sens} collects these effects. We recommend
that papers report results under at least the two settings in each row.

\begin{table*}[!t]
\centering
\caption{Open challenges, the evidence for them in this survey, and the metric we propose for future work.}
\label{tab:open}
\footnotesize
\renewcommand{\arraystretch}{1.15}
\begin{tabular}{@{}p{0.5cm} p{3.6cm} p{5.0cm} p{4.4cm} p{1.6cm}@{}}
\toprule
 & Challenge & Evidence & Metric to report & Relations\\
\midrule
C1 & Cross-layer models and benchmarks & Limited analytical coverage of R4 (Section~\ref{sec:open:lessons}) & Distribution of aggregate INR across layers in a reference scenario & R4, R5\\
C2 & Performance-based protection & FCC 24-117, 26-26 (Section~\ref{sec:reg:fcc}) & Victim throughput degradation & R2, R6\\
C3 & Robustness to geometry errors & 20~dB/decade loss (Fig.~\ref{fig:null}) & Suppression vs.\ ephemeris error & R1, R2, R6\\
C4 & Cross-system channel knowledge & 3--5$\times$ rate loss (Fig.~\ref{fig:underlay}) & Rate vs.\ CSI accuracy and signaling cost & R1, R4\\
C5 & Aggregate multi-system interference & No aggregate US limit (Section~\ref{sec:reg:fcc}) & Aggregate EPFD or throughput loss from $N$ systems & R2\\
C6 & Learning with guarantees & Penalty-only rewards, \eqref{eq:reward} & Violation probability during and after training & All\\
C7 & Exploitation beyond security & Limited coverage (Section~\ref{sec:exploit}) & Gain vs.\ interference level, as in Fig.~\ref{fig:greenjam} & R1--R6, R10\\
C8 & D2D and TDD coexistence & Operator concerns (Section~\ref{sec:reg:fcc}) & Base-station noise rise; frame misalignment & R6\\
C9 & Unintended emission & LOFAR and SNIFFLES campaigns (Section~\ref{sec:em:ras}) & Received spectral flux at observatories & R7\\
C10 & Full duplex and cross-layer ISAC & 106--126~dB needed (Fig.~\ref{fig:fd}) & Cancellation depth; rate--CRB region & R9, R10\\
C11 & Measurements and reproducibility & Mostly simulated results & Released data and code & All\\
\bottomrule
\end{tabular}
\end{table*}

\subsection{Illustrative Three-Layer Coexistence Benchmark}
\label{sec:crossbench}
To complement the pairwise case studies, consider a terrestrial UE receiving a desired downlink and co-channel interference from a terrestrial BS, a LEO satellite and a HAPS. This deliberately simplified link-level benchmark uses received powers rather than a particular orbit or deployment; it is not a compliance assessment. The desired received power is fixed at $-85$~dBm, and the mean interference powers are $-95$, $-100$ and $-92$~dBm, respectively. The terrestrial interference has unit-mean exponential power fading, whereas the two elevated links have independent unit-mean lognormal power fluctuations with 4~dB standard deviation. The bandwidth is 20~MHz and receiver noise figure is 7~dB, with a thermal noise density of $-174$~dBm/Hz.

\begin{figure}[!t]
\centering
\begin{tikzpicture}
\begin{axis}[width=\columnwidth,height=5.1cm,xlabel={Suppression depth (dB)},ylabel={95th-percentile INR (dB)},grid=major,legend style={font=\scriptsize,at={(0.98,0.98)},anchor=north east},tick label style={font=\scriptsize},label style={font=\footnotesize}]
\addplot[blue,mark=o,thick] table[x=attenuation_dB,y=INR95_dB,restrict expr to domain={\thisrow{joint}}{0:0}] {data/crosslayer.dat};
\addlegendentry{Satellite only}
\addplot[red!75!black,mark=square*,thick] table[x=attenuation_dB,y=INR95_dB,restrict expr to domain={\thisrow{joint}}{1:1}] {data/crosslayer.dat};
\addlegendentry{Joint space--air}
\end{axis}
\end{tikzpicture}
\caption{Illustrative aggregate interference from three layers under satellite-only and joint space--air suppression.}
\label{fig:crossbench}
\end{figure}
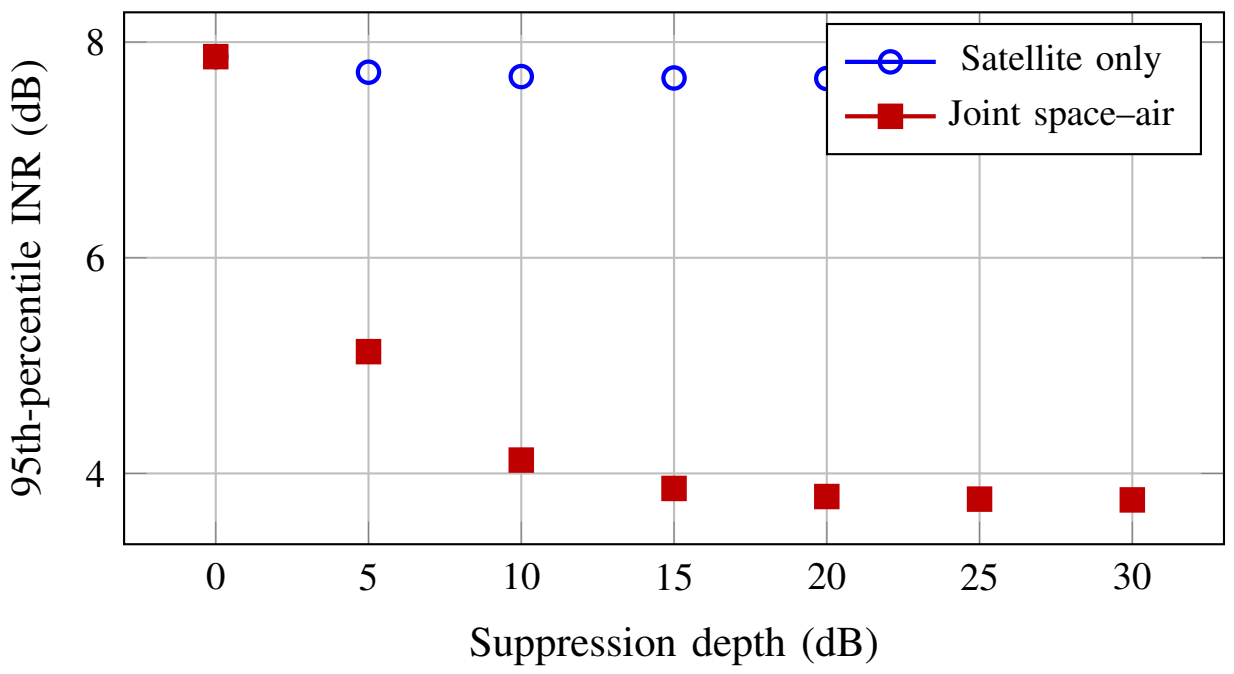

Let $a$ be an illustrative suppression depth in dB and $q=10^{-a/10}$. We compare satellite-only suppression, $I=I_G+qI_S+I_A$, with joint space--air suppression, $I=I_G+q(I_S+I_A)$. Both policies use identical realizations; neither includes the cost of obtaining suppression. Fig.~\ref{fig:crossbench} reports the 95th percentile of aggregate INR over $10^5$ realizations with a fixed seed. At 20~dB suppression, the 95th-percentile INR is 7.66~dB for satellite-only suppression and 3.79~dB for joint suppression; mean spectral efficiency is 1.90 and 2.53~bit/s/Hz, respectively. Satellite-only suppression leaves the aerial interference floor, while joint suppression eventually encounters the terrestrial interference floor. This illustrates why pairwise protection does not necessarily translate into aggregate protection. The assumed received powers and independence are illustrative; geometry, correlated blockage, beam scheduling and coordination overhead should be included before drawing deployment-specific conclusions. The accompanying script also reports mean spectral efficiency and the probability of INR exceeding 0~dB (an illustrative threshold, not a regulatory limit).

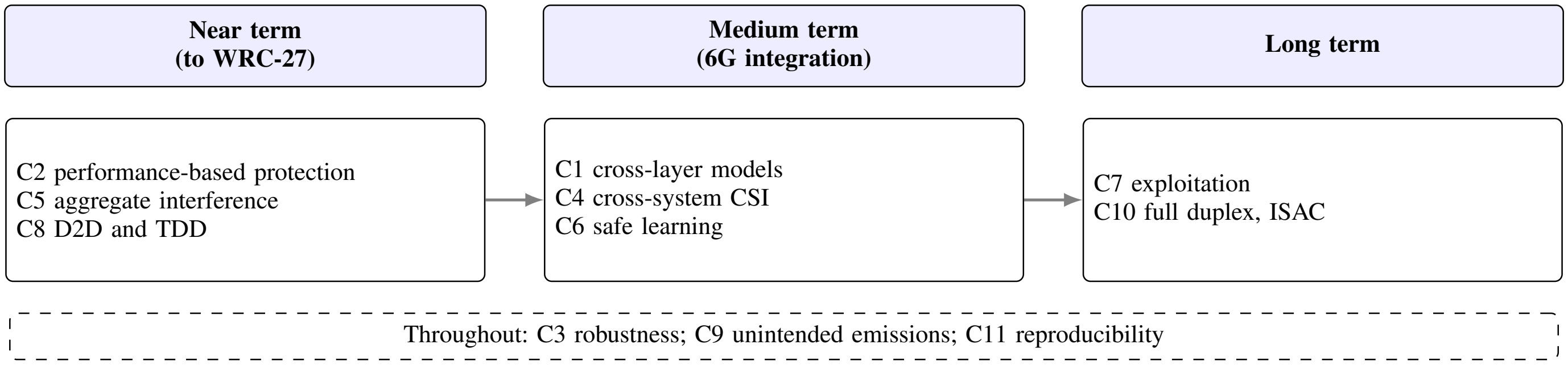
\begin{figure*}[!t]
\centering
\resizebox{\textwidth}{!}{%
\begin{tikzpicture}[font=\scriptsize,
  phase/.style={draw, rounded corners=2pt, fill=blue!7, text width=4.5cm, align=center, minimum height=0.8cm, font=\scriptsize\bfseries},
  item/.style={draw, rounded corners=2pt, text width=4.5cm, align=left, inner sep=3pt, minimum height=1.6cm}]
\node[phase] (p1) at (0,0) {Near term\\(to WRC-27)};
\node[phase] (p2) at (5.3,0) {Medium term\\(6G integration)};
\node[phase] (p3) at (10.6,0) {Long term};
\node[item, below=0.3cm of p1] (a) {C2 performance-based protection\\C5 aggregate interference\\C8 D2D and TDD};
\node[item, below=0.3cm of p2] (b) {C1 cross-layer models\\C4 cross-system CSI\\C6 safe learning};
\node[item, below=0.3cm of p3] (c) {C7 exploitation\\C10 full duplex, ISAC};
\draw[-latex, thick, gray] (a.east) -- (b.west);
\draw[-latex, thick, gray] (b.east) -- (c.west);
\node[draw, dashed, rounded corners=2pt, text width=15cm, align=center, below=0.3cm of b] {Throughout: C3 robustness; C9 unintended emissions; C11 reproducibility};
\end{tikzpicture}}
\caption{Roadmap of open challenges in SAGIN interference management.}
\label{fig:roadmap}
\end{figure*}


\subsection{Open Challenges and Research Directions}\label{sec:open:dirs}
Table~\ref{tab:open} summarizes the challenges, the evidence for each,
and the metric we propose. The paragraphs below explain them.

\emph{C1: Cross-layer interference models and benchmarks.} A broadly validated analytical model of aggregate interference from LEO, HAPS and UAV transmitters together, with a common reference scenario, remains a research need. Extending the
spherical and planar point-process models of
Section~\ref{sec:model:sg} to three coupled layers, with the
layer-dependent fading of~\eqref{eq:sr} and~\eqref{eq:plos}, would give
the space--air cell of our taxonomy a stronger analytical basis. A
public reference scenario, in the spirit of the 3GPP evaluation
methodology, would make results comparable.

\emph{C2: Performance-based protection constraints.} FCC~24-117 and
FCC~26-26 express protection as throughput degradation. In
problem~\eqref{eq:canon} this replaces
$\Pr\{I_p>I^{\mathrm{th}}_p\}\le\zeta_p$ by a constraint on
$\E[R_p^{0}-R_p]/\E[R_p^{0}]$, where $R_p^{0}$ is the victim's rate
without interference. Because the victim adapts its coding and
modulation, the constraint depends on the victim's link budget and is no
longer monotone in a simple way in $I_p$. Optimization and learning
methods for such constraints are largely missing.

\emph{C3: Robustness to geometry errors.} Geometry-based techniques
inherit its errors. Fig.~\ref{fig:null} shows 20~dB of suppression lost
per decade of direction error for a single null. Robust designs should
report performance against ephemeris and position error, use
derivative or wide nulls, and quantify the degrees of freedom they cost.
The same applies to exclusion zones built from inaccurate incumbent
data.

\emph{C4: Acquiring cross-system channel knowledge.} Fig.~\ref{fig:underlay}
shows that cross-link CSI is worth a factor of 3--5 in rate. Radio maps,
digital twins built from orbits and terrain, and sensing (including ISAC
in the terrestrial network~\cite{Jee2025}) are candidate sources. Their
accuracy, update rate and signaling cost have not been compared on a
common basis.

\emph{C5: Aggregate multi-system interference.} The new US framework
does not limit aggregate interference from several NGSO systems, while
international EPFD limits still do. As more constellations share the same
bands, the aggregate can exceed what any one coordination agreement
controls. Methods to apportion an aggregate budget among systems, and to
verify compliance from measurements, are needed.

\emph{C6: Learning with protection guarantees.} DRL and graph learning
scale to many layers but enforce protection through reward penalties
(Section~\ref{sec:man:ai}). Constrained and safe reinforcement learning,
with violation probabilities bounded during training and after changes
in the environment, is required before such methods can protect
regulated incumbents. Recent work using large language models for
hierarchical interference control~\cite{LLM2026} raises the same question
more sharply.

\emph{C7: Exploitation beyond security.} Few studies reviewed here
exploit interference, almost all for satellite--terrestrial secrecy.
Fig.~\ref{fig:greenjam} shows that even this case has an interior
optimum that depends on geometry. Constructive interference between
layers, opportunistic sensing with satellite signals, and covert
communication against ephemeris-aware wardens are open.

\emph{C8: D2D in IMT bands and TDD coexistence.} Satellite downlinks
received outside the terrestrial TDD frame and handset uplinks raising
base-station noise floors are the main technical concerns of terrestrial
operators~\cite{ComSocD2D2026}. Aligning satellite transmissions with
terrestrial frame timing despite variable delay, and power control for
handsets at the edge of terrestrial cells, are concrete problems that
WRC-27 and national rulemaking will need answered.

\emph{C9: Passive services and unintended emission.} Unintended radiation
from satellite electronics~\cite{DiVruno2023,SNIFFLES2026} is outside the
scope of current spectrum rules and of the techniques surveyed here,
which act on intended emissions. Measurement-driven models of such
radiation, and design rules for spacecraft that limit it, are needed.

\emph{C10: Full duplex and ISAC across layers.} Fig.~\ref{fig:fd} shows
that a satellite user terminal needs cancellation close to the gap
between its transmit power and the noise. ISAC interference has so far
been studied within one system. Sensing waveforms from one layer
interfering with communication in another, for example an LEO sensing
beam over a terrestrial network, remain underexplored in the reviewed literature.

\emph{C11: Measurements and reproducibility.} Much of the technical evidence reviewed here is simulation-based. Exceptions include measurements of satellite
emissions by radio telescopes~\cite{DiVruno2023}, experimental
interference classification~\cite{Henarejos2019} and laboratory precoding
demonstrators~\cite{Krivochiza2018}. Public measurement data and released
simulation code, as provided by some upper mid-band work~\cite{Detect2025},
would let results be checked and compared.


\subsection{Roadmap}\label{sec:open:roadmap}
Fig.~\ref{fig:roadmap} groups the challenges by illustrative planning horizons. In the near term, the decisions of WRC-27 and the implementation
of FCC~26-26 make C2, C5 and C8 urgent. In the medium term, the
integration of NTN into 6G specifications makes cross-layer models (C1),
cross-system channel knowledge (C4) and learning with guarantees (C6)
central. In the long term, exploitation (C7), full duplex and
cross-layer ISAC (C10), may benefit from advances in hardware and regulation. Protection of passive services from
unintended emissions (C9) is already relevant and requires sustained attention. Robustness (C3) and reproducibility (C11) apply throughout.

\section{Conclusion}\label{sec:concl}
This survey has examined interference management in SAGIN through ten interference relationships and four complementary philosophies: avoidance, suppression, resource management and exploitation. A unified SINR representation and a canonical coexistence formulation connect these mechanisms to common performance and protection metrics. The six illustrative numerical studies highlight the sensitivity of coexistence to geometry uncertainty, cross-system channel knowledge, interference tails and residual interference floors. Their quantitative findings are scenario-dependent rather than universal deployment requirements.

Three priorities emerge. First, geometry-assisted coordination should account explicitly for uncertainty in ephemerides, antenna patterns and propagation. Second, cross-layer designs should combine complementary mechanisms and evaluate the residual interference from layers that remain uncoordinated. Third, protection constraints should reflect the applicable service, jurisdiction and regulatory metric, rather than assuming a universal interference threshold. The eleven open challenges in Section~\ref{sec:open} identify directions for advancing these priorities. Reproducible benchmarks, shared measurement data and transparent reporting of modeling assumptions are essential for translating analytical gains into credible coexistence assessments.

For engineering practice, the choice of mechanism should begin with the protected receiver and its applicable interference metric. Geometry-based avoidance is attractive when cross-system CSI is unavailable; spatial suppression becomes useful when angular information is sufficiently accurate; resource coordination addresses persistent interference floors; and exploitation is appropriate only when the intended receiver can benefit without compromising other protected services. Comparisons should report service rates, the frequency and severity of protection violations, and information and coordination costs. The central lesson is that reliable SAGIN coexistence requires selecting and combining mechanisms according to the interference relationship, available information and applicable protection obligations.


\section*{Acknowledgment}
OpenAI ChatGPT was used to assist with the generation 
of the illustrations in Figs.~\ref{fig:arch}, 
\ref{fig:avoidance_scenario}, 
\ref{fig:suppression_scenario}, 
\ref{fig:management_scenario}, and 
\ref{fig:exploitation_scenario}, as well as to improve 
the language, clarity, and readability of the manuscript.


\end{document}